\pdfoutput=1
\documentclass[11pt]{article}
\usepackage[a4paper,margin=24mm]{geometry}
\usepackage[T1]{fontenc}
\usepackage{lmodern,amsmath,amssymb,amsthm,booktabs,graphicx}
\usepackage{tikz}
\definecolor{nttblue}{RGB}{20,78,113}
\usepackage{microtype,placeins}
\usepackage{titling}
\usepackage[font=small,labelfont=bf,labelsep=period]{caption}
\usepackage[hidelinks]{hyperref}
\hypersetup{pdftitle={Minimum Central Twiddle Dictionaries for Vector and Streaming NTTs}}
\newtheorem{theorem}{Theorem}
\newtheorem{lemma}[theorem]{Lemma}
\newtheorem{corollary}[theorem]{Corollary}
\newcommand{\vval}{\nu_2}

\newcommand{\Z}{\mathbb Z}

\pretitle{\centering\LARGE\bfseries}
\posttitle{\par\vspace{8pt}}
\preauthor{\centering\large}
\postauthor{\par}
\predate{}
\postdate{}
\title{Minimum Central Twiddle Dictionaries\\ for Vector and Streaming NTTs}
\newcommand{\AuthorNames}{Yunjie Li, Jianfei Wang, Chen Yang}
\newcommand{\Affiliations}{School of Microelectronics, Xi'an Jiaotong University, Xi'an, China}
\newcommand{\ContactEmail}{yunli@stu.xjtu.edu.cn}
\newcommand{\AuthorMetadata}{Yunjie Li, Jianfei Wang, Chen Yang}

\author{\AuthorNames\\
  {\small\Affiliations}\\
  {\small\texttt{\ContactEmail}}}
\hypersetup{pdfauthor={\AuthorMetadata},pdfkeywords={NTT, twiddle factors, four-step transform, FPGA, fully homomorphic encryption},bookmarksnumbered=true}
\date{}
\begin{document}
\suppressfloats[t]
\maketitle
\begin{abstract}
Shifting the origins of the short transforms in a two-pass number-theoretic transform (NTT) changes which central twiddle factors coincide. We derive the exact minimum number of distinct factors for every power-of-two rectangular split of cyclic and negacyclic NTTs. The bound allows arbitrary port partitions and link permutations if each first-pass kernel has a column of $\pm1$ entries and each second-pass kernel has such a row. Signed powers of five attain the bound even with free negation. For negacyclic NTTs, optimizing the split reduces the minimum from $\Theta(\sqrt N\log N)$ on a square to $\Theta(\sqrt{N\log N})$. For cyclic NTTs, every choice of origins covers all ordinary short-stage roots up to sign. On the fixed cyclic radix-two graph, our construction minimizes nontrivial multiplications under the original short-stage storage budget. At this count it also minimizes the all-stage dictionary shared by both directions. At $2^{24}$ points, the square cyclic dictionary shrinks from 2,009,954 distinct factors under centered indexing to 30,696 ($65.5\times$). A 128-lane FPGA core saves $72.2\%$ of the LUTs used as distributed RAM at unchanged latency. In a 65,536-point two-path pipeline, the central table shrinks from 32,768 to 1,392 entries ($23.54\times$). Including endpoint buffers and addressing, block memory falls from 192 to 137 BRAM36 equivalents ($28.6\%$) at two coefficients per cycle and 100\,MHz.

\end{abstract}
{\small\noindent\textbf{Keywords}\quad Number-theoretic transform, twiddle factors, FPGA memory, homomorphic encryption\par}

\section{Introduction}
At 65,536 points, one stage accounts for 32,768 of the 33,276 base twiddle positions in the two-path number-theoretic transform (NTT) of Zhang et al.~\cite[Eq.~(23)]{bsr}. The four-step algorithm~\cite{bailey} also concentrates twiddle multiplications between two passes of short transforms. In the F1 accelerator~\cite{f1}, a vector of multipliers applies one central factor per coefficient. In both schedules the exponent of a central factor is a product of two coordinates. Their origins determine how many distinct factors the hardware must supply.

Consider the 64-point cyclic NTT in Figure~\ref{fig:example}. Both passes use length-eight transforms, so each coordinate is defined modulo eight. Under natural indexing, positions $(7,3)$ and $(1,5)$ have exponents $7\cdot3=21$ and $1\cdot5=5$. Representing $7$ by $-1$ and $3$ by $-5$ changes the first product to $(-1)(-5)=5$. The two positions now share a table entry. Applying the choices in panel~(b) to all rows and columns reduces the number of distinct factors from 26 to 18. Input and output address shifts preserve the external NTT.

\begin{figure}[!hbtp]
\centering\begin{tikzpicture}[x=1pt,y=1pt,>=stealth,line width=.45pt,every node/.style={font=\footnotesize,inner sep=0pt,outer sep=0pt}]
\node[] at (113.000,163.000) {(a) $sk\bmod 64$ \quad (26 roots)};
\node[] at (-6.000,125.000) {$k$};
\node[] at (11.000,125.000) {$K_k$};
\node[] at (26.000,146.000) {$s$};
\node[] at (40.000,146.000) {$0$};
\node[] at (40.000,128.000) {$0$};
\node[] at (62.000,146.000) {$1$};
\node[] at (62.000,128.000) {$1$};
\node[] at (84.000,146.000) {$2$};
\node[] at (84.000,128.000) {$2$};
\node[] at (106.000,146.000) {$3$};
\node[] at (106.000,128.000) {$3$};
\node[] at (128.000,146.000) {$4$};
\node[] at (128.000,128.000) {$4$};
\node[] at (150.000,146.000) {$5$};
\node[] at (150.000,128.000) {$5$};
\node[] at (172.000,146.000) {$6$};
\node[] at (172.000,128.000) {$6$};
\node[] at (194.000,146.000) {$7$};
\node[] at (194.000,128.000) {$7$};
\draw[black!24,line width=.3pt] (30.000,119.000)--(0.000,142.000);
\node[] at (25.000,130.000) {$S_s$};
\draw[black!24,line width=.3pt] (29.000,137.000)--(205.000,137.000);
\draw[] (30.000,119.000)--(205.000,119.000);
\draw[] (30.000,119.000)--(30.000,-1.000);
\node[] at (-6.000,111.000) {$0$};
\node[] at (11.000,111.000) {$0$};
\node[] at (40.000,111.000) {0};
\node[] at (62.000,111.000) {0};
\node[] at (84.000,111.000) {0};
\node[] at (106.000,111.000) {0};
\node[] at (128.000,111.000) {0};
\node[] at (150.000,111.000) {0};
\node[] at (172.000,111.000) {0};
\node[] at (194.000,111.000) {0};
\node[] at (-6.000,96.000) {$1$};
\node[] at (11.000,96.000) {$1$};
\node[] at (40.000,96.000) {0};
\node[] at (62.000,96.000) {1};
\node[] at (84.000,96.000) {2};
\node[] at (106.000,96.000) {3};
\node[] at (128.000,96.000) {4};
\node[] at (150.000,96.000) {5};
\node[] at (172.000,96.000) {6};
\node[] at (194.000,96.000) {7};
\node[] at (-6.000,81.000) {$2$};
\node[] at (11.000,81.000) {$2$};
\node[] at (40.000,81.000) {0};
\node[] at (62.000,81.000) {2};
\node[] at (84.000,81.000) {4};
\node[] at (106.000,81.000) {6};
\node[] at (128.000,81.000) {8};
\node[] at (150.000,81.000) {10};
\node[] at (172.000,81.000) {12};
\node[] at (194.000,81.000) {14};
\node[] at (-6.000,66.000) {$3$};
\node[] at (11.000,66.000) {$3$};
\node[] at (40.000,66.000) {0};
\node[] at (62.000,66.000) {3};
\node[] at (84.000,66.000) {6};
\node[] at (106.000,66.000) {9};
\node[] at (128.000,66.000) {12};
\node[] at (150.000,66.000) {15};
\node[] at (172.000,66.000) {18};
\draw[nttblue,fill=nttblue!12,line width=.65pt] (185.000,59.500) rectangle (203.000,72.500);
\node[nttblue] at (194.000,66.000) {\textbf{21}};
\node[] at (-6.000,51.000) {$4$};
\node[] at (11.000,51.000) {$4$};
\node[] at (40.000,51.000) {0};
\node[] at (62.000,51.000) {4};
\node[] at (84.000,51.000) {8};
\node[] at (106.000,51.000) {12};
\node[] at (128.000,51.000) {16};
\node[] at (150.000,51.000) {20};
\node[] at (172.000,51.000) {24};
\node[] at (194.000,51.000) {28};
\node[] at (-6.000,36.000) {$5$};
\node[] at (11.000,36.000) {$5$};
\node[] at (40.000,36.000) {0};
\draw[nttblue,fill=nttblue!12,line width=.65pt] (53.000,29.500) rectangle (71.000,42.500);
\node[nttblue] at (62.000,36.000) {\textbf{5}};
\node[] at (84.000,36.000) {10};
\node[] at (106.000,36.000) {15};
\node[] at (128.000,36.000) {20};
\node[] at (150.000,36.000) {25};
\node[] at (172.000,36.000) {30};
\node[] at (194.000,36.000) {35};
\node[] at (-6.000,21.000) {$6$};
\node[] at (11.000,21.000) {$6$};
\node[] at (40.000,21.000) {0};
\node[] at (62.000,21.000) {6};
\node[] at (84.000,21.000) {12};
\node[] at (106.000,21.000) {18};
\node[] at (128.000,21.000) {24};
\node[] at (150.000,21.000) {30};
\node[] at (172.000,21.000) {36};
\node[] at (194.000,21.000) {42};
\node[] at (-6.000,6.000) {$7$};
\node[] at (11.000,6.000) {$7$};
\node[] at (40.000,6.000) {0};
\node[] at (62.000,6.000) {7};
\node[] at (84.000,6.000) {14};
\node[] at (106.000,6.000) {21};
\node[] at (128.000,6.000) {28};
\node[] at (150.000,6.000) {35};
\node[] at (172.000,6.000) {42};
\node[] at (194.000,6.000) {49};
\draw[] (30.000,-1.000)--(205.000,-1.000);
\node[] at (345.000,163.000) {(b) $S_sK_k\bmod 64$ \quad (18 roots)};
\node[] at (226.000,125.000) {$k$};
\node[] at (243.000,125.000) {$K_k$};
\node[] at (258.000,146.000) {$s$};
\node[] at (272.000,146.000) {$0$};
\node[] at (272.000,128.000) {$0$};
\node[] at (294.000,146.000) {$1$};
\node[] at (294.000,128.000) {$1$};
\node[] at (316.000,146.000) {$2$};
\node[] at (316.000,128.000) {$2$};
\node[] at (338.000,146.000) {$3$};
\node[nttblue] at (338.000,128.000) {$-5$};
\node[] at (360.000,146.000) {$4$};
\node[] at (360.000,128.000) {$4$};
\node[] at (382.000,146.000) {$5$};
\node[] at (382.000,128.000) {$5$};
\node[] at (404.000,146.000) {$6$};
\node[nttblue] at (404.000,128.000) {$-2$};
\node[] at (426.000,146.000) {$7$};
\node[nttblue] at (426.000,128.000) {$-1$};
\draw[black!24,line width=.3pt] (262.000,119.000)--(232.000,142.000);
\node[] at (257.000,130.000) {$S_s$};
\draw[black!24,line width=.3pt] (261.000,137.000)--(437.000,137.000);
\draw[] (262.000,119.000)--(437.000,119.000);
\draw[] (262.000,119.000)--(262.000,-1.000);
\node[] at (226.000,111.000) {$0$};
\node[] at (243.000,111.000) {$0$};
\node[] at (272.000,111.000) {0};
\node[] at (294.000,111.000) {0};
\node[] at (316.000,111.000) {0};
\node[] at (338.000,111.000) {0};
\node[] at (360.000,111.000) {0};
\node[] at (382.000,111.000) {0};
\node[] at (404.000,111.000) {0};
\node[] at (426.000,111.000) {0};
\node[] at (226.000,96.000) {$1$};
\node[] at (243.000,96.000) {$1$};
\node[] at (272.000,96.000) {0};
\node[] at (294.000,96.000) {1};
\node[] at (316.000,96.000) {2};
\node[] at (338.000,96.000) {59};
\node[] at (360.000,96.000) {4};
\node[] at (382.000,96.000) {5};
\node[] at (404.000,96.000) {62};
\node[] at (426.000,96.000) {63};
\node[] at (226.000,81.000) {$2$};
\node[] at (243.000,81.000) {$2$};
\node[] at (272.000,81.000) {0};
\node[] at (294.000,81.000) {2};
\node[] at (316.000,81.000) {4};
\node[] at (338.000,81.000) {54};
\node[] at (360.000,81.000) {8};
\node[] at (382.000,81.000) {10};
\node[] at (404.000,81.000) {60};
\node[] at (426.000,81.000) {62};
\node[] at (226.000,66.000) {$3$};
\node[nttblue] at (243.000,66.000) {$-5$};
\node[] at (272.000,66.000) {0};
\node[] at (294.000,66.000) {59};
\node[] at (316.000,66.000) {54};
\node[] at (338.000,66.000) {25};
\node[] at (360.000,66.000) {44};
\node[] at (382.000,66.000) {39};
\node[] at (404.000,66.000) {10};
\draw[nttblue,fill=nttblue!12,line width=.65pt] (417.000,59.500) rectangle (435.000,72.500);
\node[nttblue] at (426.000,66.000) {\textbf{5}};
\node[] at (226.000,51.000) {$4$};
\node[] at (243.000,51.000) {$4$};
\node[] at (272.000,51.000) {0};
\node[] at (294.000,51.000) {4};
\node[] at (316.000,51.000) {8};
\node[] at (338.000,51.000) {44};
\node[] at (360.000,51.000) {16};
\node[] at (382.000,51.000) {20};
\node[] at (404.000,51.000) {56};
\node[] at (426.000,51.000) {60};
\node[] at (226.000,36.000) {$5$};
\node[] at (243.000,36.000) {$5$};
\node[] at (272.000,36.000) {0};
\draw[nttblue,fill=nttblue!12,line width=.65pt] (285.000,29.500) rectangle (303.000,42.500);
\node[nttblue] at (294.000,36.000) {\textbf{5}};
\node[] at (316.000,36.000) {10};
\node[] at (338.000,36.000) {39};
\node[] at (360.000,36.000) {20};
\node[] at (382.000,36.000) {25};
\node[] at (404.000,36.000) {54};
\node[] at (426.000,36.000) {59};
\node[] at (226.000,21.000) {$6$};
\node[nttblue] at (243.000,21.000) {$-2$};
\node[] at (272.000,21.000) {0};
\node[] at (294.000,21.000) {62};
\node[] at (316.000,21.000) {60};
\node[] at (338.000,21.000) {10};
\node[] at (360.000,21.000) {56};
\node[] at (382.000,21.000) {54};
\node[] at (404.000,21.000) {4};
\node[] at (426.000,21.000) {2};
\node[] at (226.000,6.000) {$7$};
\node[nttblue] at (243.000,6.000) {$-1$};
\node[] at (272.000,6.000) {0};
\node[] at (294.000,6.000) {63};
\node[] at (316.000,6.000) {62};
\node[] at (338.000,6.000) {5};
\node[] at (360.000,6.000) {60};
\node[] at (382.000,6.000) {59};
\node[] at (404.000,6.000) {2};
\node[] at (426.000,6.000) {1};
\draw[] (262.000,-1.000)--(437.000,-1.000);
\end{tikzpicture}
\caption{Central exponents of a 64-point cyclic NTT. Each cell contains $S_sK_k\bmod 64$ for column $s$ and row $k$. The margins give the representatives $S_s$ and $K_k$. The two outlined cells share exponent 5 in (b).}\label{fig:example}
\end{figure}

We call the set of distinct central factors the \emph{central dictionary}. Four-step GPU kernels often use a positional table with one word per position~\cite{ozcan,cudazkp}. A half-period table exploits the change of sign over half a root period~\cite{imhalf,liang}. In a two-path pipeline, Zhang et al.\ redistribute twiddles across stages and reduce the central table to $N/2$ entries~\cite{bsr}. Removing duplicate values can shrink a table further, but the number of duplicates depends on the indexing. At $2^{24}$ points, a square cyclic NTT has 3,902,357 distinct factors under natural indexing and 2,009,954 under centered indexing.

A circuit can store fewer values by generating each factor from smaller tables. Recursive NTTs generate sequences from initial roots~\cite{kocer}, and segmented generators multiply the roots for two exponent digits~\cite{allam,brinich}. Both methods require arithmetic to reconstruct a factor. For direct lookup, the challenge is to minimize storage while supplying a complete factor for each coefficient. The choice of origins couples the positions. In Figure~\ref{fig:example}, replacing $3$ by $-5$ affects the entire row $k=3$. A choice that merges two entries can separate others.

\paragraph{Our contributions.}
We choose the row and column origins jointly and show when the resulting dictionary saves memory in a complete NTT core.
\begin{enumerate}
\item \textbf{Exact minimum central dictionaries.}
We derive the minimum for every power-of-two rectangular decomposition of a cyclic or negacyclic NTT. Even with arbitrary port partitions and link permutations, the transform matrix forces the two passes to group indices by residue class. A \emph{reference port} in each short transform then fixes every central factor up to sign. This is an input in the first pass or an output in the second whose coefficients are all $\pm1$. Signed powers of five attain the bound with complete factors. For the $2^{24}$-point cyclic example, the minimum is 30,696 factors, a $65.5\times$ reduction from centered indexing. For square splits, the ratio grows without bound even after deduplication.

\item \textbf{Optimal transform shapes.}
A balanced split minimizes the cyclic dictionary. In a negacyclic NTT, every row frequency is odd. The optimal rectangle has $\Theta(\log N)$ times as many columns as rows, reducing the minimum from $\Theta(\sqrt N\log N)$ for a square to $\Theta(\sqrt{N\log N})$. Sharing a dictionary across stages can change the best split. At 65,536 points, switching from $1024\times64$ to $512\times128$ adds two central entries but saves 188 entries in the all-stage dictionary.

\item \textbf{All-stage optimality and phase reassignment.}
For cyclic NTTs with ordinary local roots, the central dictionary covers every short stage up to sign for \emph{any} choice of origins. Signed powers of five also support both directions with the same origins. Moving phases across butterflies~\cite{haynal,johnson} or between passes~\cite{basalisc} can remove the reference ports. On the fixed cyclic radix-two graph, we prove that signed powers of five minimize nontrivial multiplications under the original short-stage storage budget. A smaller central or all-stage dictionary requires more short-stage entries or more nontrivial multiplications. At 65,536 points with a square split and the same short-stage budget, even 255 extra multiplications per frame cannot lower the 1,392-entry minimum.

\item \textbf{Vector and streaming implementations.}
Aligning the twiddle and transpose banks reduces the LUTs used as distributed RAM by $72.2\%$ in a 128-lane FPGA core at unchanged latency. In matched two-path pipelines, endpoint buffering outweighs the savings at 4,096 points. At 65,536 points, the complete core saves $28.6\%$ of its block memory at two coefficients per cycle. We run a full-packing CKKS bootstrap in software using the native output order. In a replay model of its transform requests, a 1\,MiB root store holds all 30 padded prime images, compared with six under ideal centered indexing.
\end{enumerate}

\section{Central twiddle factors in two NTT schedules}\label{sec:origins}
\subsection{Origin shifts in a four-step NTT}
For a cyclic NTT of length $N=AB$, where $A=2^p$, $B=2^q$ and $p,q\ge1$, let $\omega$ be a primitive $N$th root in the underlying finite field. We use positive exponents for the forward transform and write the input index as $s+At$ and the output index as $k+B\ell$, with $0\le s,\ell<A$ and $0\le t,k<B$. Setting $\xi_B=\omega^A$ and $\xi_A=\omega^B$ gives the four-step factorization~\cite{bailey}
\[
 \omega^{(s+At)(k+B\ell)}
 =\xi_B^{tk}\,\omega^{sk}\,\xi_A^{s\ell}.
\]
The first pass computes a length-$B$ transform for each column $s$ and the second a length-$A$ transform for each row $k$. Their common link carries $\omega^{sk}$ under natural indexing.

Independent shifts of the column and row origins replace $s$ and $k$ by representatives $S_s=s+A\alpha_s$ and $K_k=k+B\beta_k$, whose product satisfies
\[
 S_sK_k\equiv sk+A\alpha_s k+B\beta_k s \pmod N .
\]
Loading position $t$ from $(t+\alpha_s)\bmod B$ contributes a factor $\xi_B^{-\alpha_s k}$ in the first pass, canceling the first extra phase in $\omega^{S_sK_k}$. The second extra phase, $\xi_A^{s\beta_k}$, changes output $\ell$ to the value at $\ell+\beta_k$. Storing it at $k+B((\ell+\beta_k)\bmod A)$ completes the shift. Both offsets therefore act on coefficient addresses and remain valid for the inverse transform, in which $\omega^{-1}$ reverses all phases and normalization by $N^{-1}$ is applied separately.

\subsection{The central stage of a two-path pipeline}
\begin{figure}[tbp]\centering
\input{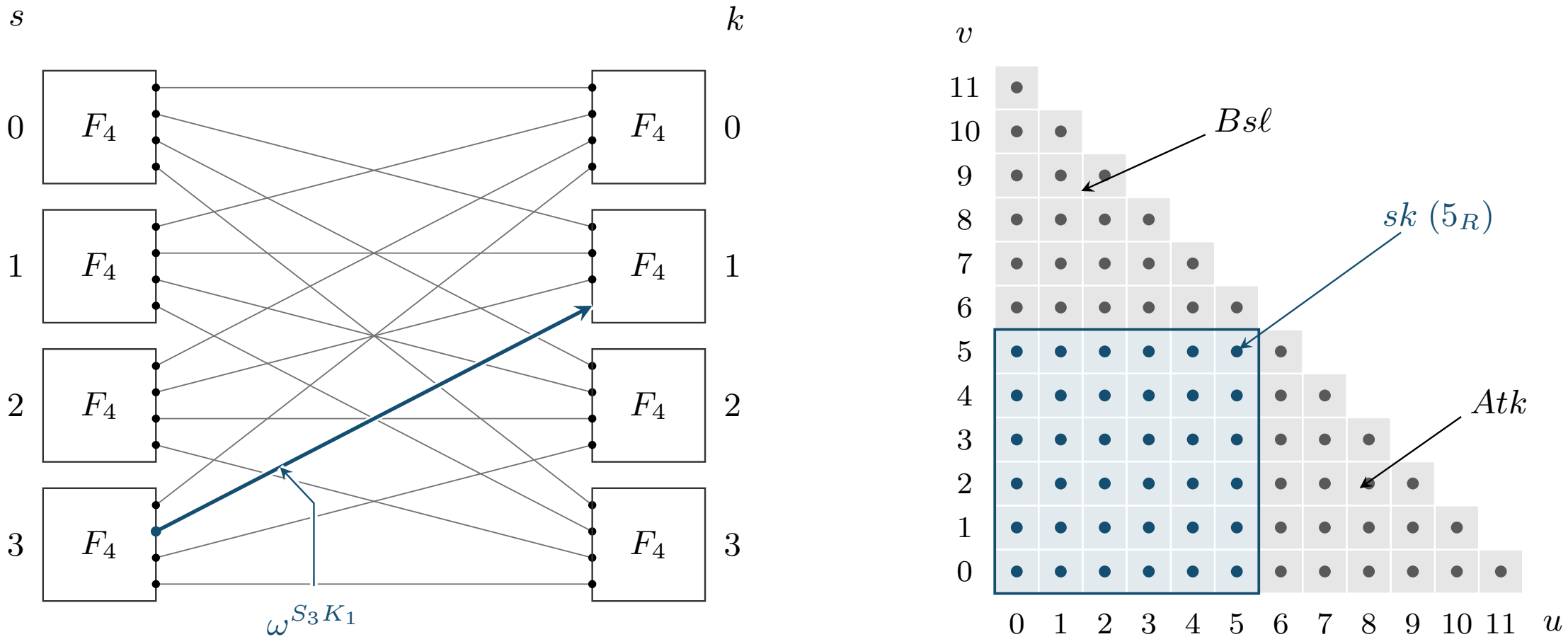}
\caption{The central product in two schedules. (a) Each length-four transform $F_4$ on the left sends one value to each transform on the right. The highlighted link carries the factor $\omega^{S_3K_1}$. (b) A dot at $(u,v)$ denotes the term $2^{u+v}i_u o_v$. The $6\times6$ square contributes $sk$ at stage $5_R$ under natural indexing. The two triangles belong to the short transforms. Terms with $u+v\ge12$ vanish modulo $4096$.}\label{fig:centralcut}
\end{figure}

Zhang et al.~\cite[Algorithm~2 and Eq.~(22)]{bsr} use a binary subscript representation (BSR) for the twiddles in a multipath delay commutator (MDC). In their two-path schedule, let $N=2^n$, $c=\lceil n/2\rceil$, $A=2^{n-c}$ and $B=2^c$. The bits of the natural input and output indices are denoted by $i_u$ and $o_v$, respectively. At stage $c-1$, the left exponent is zero and the right exponent is the product of the two low-bit slices $i_{n-c-1:0}$ and $o_{c-1:0}$,
\[
 d^{((c-1)_R)}=\sum_{u=0}^{n-c-1}\sum_{v=0}^{c-1}2^{u+v}i_u o_v
 =\left(\sum_u2^ui_u\right)\left(\sum_v2^vo_v\right)=sk.
\]
Earlier stages contribute $Atk$ and later stages contribute $Bs\ell$. The high-input, high-output term $ABt\ell$ vanishes modulo $N$. At 4,096 points the product $i_{5:0}o_{5:0}$ occurs at $5_R$, after the sixth butterfly on each path and before bit reversal~\cite[Figs.~17(d) and 19(d)]{bsr}. Figure~\ref{fig:centralcut} identifies the same central product in both schedules. The pipeline visits the pairs $(s,k)$ in stream order, so replacing $sk$ by $S_sK_k$ requires the same two endpoint shifts and preserves every short-stage twiddle.

\subsection{Negacyclic NTTs}
For a primitive $2N$th root $\psi$, evaluation at $\psi^{2j+1}$ combines a negacyclic first pass with a cyclic second pass. The odd row frequencies change both the admissible representatives and the central factor to
\[
 S_s=s+A\alpha_s,\qquad T_k=2k+1+2B\beta_k,\qquad \psi^{S_sT_k}.
\]
Since a shift of $B$ positions negates the entire column, the first pass loads position $t$ from $x_{s+A((t+\alpha_s)\bmod B)}$ with sign $(-1)^{\lfloor(t+\alpha_s)/B\rfloor}$, taking $\alpha_s$ modulo $2B$. This signed shift contributes $\psi^{-A\alpha_s(2k+1)}$ in the first pass. After cancellation the remaining phase is $\psi^{2B\beta_k s}$, so the cyclic output shift applies with $\omega=\psi^2$.

\paragraph{Counting convention.}
A dictionary entry is one distinct, complete field element requested by the lookup. We count unity whenever requested, even when the circuit bypasses it. Physical storage is measured in words, including any padding or replication required by the access schedule. Since the root is primitive, counting dictionary entries amounts to counting exponents modulo the root order. When field negation is free, we count \emph{sign classes} $\{z,-z\}$ by reducing exponents modulo half that order.

\subsection{Constraints imposed by the transform matrix}\label{sec:wiring}
To determine how much of this structure follows from the transform itself, we allow the first pass to consist of $A$ independent linear maps of size $B$ and the second of $B$ independent maps of size $A$. A permutation of $N$ scalar links connects the passes, with one central factor per link. A link carries one value per frame and may share a physical wire with other links. We allow arbitrary partitions of the external indices, permutations of the ports and signs at each port.

We call an input of a first-pass map a reference input if its column consists of $\pm1$ entries, and define a reference output of a second-pass map by the same condition on its row. These \emph{reference ports} correspond to $t=0$ and $\ell=0$ in the short transforms above. The signs can vary within a column or row. The rank-one structure of Fourier submatrices~\cite{delvaux} determines the partitions before we use the reference ports.

\begin{lemma}[Forced partitions and central factors]\label{lem:forced}
Let $\epsilon=0$ for cyclic evaluation and $\epsilon=1$ for negacyclic evaluation, with $\zeta$ primitive of order $2^\epsilon N$. Even without reference ports, if this network computes the matrix $M_{y,x}=\zeta^{x(2^\epsilon y+\epsilon)}$, its first-pass input sets are the residue classes modulo $A$ and its second-pass output sets are the residue classes modulo $B$, up to relabeling. If each map has a reference port, its index selects a representative $x_s\equiv s\bmod A$ or $y_k\equiv k\bmod B$. The central coefficients then satisfy
\[
 c_{sk}=\pm\zeta^{x_s(2^\epsilon y_k+\epsilon)} .
\]
\end{lemma}
\begin{proof}
Let $X$ and $Y$ be the input and output sets of a first-pass map and a second-pass map. Since every entry of $M$ is nonzero and exactly $AB$ links connect the $AB$ pairs of maps, each pair has a unique link. The submatrix $M_{Y,X}$ therefore factors through one scalar and has rank one. Cancellation of the common twist in its vanishing two-by-two minors gives
\[
 N\mid(x-x')(y-y')\qquad(x,x'\in X,\ y,y'\in Y).
\]
Let $d$ be the gcd of $N$ and all differences within $X$, and $e$ the corresponding gcd for $Y$. By B\'ezout's identity $N\mid de$. All $B$ inputs in $X$ lie in one class modulo $d$, so $d\le N/B=A$. Likewise $e\le B$. Equality is forced in both bounds, and the sets exhaust their classes.

Let $x_s$ and $y_k$ be the external indices of the chosen reference ports. The unique path from input $x_s$ to output $y_k$ multiplies the link coefficient by two signs and any external signs. Reading that matrix entry gives the claimed product simultaneously for every link.
\end{proof}

Lemma~\ref{lem:forced} reduces the optimization over linear maps and link permutations to a choice of one representative per row and column. Ordinary short NTTs attain the bound derived below. Section~\ref{sec:private} treats phase assignments that change the reference-port coefficients.

\section{Minimum twiddle dictionaries and their optimality}
\subsection{Exact minimum central dictionaries}

The residue classes in Lemma~\ref{lem:forced} constrain the products that can coincide under a change of origins. For each nonzero column $s$, the valuation $a=\vval(s)$, where $\vval$ denotes the 2-adic valuation, is invariant under the shift $s\mapsto S_s$. The same holds for $b=\vval(k)$ on nonzero cyclic rows, whereas every negacyclic frequency has $b=0$. Products with a common valuation $d=a+b$ form a \emph{layer}. Distinct layers remain disjoint even after identifying field negatives.

With $\epsilon$ as in Lemma~\ref{lem:forced}, the odd parts of the representatives project onto all odd residues modulo $2^u$ and $2^v$, where $u=p-a$ and $v=q+\epsilon-b$. The admissible pairs satisfy $0\le a<p$ and $0\le b<q$ in the cyclic case, with $b$ fixed at zero in the negacyclic case. The contribution of a pair is governed by
\[
 F(u,v)=2^{\max(u,v)-1}+\max\{0,2^{\min(u,v)-1}-2\}.
\]

\begin{theorem}[Exact minimum with or without free negation]\label{thm:minimum}
Among the two-pass networks of Lemma~\ref{lem:forced} with reference ports and $A,B\ge2$, the minimum central dictionary size, counting unity whenever requested, is
\[
 1+\sum_{d}\max_{\substack{a+b=d\\a,b\ {\rm admissible}}} F(u,v),
\]
where $d$ ranges over the attainable valuations. For $A_{\max}=\max(A,B)$ and $B_{\min}=\min(A,B)$, the two minima are
\begin{equation}\label{eq:closed-rectangles}
\begin{aligned}
D_{\rm cyc}(A,B)&=(1+\log_2 B_{\min})A_{\max}/2+B_{\min}-2\log_2 B_{\min},\\
D_{\rm odd}(A,B)&=A+(B-2)\log_2 A+1 .
\end{aligned}
\end{equation}
Signed powers of five attain both minima with ordinary short transforms. The counts are identical for complete factors and for sign classes.
\end{theorem}

For $A=B=M=2^m$ with $m\ge2$, the cyclic and negacyclic counts specialize to $(m+3)M/2-2m$ and $(m+1)M-2m+1$, respectively. The maximum within each layer suffices because a single choice of representatives makes the product set of a maximizing pair contain the products of every other pair in that layer.

\paragraph{Construction by signed powers of five.}
For $u\ge2$, the decomposition $(\Z/2^u\Z)^\times=\{\pm1\}\times\langle5\rangle$ allows the odd parts of both coordinates to be indexed by a sign and a consecutive range of integers. With compatible integer representatives across widths, multiplication of the odd parts reduces to addition of their indices, so that the same index sum $h=i+j$ governs both the number of distinct products and the lookup addresses in Section~\ref{sec:vector-supply}. Successive squaring gives $\vval(5^{2^j}-1)=j+2$, so the integers $\pm5^i$, $0\le i<2^{u-2}$, exhaust all odd residues modulo $2^u$, with powers of five covering the residues congruent to one modulo four and their negatives covering the remainder. For $u=1$ the sole representative is $+1$. Retaining the chosen integers at full precision and restoring the factors $2^a$ and $2^b$ on the two axes gives the following form for every nonzero product,
\begin{equation}\label{eq:address}
   2^d \sigma 5^h \pmod {2^\epsilon N},\qquad
   h=i+j,\qquad \sigma\in\{+1,-1\}.
\end{equation}
Here $\sigma$ acts on the exponent, so opposite signs give reciprocal field elements, whereas field negation adds half the root order to the exponent.

\begin{proof}[Proof of Theorem~\ref{thm:minimum}]
For each admissible pair $(a,b)$, Lemma~\ref{lem:stabilizer} in Appendix~\ref{app:bounds} establishes a lower bound of $F(u,v)$ distinct sign classes for arbitrary representatives. Its proof uses the projection of the odd parts onto the larger residue group to control the stabilizer of their product set. Since $d\le p+q+\epsilon-2$, reduction modulo half the root order preserves each valuation, so the largest of these bounds in each layer contributes independently to the sum.

In the cyclic case, the representatives at $(0,0)$ are multiples of $A$ and $B$, forcing the zero exponent. In the negacyclic case, every exponent in column zero is divisible by $2^p$ and hence lies outside the nonzero-column layers. The additional term in the lower bound therefore counts one class outside the nonzero-coordinate layers, and choosing zero representatives realizes this class as unity in both transform types.

For the matching upper bound, the indices $i,j$ in~\eqref{eq:address} range over consecutive integers starting at zero. When $u,v\ge2$, their sums cover $2^{u-2}+2^{v-2}-1$ indices with both signs. A width of one contributes only $+1$ on that axis. In both cases there are at most $F(u,v)$ products, and the signed intervals at fixed $d$ are nested, including the possible singleton $+1$. Choosing zero for each zero coordinate adds only unity. The construction thus attains the sign-class lower bound with complete factors. Appendix~\ref{app:bounds} evaluates the layer sums in~\eqref{eq:closed-rectangles}.
\end{proof}

The improvement over deduplication persists asymptotically. On a square split, Ford's multiplication-table estimate~\cite{ford} implies that the ratio of either the natural or the centered dictionary size to the minimum grows without bound for both transform types (Appendix~\ref{app:dedup}). Even with free field negation, centered indexing retains all of its distinct factors.

\subsection{Optimal rectangular splits}\label{sec:shapes}

Theorem~\ref{thm:minimum} fixes the factorization $N=AB$. At fixed $N=2^L$, exchanging the axes of a cyclic transform preserves the admissible valuation pairs up to transposition. Assuming $p\ge q$ by symmetry, increasing the longer dimension from $2^p$ to $2^{p+1}$ while halving the shorter one increases the count in~\eqref{eq:closed-rectangles} by
\[
    (q-1)2^{p-1}-2^{q-1}+2>0,\qquad p\ge q\ge2.
\]
The most balanced admissible split, with $|p-q|\le1$, therefore minimizes the cyclic dictionary.

For negacyclic evaluation, every frequency representative $T_k$ is odd, so products from a column of valuation $a$ remain in layer $a$ across all $B$ frequencies. The contribution of the frequency axis thus recurs in each of the $p$ column layers, giving
\[
 D_{\rm odd}(2^p,2^{L-p})=2^p+p(2^{L-p}-2)+1.
\]
Increasing $p$ by one enlarges the column axis while reducing the number of frequencies contributing to each layer. The resulting change in dictionary size is
\[
 \Delta(p)=2^p-(p-1)2^{L-p-1}-2.
\]
Since $\Delta(1)=0$ and the differences increase strictly for $p\ge2$, the sign of $\Delta(p)$ determines the optimal split subject to the admissible short-transform lengths.

Balancing the leading terms $A$ and $B\log_2 A$ gives an optimal aspect ratio $A/B=\Theta(\log N)$, with
\[
 A=\Theta(\sqrt{N\log N}),\qquad B=\Theta(\sqrt{N/\log N}).
\]
The minimum consequently falls from $\Theta(\sqrt N\log N)$ on a square to $\Theta(\sqrt{N\log N})$ on the optimal rectangle. Appendix~\ref{app:shape} establishes these bounds and gives the constrained optimum under a common length limit.

\begin{figure}[tbp]\centering\begin{tikzpicture}[x=1pt,y=1pt,>=stealth,line width=.45pt,every node/.style={font=\footnotesize,inner sep=0pt,outer sep=0pt}]
\draw[] (21.500,21.000)--(24.000,21.000);
\node[anchor=east,font=\scriptsize] at (19.000,21.000) {0};
\draw[black!18,line width=.3pt] (24.000,45.000)--(205.000,45.000);
\draw[] (21.500,45.000)--(24.000,45.000);
\node[anchor=east,font=\scriptsize] at (19.000,45.000) {15};
\draw[black!18,line width=.3pt] (24.000,69.000)--(205.000,69.000);
\draw[] (21.500,69.000)--(24.000,69.000);
\node[anchor=east,font=\scriptsize] at (19.000,69.000) {30};
\draw[black!18,line width=.3pt] (24.000,93.000)--(205.000,93.000);
\draw[] (21.500,93.000)--(24.000,93.000);
\node[anchor=east,font=\scriptsize] at (19.000,93.000) {45};
\draw[black!18,line width=.3pt] (24.000,117.000)--(205.000,117.000);
\draw[] (21.500,117.000)--(24.000,117.000);
\node[anchor=east,font=\scriptsize] at (19.000,117.000) {60};
\draw[line width=.55pt] (24.000,117.000)--(24.000,21.000)--(205.000,21.000);
\draw[] (29.000,21.000)--(29.000,18.500);
\node[font=\scriptsize] at (29.000,12.000) {12};
\draw[] (63.200,21.000)--(63.200,18.500);
\node[font=\scriptsize] at (63.200,12.000) {16};
\draw[] (97.400,21.000)--(97.400,18.500);
\node[font=\scriptsize] at (97.400,12.000) {20};
\draw[] (131.600,21.000)--(131.600,18.500);
\node[font=\scriptsize] at (131.600,12.000) {24};
\draw[] (165.800,21.000)--(165.800,18.500);
\node[font=\scriptsize] at (165.800,12.000) {28};
\draw[] (200.000,21.000)--(200.000,18.500);
\node[font=\scriptsize] at (200.000,12.000) {32};
\draw[black,line width=.65pt,dash pattern=on 4pt off 2pt] (37.550,39.757)--(54.650,45.538)--(71.750,50.382)--(88.850,54.489)--(105.950,58.005)--(123.050,61.043)--(140.150,63.689)--(157.250,66.012)--(174.350,68.065)--(191.450,69.893);
\draw[fill=white,line width=.65pt] (35.550,37.757) rectangle (39.550,41.757);
\draw[fill=white,line width=.65pt] (52.650,43.538) rectangle (56.650,47.538);
\draw[fill=white,line width=.65pt] (69.750,48.382) rectangle (73.750,52.382);
\draw[fill=white,line width=.65pt] (86.850,52.489) rectangle (90.850,56.489);
\draw[fill=white,line width=.65pt] (103.950,56.005) rectangle (107.950,60.005);
\draw[fill=white,line width=.65pt] (121.050,59.043) rectangle (125.050,63.043);
\draw[fill=white,line width=.65pt] (138.150,61.689) rectangle (142.150,65.689);
\draw[fill=white,line width=.65pt] (155.250,64.012) rectangle (159.250,68.012);
\draw[fill=white,line width=.65pt] (172.350,66.065) rectangle (176.350,70.065);
\draw[fill=white,line width=.65pt] (189.450,67.893) rectangle (193.450,71.893);
\draw[nttblue,line width=.85pt] (29.000,56.881)--(46.100,61.831)--(63.200,66.015)--(80.300,73.299)--(97.400,79.337)--(114.500,84.414)--(131.600,88.734)--(148.700,92.450)--(165.800,95.677)--(182.900,98.506)--(200.000,101.003);
\draw[nttblue,fill=nttblue] (29.000,56.881) circle (1.85pt);
\draw[nttblue,fill=nttblue] (46.100,61.831) circle (1.85pt);
\draw[nttblue,fill=nttblue] (63.200,66.015) circle (1.85pt);
\draw[nttblue,fill=nttblue] (80.300,73.299) circle (1.85pt);
\draw[nttblue,fill=nttblue] (97.400,79.337) circle (1.85pt);
\draw[nttblue,fill=nttblue] (114.500,84.414) circle (1.85pt);
\draw[nttblue,fill=nttblue] (131.600,88.734) circle (1.85pt);
\draw[nttblue,fill=nttblue] (148.700,92.450) circle (1.85pt);
\draw[nttblue,fill=nttblue] (165.800,95.677) circle (1.85pt);
\draw[nttblue,fill=nttblue] (182.900,98.506) circle (1.85pt);
\draw[nttblue,fill=nttblue] (200.000,101.003) circle (1.85pt);
\draw[nttblue,line width=.85pt] (38.000,111.000)--(59.000,111.000);
\draw[nttblue,fill=nttblue] (48.500,111.000) circle (1.85pt);
\node[anchor=west] at (64.000,111.000) {Even $L$};
\draw[black,line width=.65pt,dash pattern=on 4pt off 2pt] (38.000,98.000)--(59.000,98.000);
\draw[fill=white,line width=.65pt] (46.500,96.000) rectangle (50.500,100.000);
\node[anchor=west] at (64.000,98.000) {Odd $L$};
\node[] at (115.000,132.000) {Saving over balanced split (\%)};
\node[] at (115.000,-4.000) {(a) $L=\log_2 N$};
\draw[] (255.500,21.000)--(258.000,21.000);
\node[anchor=east,font=\scriptsize] at (253.000,21.000) {0};
\draw[black!18,line width=.3pt] (258.000,48.429)--(439.000,48.429);
\draw[] (255.500,48.429)--(258.000,48.429);
\node[anchor=east,font=\scriptsize] at (253.000,48.429) {50};
\draw[black!18,line width=.3pt] (258.000,75.857)--(439.000,75.857);
\draw[] (255.500,75.857)--(258.000,75.857);
\node[anchor=east,font=\scriptsize] at (253.000,75.857) {100};
\draw[black!18,line width=.3pt] (258.000,103.286)--(439.000,103.286);
\draw[] (255.500,103.286)--(258.000,103.286);
\node[anchor=east,font=\scriptsize] at (253.000,103.286) {150};
\draw[line width=.55pt] (258.000,117.000)--(258.000,21.000)--(439.000,21.000);
\draw[] (268.000,21.000)--(268.000,18.500);
\node[font=\scriptsize] at (268.000,12.000) {10};
\draw[] (294.833,21.000)--(294.833,18.500);
\node[font=\scriptsize] at (294.833,12.000) {11};
\draw[] (321.667,21.000)--(321.667,18.500);
\node[font=\scriptsize] at (321.667,12.000) {12};
\draw[] (348.500,21.000)--(348.500,18.500);
\node[font=\scriptsize] at (348.500,12.000) {13};
\draw[] (375.333,21.000)--(375.333,18.500);
\node[font=\scriptsize] at (375.333,12.000) {14};
\draw[] (402.167,21.000)--(402.167,18.500);
\node[font=\scriptsize] at (402.167,12.000) {15};
\draw[] (429.000,21.000)--(429.000,18.500);
\node[font=\scriptsize] at (429.000,12.000) {16};
\draw[black!60,line width=.8pt] (268.000,21.000)--(268.000,111.429);
\draw[fill=white,line width=.65pt] (266.000,109.429) rectangle (270.000,113.429);
\draw[black!60,line width=.8pt] (294.833,21.000)--(294.833,71.545);
\draw[fill=white,line width=.65pt] (292.833,69.545) rectangle (296.833,73.545);
\draw[black!60,line width=.8pt] (321.667,21.000)--(321.667,50.198);
\draw[fill=white,line width=.65pt] (319.667,48.198) rectangle (323.667,52.198);
\draw[black!60,line width=.8pt] (348.500,21.000)--(348.500,40.085);
\draw[fill=white,line width=.65pt] (346.500,38.085) rectangle (350.500,42.085);
\draw[nttblue,line width=.8pt] (375.333,21.000)--(375.333,37.837);
\draw[nttblue,fill=nttblue] (375.333,37.837) circle (1.85pt);
\draw[black!60,line width=.8pt] (402.167,21.000)--(402.167,43.173);
\draw[fill=white,line width=.65pt] (400.167,41.173) rectangle (404.167,45.173);
\draw[black!60,line width=.8pt] (429.000,21.000)--(429.000,59.181);
\draw[fill=white,line width=.65pt] (427.000,57.181) rectangle (431.000,61.181);
\node[nttblue] at (371.000,94.000) {30,693};
\draw[nttblue,->] (371.000,87.000)--(375.333,41.837);
\node[] at (348.000,132.000) {$D_{\rm odd}(A,B)$ (thousands)};
\node[] at (348.000,-4.000) {(b) $p=\log_2 A$ at $N=2^{24}$};
\end{tikzpicture}
\caption{Negacyclic dictionary size from~\eqref{eq:closed-rectangles}. (a) Reduction from $p=\lceil L/2\rceil$ to the best split at fixed $L$. (b) Varying $p$ at $L=24$ gives a minimum of 30,693 entries at $A=2^{14}$ and $B=2^{10}$.}\label{fig:shapefrontier}\end{figure}
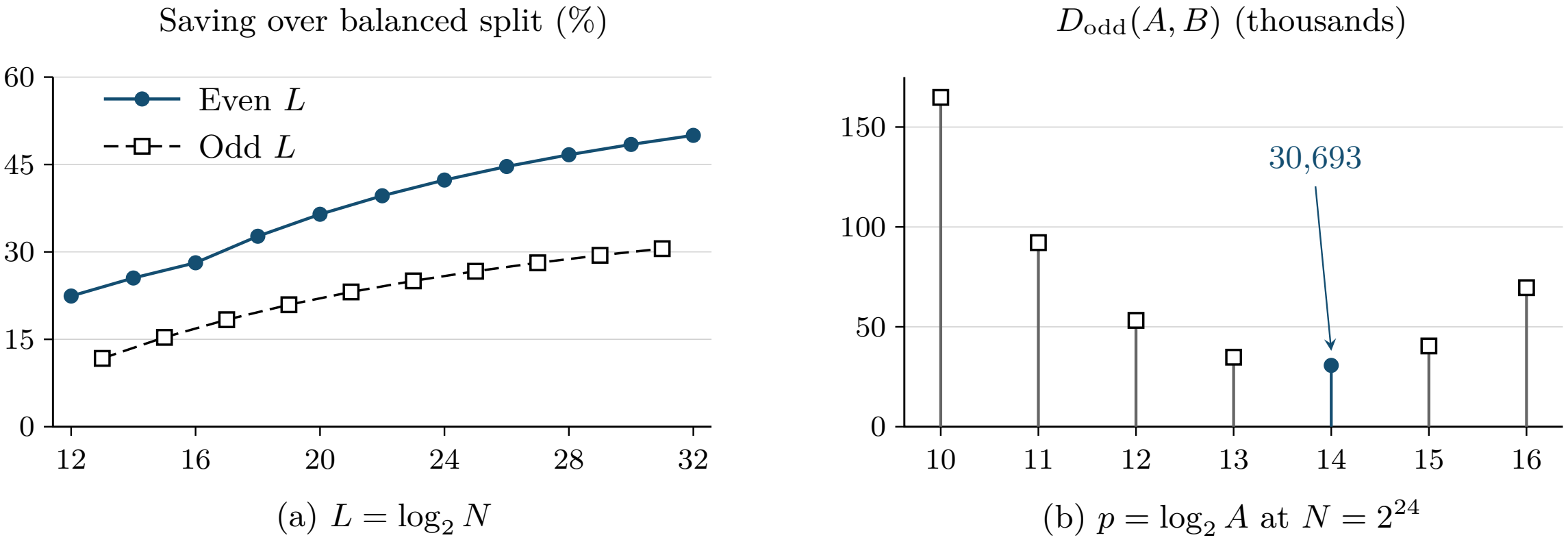

At $N=2^{24}$, increasing the maximum short-transform length from 4,096 to 8,192 reduces the minimum from 53,225 to 34,791 entries at $8192\times2048$. A limit of 16,384 admits the unconstrained optimum of 30,693 entries at $16384\times1024$ (Figure~\ref{fig:shapefrontier}). Reversing the two dimensions increases the count by a factor of $5.37$ to 164,845, although both orientations have the same cyclic minimum of 91,116.

\subsection{Sharing across stages and directions}\label{sec:union}

The preceding optimization assigns the entire cost of a root to the central stage. When the short transforms draw from the same memory, the incremental cost of a central factor depends on whether a local stage already requests its sign class. The cyclic central dictionary covers both local subgroups, whereas the extent of the overlap in a negacyclic NTT depends on the orientation and aspect ratio of the decomposition.

We count each sign class once across all stages, including unity, and treat inverse normalization separately.

\begin{corollary}[Coverage of short stages and bidirectional sharing]\label{cor:union}
For cyclic NTTs with ordinary local roots, \emph{every choice of origins} yields a central dictionary containing all short-stage roots up to sign. With signed powers of five, the central dictionary is also closed under inversion up to sign with the same origins in both directions. Thus the minimum all-stage dictionary size is $D_{\rm cyc}(A,B)$ for one direction or both.

For a negacyclic NTT, suppose the short stages together with unity request exactly the local subgroups generated by $\psi^A$ and $\psi^{2B}$, up to sign. With $d_\star=\min(p,q+1)$ the corresponding minimum is
\[
 D_{\rm all,odd}=N/2^{d_\star}+\sum_{d=0}^{d_\star-1} F(p-d,q+1).
\]
The signed-power construction attains this minimum for both directions with a common dictionary.
\end{corollary}

\begin{proof}
For cyclic evaluation, sign classes correspond to exponents modulo $N/2$. In column $s=A/2$, the representative $S_{A/2}$ is an odd multiple of $A/2$. As the even rows $k=2t$ vary, the residues $K_{2t}/2\equiv t\pmod{B/2}$ exhaust all classes modulo $B/2$. Hence the products $S_{A/2}K_{2t}$ cover every multiple of $A$ modulo $N/2$, independently of the chosen origins. Interchanging the axes gives every multiple of $B$, establishing coverage of both short-transform subgroups.

In the signed-power construction, each nonzero representative has its negative on the same axis except at the highest valuation. An opposite representative on either axis supplies the inverse central factor. When both coordinates have the highest valuation, their product is $N/4$, which is congruent to its negative modulo $N/2$. Since the zero exponent is invariant under inversion, the union of forward and inverse requests across all stages attains the central lower bound.

For negacyclic evaluation, sign classes correspond to exponents modulo $N$. The two local subgroups are nested, and their union consists of the $N/2^{d_\star}$ multiples of $2^{d_\star}$. This union contains the entire zero column and every central layer of valuation $d\ge d_\star$. Each remaining layer lies outside the union and contributes at least $F(p-d,q+1)$ classes by Lemma~\ref{lem:stabilizer}, with $a=d$ and $b=0$. Signed powers attain these bounds simultaneously, and the pairing of opposite odd-frequency representatives supplies the inverse requests in the transposed schedule.
\end{proof}

The negacyclic request model holds, for example, when the first pass uses exponents $A2^j(2i+1)$ for $0\le j<q$, $0\le i<B/2^{j+1}$, and the cyclic second pass includes $2Bi$ for $0\le i<A/2$. At 65,536 points, the central minimum of 1,645 entries occurs at $1024\times64$, where the short stages require 317 additional classes. Changing the split to $512\times128$ increases the central count by two to 1,647 but reduces the number of additional classes to 127. The shared dictionary therefore falls from 1,962 to 1,774 entries, a net saving of 188 before bank replication or depth rounding.

\paragraph{Fixed and direction-dependent origins.}
Cyclic coverage holds independently of the construction that minimizes the central dictionary. Inverse closure with fixed origins requires an additional symmetry. On a $4\times4$ cyclic split, natural indexing attains the six-class forward minimum $\{0,1,2,3,4,6\}\bmod8$, but the union with its inverse contains eight classes. If the two directions may use different origins, reflecting the column representatives while retaining $K_k$ gives
\begin{equation}\label{eq:reflect}
 S'_s=-S_{(-s\bmod A)}\equiv s\pmod A,\qquad
 -S'_sK_k=S_{(-s\bmod A)}K_k\pmod N .
\end{equation}

This reflection permutes the forward requests even when the lookup supplies complete field elements, at the cost of changing the corresponding endpoint offsets (Appendix~\ref{sec:adjacent}).

\subsection{Phase reassignment under storage and multiplication constraints}\label{sec:private}

Corollary~\ref{cor:union} retains the original short-stage twiddle distributions. Reassigning phases between the central links and adjacent butterflies can alter the local root sets and remove the reference ports on which Theorem~\ref{thm:minimum} relies. To quantify the resulting tradeoff, we fix the cyclic radix-two graph, its wire permutations and the locations of its multipliers. The first pass weights lower outputs and the second weights lower inputs, with unit weights on the butterflies adjacent to the central lookup. We allow arbitrary $N$th roots in the existing multiplier slots, independent origin shifts and free field negation.

A \emph{stage-local table} stores one entry per sign class requested by that stage modulo $Q=N/2$, including unity whenever requested and excluding replication. Let $S_{\rm loc}$ denote the sum of these table sizes over the short stages and $W$ the number of multiplications per frame by factors outside $\{1,-1\}$ across all stages, including the central stage. Inverse normalization remains separate.

\begin{theorem}[Optimality under phase reassignment]\label{thm:private}
For $A=2^p$, $B=2^q$, $p,q\ge1$, impose the storage and multiplication budgets of the original schedule,
\[
 S_{\rm loc}\le A+B-4,\qquad W\le W_0=N((p+q)/2-1)+1 .
\]
The minimum central dictionary size and the minimum all-stage dictionary size both equal $D_{\rm cyc}(A,B)$ in~\eqref{eq:closed-rectangles}. The minimum sum of stage-local table sizes, including the central table, is $D_{\rm cyc}(A,B)+A+B-4$. These minima hold for one direction and for shared forward and inverse tables with the multiplication budget applied per direction.
\end{theorem}

The storage constraint is restrictive because every weighted stage requests at least one full coset of a local root subgroup, and the sum of these lower bounds exhausts the budget. Moving a coset outside its subgroup eliminates every unity request at that stage, increasing the number of nontrivial multiplications by more than the central stage can recover. Within the original subgroups, the perturbed central products preserve enough low bits for the layer bound to survive (Appendix~\ref{app:private}).

At $A=B=256$, the distinction between shared and stage-local storage amounts to 1,392 classes in a shared dictionary versus $1{,}392+508=1{,}900$ stage-local entries. The minimum cost of moving a coset also determines how far the multiplication budget can increase while preserving both dictionary minima.

\begin{corollary}[Minimum multiplication count and stability of the dictionary]\label{cor:stable}
On the same cyclic graph, impose only $S_{\rm loc}\le A+B-4$. The minimum number of nontrivial multiplications per frame is $W_0$. For every assignment with
\[
 W<W_0+(A+B)/2,
\]
the central dictionary contains all short-stage roots up to sign. For any multiplication budget from $W_0$ through $W_0+(A+B)/2-1$, both dictionary minima remain $D_{\rm cyc}(A,B)$, also for shared forward and inverse tables with the budget applied per direction.
\end{corollary}

For $A=B=256$, even 255 extra multiplications per frame leave the 1,392-entry minimum unchanged. The threshold of 256 is tight for shifting a coset outside its original subgroup, although a smaller dictionary may require a larger increase (Appendix~\ref{app:threshold}).

\begin{table}[htbp]\centering\small
\caption{The 64-point example revisited. Each row implements both directions on the same butterfly graph. Bold entries exceed a budget. Appendix~\ref{app:reassign} describes the two reassignments and their resource counts.}\label{tab:two-costs}
\begin{tabular}{lrrrrr}\toprule
Assignment & Central & All-stage union & $S_{\rm loc}$ & Total entries & $W$\\\midrule
Signed powers & 18 & 18 & 12 & 30 & 129\\
Additional short-stage entries & 12 & 16 & \textbf{16} & 28 & 129\\
Additional multiplications & 16 & 17 & 12 & 28 & \textbf{153}\\\bottomrule
\end{tabular}
\end{table}

\paragraph{Relaxing individual budgets.}
The two alternative assignments in Table~\ref{tab:two-costs} reduce the total number of stage-local entries from 30 to 28 on the same 64-point butterfly graph. One preserves the multiplication count by allocating four additional short-stage entries, whereas the other preserves the short-stage storage budget at a cost of 24 additional multiplications per frame. Both assignments also reduce the all-stage union, although the reduction in shared storage need not extend to the sum of the individual table sizes at larger transform lengths (Appendix~\ref{app:reassign}). The FPGA comparisons retain the original short-stage twiddles to isolate the effect of the central indexing scheme.

\paragraph{Negacyclic interfaces.}
With a separate input twist followed by the cyclic butterfly graph, the corresponding constraints preserve $D_{\rm odd}$ for $A\le B$ even when the twist slots can change. A feasible reassignment at $16\times8$ reduces the central count from 41 to 31, illustrating the importance of the orientation (Appendix~\ref{app:oddprivate}). The reference-port bound also extends to a fused negacyclic interface in which the first radix-two stage of the second pass shares the central multiplication~\cite{autonest}. Allowing the two butterfly outputs to exchange addresses restores the minimum $D_{\rm odd}(A,B)$ even under independent exchanges at each butterfly (Appendix~\ref{app:fusion}).

\section{Vector and streaming implementations}\label{sec:vector-supply}
The minimum dictionary translates into a single physical copy only if all requests for a given root reach the same bank and simultaneous reads respect the available ports. Equation~\eqref{eq:address} identifies each nonzero exponent by its valuation $d$, sign $\sigma$ and index sum $h=i+j$. We use $h$ to select the transpose bank and place a multiplier at its write port. A single rotation then delivers each coefficient to its root and its destination bank.

\subsection{Conflict-free full-vector reads}\label{sec:fullvector}
In a square negacyclic NTT with $M=128$, matching the vector width of F1's 16K configuration~\cite{f1}, a forward vector fixes a column $s$ and requests all 128 frequencies $k$ in natural order, whereas an inverse vector fixes $k$ and requests the reciprocal factors for $s=0,\ldots,127$. The inverse also reverses the short transforms and endpoint operations and applies the normalization $N^{-1}$.

The signed-power representatives have the form $S_s=\eta 2^a5^i$ for $s\ne0$ and $T_k=\tau5^j$, with $\eta,\tau\in\{1,-1\}$ and $0\le j<64$. Consecutive ranges for the column layers start at offsets
\[
 (O_0,O_1,O_2,O_3,O_4,O_5,O_6)=(0,32,48,56,60,62,63).
\]
Each bank has a logical address comprising a sign bit and the six-bit index $(O_a+i+j)\bmod64$. The forward sign is $\eta\tau$ and the inverse sign is $-\eta\tau$. A forward vector at $s\ne0$ visits every index with both signs. For an inverse vector the ranges of $O_a+i$ partition the integers from 0 to 63. Except for the final layer, each index occurs with both column signs. With column zero bypassed, adding $j$ simply rotates these ranges, so each bank serves at most one request per vector in either direction.

Within a bank, sums $h<64$ use address $a$, leaving address 7 for overflow. If layer $a$ has $L_a$ distinct unsigned column indices, its overflow indices $h-64$ run from 0 to $L_a-2$. The resulting bank indices $O_a,\ldots,O_a+L_a-2$ lie in disjoint layer intervals. Wiring unity directly leaves 1,010 of the 1,011 entries in Theorem~\ref{thm:minimum} to store. With seven live words in 14 banks and eight in the remaining 114, uniform bank depths require 1,024 words, or 4\,KiB per 32-bit modulus.

The same representatives also allow shorter column axes to reuse the banked \emph{root image}, which stores the dictionary for one modulus. With compatible primitive roots, every $A\times128$ image for $A\in\{8,16,32,64\}$ embeds into the $128\times128$ image by mapping column $s$ to $s(128/A)$ while retaining the frequency representative. The resulting exponent scaling by $128/A$ selects the required primitive $2AB$th root. Each mode retains its own short-stage schedule and output order.

\subsection{Alignment of root and transpose banks}
F1 uses an SRAM-fed central multiplier and a buffered quadrant-swap transpose between decimation-in-time (DIT) and decimation-in-frequency (DIF) kernels~\cite[Figs.~7--8]{f1}. Its 16-point example groups $x_0,x_4,x_8,x_{12}$. We use independent short-transform pages and a banked transpose at 128 lanes. The positional and minimum designs share the same coefficient and evaluation ports, arithmetic and multiplier pipelines.

For $A=B=128$, the signs are encoded as $\eta=(-1)^e$ and $\tau=(-1)^f$. The column and frequency codes are $c=64e+O_a+i$ and $v=64f+j$, with the unused code $c=127$ reserved for $s=0$.

\paragraph{Tiled transpose.}
For $P\in\{4,8,16,32,64\}$, each entry in a $P\times P$ tile maps to bank $(c+v)\bmod P$. A write at fixed $v$ spans $P$ consecutive column codes, whereas a read at fixed $c$ spans $P$ consecutive frequency codes. Both sets visit every bank once (Figure~\ref{fig:native-banks}). For each nonzero exponent the bank is $(O_a+h)\bmod P$, independent of how $h$ splits into $i$ and $j$. The inverse reverses the traversals and flips the frequency sign to select the reciprocal in the same bank. Both designs use the same write and read rotations.

\paragraph{Full-width transpose.}
At 128 lanes the physical bank is $b=(c+v+64\delta)\bmod128$, where $\delta=0$ for the forward transform and $\delta=1$ for the inverse. The low six bits coincide with the logical index. The high bit equals the logical sign bit XOR the carry out of $O_a+h$. This carry depends on the layer and sum, so requests for the same signed exponent reach the same physical bank. Fixing either code and varying the other permutes all 128 banks. The local address remains $a$ for $h<64$ and 7 otherwise. The positional table uses the same bank mapping, with centered odd frequencies to share the image across directions and $c$ as the local address.

Independent coefficient banks allow the first pass to absorb column shifts locally. Writing a natural coefficient at local address $(t-\alpha_s)\bmod B$ and applying its wrap sign presents the correct sequence to the negacyclic kernel. Static column assignments and per-kernel addresses supply the descriptor order. For the independent rows of the second pass, retaining the native output order defined in Section~\ref{sec:native} avoids a final $\beta_k$ lane rotation. The positional design presents the same order by adding the difference between the two row offsets to its local address. On XC7, preserving fixed external port order cost 61,265 logic LUTs for the two endpoints alone and 103,450 for the full interface. Both designs therefore expose the same native order.

\begin{figure}[!t]\centering\begin{tikzpicture}[x=1pt,y=1pt,>=stealth,line width=.45pt,every node/.style={font=\footnotesize,inner sep=0pt,outer sep=0pt}]
\node[] at (28.000,104.000) {$(s,c)$};
\node[] at (108.000,104.000) {$b$};
\node[] at (192.000,104.000) {$(a,\sigma,h)$};
\node[] at (281.000,104.000) {$(c,v)$};
\node[] at (28.000,81.000) {$(2,32)$};
\draw[->,line width=.55pt] (49.000,81.000)--(57.000,81.000)--(92.000,59.000)--(100.000,59.000);
\node[] at (108.000,59.000) {1};
\draw[->,line width=.55pt] (116.000,59.000)--(229.000,59.000);
\node[] at (191.000,68.000) {$(1,+,5)$};
\draw[->,line width=.55pt] (212.000,68.000)--(223.000,68.000)--(230.500,63.500);
\draw[fill=white] (236.000,59.000) circle (7pt);
\node[] at (236.000,59.000) {$\times$};
\draw[->,line width=.55pt] (243.000,59.000)--(259.000,59.000);
\node[] at (281.000,59.000) {$(32,5)$};
\node[] at (28.000,59.000) {$(10,33)$};
\draw[->,line width=.55pt] (49.000,59.000)--(57.000,59.000)--(92.000,37.000)--(100.000,37.000);
\node[] at (108.000,37.000) {2};
\draw[->,line width=.55pt] (116.000,37.000)--(229.000,37.000);
\node[] at (191.000,46.000) {$(1,+,6)$};
\draw[->,line width=.55pt] (212.000,46.000)--(223.000,46.000)--(230.500,41.500);
\draw[fill=white] (236.000,37.000) circle (7pt);
\node[] at (236.000,37.000) {$\times$};
\draw[->,line width=.55pt] (243.000,37.000)--(259.000,37.000);
\node[] at (281.000,37.000) {$(33,5)$};
\node[] at (28.000,37.000) {$(50,34)$};
\draw[->,line width=.55pt,nttblue] (49.000,37.000)--(57.000,37.000)--(92.000,15.000)--(100.000,15.000);
\node[nttblue] at (108.000,15.000) {3};
\draw[->,line width=.55pt,nttblue] (116.000,15.000)--(229.000,15.000);
\node[nttblue] at (191.000,24.000) {$(1,+,7)$};
\draw[->,line width=.55pt] (212.000,24.000)--(223.000,24.000)--(230.500,19.500);
\draw[fill=white] (236.000,15.000) circle (7pt);
\node[] at (236.000,15.000) {$\times$};
\draw[->,line width=.55pt,nttblue] (243.000,15.000)--(259.000,15.000);
\node[nttblue] at (281.000,15.000) {$(34,5)$};
\node[] at (28.000,15.000) {$(122,35)$};
\draw[->,line width=.55pt] (49.000,15.000)--(57.000,15.000)--(92.000,81.000)--(100.000,81.000);
\node[] at (108.000,81.000) {0};
\draw[->,line width=.55pt] (116.000,81.000)--(229.000,81.000);
\node[] at (191.000,90.000) {$(1,+,8)$};
\draw[->,line width=.55pt] (212.000,90.000)--(223.000,90.000)--(230.500,85.500);
\draw[fill=white] (236.000,81.000) circle (7pt);
\node[] at (236.000,81.000) {$\times$};
\draw[->,line width=.55pt] (243.000,81.000)--(259.000,81.000);
\node[] at (281.000,81.000) {$(35,5)$};
\node[] at (150.000,-8.000) {(a) Write at $v=5$ ($k=26$)};
\draw[black!24,line width=.3pt] (312.000,1.000)--(312.000,110.000);
\node[] at (380.000,115.000) {Column code $c$};
\node[] at (323.000,94.000) {$v$};
\node[] at (348.000,94.000) {32};
\node[] at (323.000,74.000) {4};
\node[] at (348.000,74.000) {0};
\node[] at (371.000,74.000) {1};
\draw[draw=none,fill=nttblue!12] (382.500,65.000) rectangle (405.500,83.000);
\node[] at (394.000,74.000) {2};
\node[] at (417.000,74.000) {3};
\node[] at (371.000,94.000) {33};
\node[] at (323.000,56.000) {5};
\draw[draw=none,fill=nttblue!12] (336.500,47.000) rectangle (359.500,65.000);
\node[] at (348.000,56.000) {1};
\draw[draw=none,fill=nttblue!12] (359.500,47.000) rectangle (382.500,65.000);
\node[] at (371.000,56.000) {2};
\draw[draw=none,fill=nttblue!24] (382.500,47.000) rectangle (405.500,65.000);
\node[] at (394.000,56.000) {3};
\draw[draw=none,fill=nttblue!12] (405.500,47.000) rectangle (428.500,65.000);
\node[] at (417.000,56.000) {0};
\node[] at (394.000,94.000) {34};
\node[] at (323.000,38.000) {6};
\node[] at (348.000,38.000) {2};
\node[] at (371.000,38.000) {3};
\draw[draw=none,fill=nttblue!12] (382.500,29.000) rectangle (405.500,47.000);
\node[] at (394.000,38.000) {0};
\node[] at (417.000,38.000) {1};
\node[] at (417.000,94.000) {35};
\node[] at (323.000,20.000) {7};
\node[] at (348.000,20.000) {3};
\node[] at (371.000,20.000) {0};
\draw[draw=none,fill=nttblue!12] (382.500,11.000) rectangle (405.500,29.000);
\node[] at (394.000,20.000) {1};
\node[] at (417.000,20.000) {2};
\draw[] (336.000,85.000)--(429.000,85.000);
\draw[] (336.000,85.000)--(336.000,11.000);
\draw[nttblue,line width=.7pt] (382.500,47.000) rectangle (405.500,65.000);
\node[] at (375.000,-8.000) {(b) Bank $b$};
\end{tikzpicture}
\caption{Four-bank example for a $128\times128$ negacyclic transform. (a) Each incoming coefficient rotates to bank $b=(c+v)\bmod4$, where $(a,\sigma,h)$ identifies the local root. (b) Entries give bank numbers. Writing the shaded row and reading the shaded column each use all four banks once. Their intersection is the product for $s=50$, $k=26$ in bank 3.}\label{fig:native-banks}\end{figure}

\subsection{Port constraints on further compression}

One might attempt to shrink the table below the complete-factor bound of Theorem~\ref{thm:minimum} by storing fewer bases and multiplying each retrieved word by a small root of unity (Appendix~\ref{sec:boundary}), but concurrent requests may then require separate copies of the same base. For a $256\times256$ negacyclic NTT, an eighth-root correction reduces 2,288 nonunity factors to 1,966 distinct bases. With fixed placement in 256 single-read banks, same-cycle requests for complete vectors in both orientations and a single copy of each base in the first two layers, the minimum physical allocation is nevertheless 2,286 live words.

For each frequency sign, the four inverse vectors with frequency indices congruent modulo 32 form a group in which the first two layers occupy three of the four read opportunities in every bank. Repeated requests in the later layers fall within the same group, so a single free read per bank forces replication even when several requests refer to the same base. Only two of the 322 potential word savings survive this constraint (Theorem~\ref{thm:banks}). At eight lanes, distributing the seven affected columns across different beats allows a single pipelined correction unit to serve all requests with one copy of each base. The measured FPGA cores use complete factors.

\subsection{Endpoint permutations in two-path pipelines}\label{sec:stream-origins}

The reversed-input, reversed-output (RR) schedule of Zhang et al.~\cite{bsr} fixes bit-reversed order at both interfaces. Unlike a vector core that retains native order, the pipeline must absorb the origin shifts before returning the stream to its prescribed order. The central cut visits all $AB$ positions with the original short-stage twiddles, so Corollary~\ref{cor:union} gives the exact bidirectional minimum at stage $(c-1)_R$ with a field sign per lookup.

Within each input column, the two lanes differ in the top bit of the bit-reversed short index. Adding the same offset $\alpha_s$ to $t$ and $t+B/2$ preserves their separation modulo $B$, leaving one address in each half of the block. The same argument applies to $\ell$ and $\ell+A/2$ under the output shift $\beta_k$. Two half-block banks at each endpoint therefore serve either ordering of the pair, while alternating short-block pages allow one block to fill as its predecessor drains. Between the endpoints, two axis descriptors determine the layer, sign and index sum for each lane.

\begin{table}[tbp]\centering\small
\caption{Central table sizes for a two-path cyclic NTT, including unity. Natural indexing and the minimum dictionary count sign classes. The natural baseline fixes natural origins in both directions. The reduction factors divide the BSR half-table size and the bidirectional natural count by the minimum, respectively.}\label{tab:mdc-root-words}
\setlength{\tabcolsep}{4.5pt}
\begin{tabular}{rrrrrrr}\toprule
$N$ & BSR half-table & \multicolumn{2}{c}{Natural} & Minimum & \multicolumn{2}{c}{Reduction factor}\\
\cmidrule(lr){3-4}\cmidrule(lr){6-7}
 & & Forward & Both & Both & Half-table & Natural, both\\\midrule
4,096 & 2,048 & 1,073 & 1,616 & 276 & $7.42\times$ & $5.86\times$\\
16,384 & 8,192 & 4,058 & 6,216 & 626 & $13.09\times$ & $9.93\times$\\
65,536 & 32,768 & 15,489 & 24,020 & 1,392 & $23.54\times$ & $17.26\times$\\
\bottomrule\end{tabular}\end{table}

At 4,096 points the BSR distribution has 2,172 base twiddle positions~\cite[Eq.~(23)]{bsr}. Replacing its 2,048-word central term with 276 entries leaves 400 stage-local entries, a $5.43\times$ reduction before replication. All short-stage requests already occur among the 276 central classes. At 65,536 points, even complete deduplication of the natural products in both directions leaves 24,020 classes, $17.26$ times the minimum (Table~\ref{tab:mdc-root-words}). The net saving in the pipeline depends on the cost of enforcing the external order.

\section{Hardware evaluation}\label{sec:eval}

We evaluate the minimum dictionary across both architectural regimes of Section~\ref{sec:vector-supply}: cyclic two-path pipelines on a Virtex-7 device for direct comparison with published streaming cores, and negacyclic vector cores on an Alveo U280 for wide, reloadable datapaths, followed by a direct comparison against online root generation. Complete NTT cores are compared under matched arithmetic, external interfaces and implementation settings, while root suppliers and central datapaths are evaluated separately to isolate the cost of twiddle delivery. Vivado timing results refer to the internal clock after out-of-context routing, with synthesis and pre-placement estimates identified separately. Functional checks use the corresponding RTL and independent arithmetic references, with coverage and implementation details in Appendix~\ref{app:verification}.

\subsection{Transform length and endpoint overhead in two-path pipelines}\label{sec:montpair}

In a two-path pipeline with prescribed input and output order, changing the short-transform origins introduces a storage cost at both endpoints. The central table scales with the number of distinct products, whereas the endpoint buffers accommodate individual short-transform blocks. Their different scaling determines whether a smaller dictionary reduces the block memory of the complete core.

We compare the BSR half-table with the minimum dictionary in matched cyclic pipelines at 4,096 and 65,536 points. Both implementations support forward and normalized inverse NTTs over the 64-bit prime $\rho=16{,}551{,}006{,}122{,}112{,}319{,}489$ and preserve bit-reversed order at both interfaces. Within each pair, a single parameter selects the root supplier while the Montgomery datapaths, butterfly stages and middle reversal remain unchanged. Matching delays in the half-table design equalize the endpoint latencies. The modulus and root images are fixed at implementation time.

\begin{table}[!htb]\centering\small
\caption{Complete two-path cyclic RR cores routed with Vivado 2023.2 on the XC7V585T-3 at 100\,MHz. Each pair uses the same middle reversal, with two pages at 4,096 points and one at 65,536. The memory columns count central root values, axis descriptors, endpoints, middle reversal and total BRAM36 equivalents. Setup and hold slacks are in ns.}\label{tab:mont-pair}
\setlength{\tabcolsep}{2.8pt}
\begin{tabular}{rlrrrrrrrrrr}\toprule
 & & & & & \multicolumn{5}{c}{BRAM36 equivalents} & \multicolumn{2}{c}{Slack}\\
\cmidrule(lr){6-10}\cmidrule(lr){11-12}
$N$ & Table & LUT & FF & DSP & Roots & Axes & Ends & Mid & Total & Setup & Hold\\\midrule
4,096 & Half & 14,412 & 17,611 & 236 & 4 & 0 & 0 & 15 & 19 & $+2.695$ & $+0.060$\\
 & Minimum & 14,188 & 17,582 & 236 & 2 & 0 & 4 & 15 & 21 & $+2.712$ & $+0.060$\\\midrule
65,536 & Half & 22,923 & 22,804 & 308 & 64 & 0 & 0 & 128 & 192 & $+1.140$ & $+0.063$\\
 & Minimum & 21,799 & 22,702 & 308 & 4 & 1 & 4 & 128 & \textbf{137} & $+2.285$ & $+0.073$\\
\bottomrule\end{tabular}
\end{table}

\paragraph{Dependence on transform length.}
Although the transform length increases by a factor of 16, the endpoint permutations occupy four BRAM36 equivalents at both sizes (Table~\ref{tab:mont-pair}). Each endpoint buffers short blocks in two half-block banks, and the increase in short-transform length from 64 to 256 remains within the allocated block capacity. The BSR half-table, in contrast, grows from 2,048 to 32,768 words over the same range.

At 4,096 points, reducing the central table to 276 entries releases only two of its four blocks. The endpoint buffers therefore outweigh the saving in root storage, increasing the complete core from 19 to 21 BRAM36 equivalents despite a $7.42\times$ reduction in the logical table size.

At 65,536 points, the $23.54\times$ reduction in logical table size translates into a $16\times$ reduction in physical root storage, from 64 BRAM36 equivalents to four. Of the 60 blocks released by the central supplier, four support the endpoint permutations and one stores the axis descriptors. The resulting net saving of 55 BRAM36 equivalents reduces the complete core from 192 to 137 blocks ($28.6\%$). The middle reversal alone accounts for 128 of the remaining 137 blocks, which limits the scope for further reductions through central twiddle compression.

\paragraph{Throughput and logic cost.}
All four implementations sustain two coefficients per cycle at 100\,MHz, with frame intervals of 2,048 and 32,768 cycles at the two transform lengths. Alternating forward and inverse frames preserves these intervals because the two directions share the central image and require no intervening reload. At 65,536 points, the minimum design also uses 1,124 fewer LUTs ($4.9\%$), as a reduction of 1,256 shift-register LUTs more than offsets the additional 108 logic LUTs and 24 LUTs used as distributed RAM. Because the half-table baseline includes delay elements for latency matching, the LUT difference also reflects the implementation of these delays, whereas the block-memory comparison separately accounts for root storage, endpoint buffers and axis descriptors. Both designs retain the same 308 DSPs.

\paragraph{Memory allocation at 4,096 points.}
The block-memory penalty at the smaller transform length depends on how the shallow endpoint buffers are implemented. Mapping them to distributed RAM allows the reduction in central storage to translate into a net saving of two BRAM36 equivalents. A separate optimization reuses the middle-reversal page across consecutive frames, releasing a further seven blocks.

With both changes, the 4,096-point core uses ten BRAM36s, 15,126 LUTs, 17,835 FFs and 236 DSPs, and meets a 6.667\,ns period after routing. Relative to the 19-block half-table baseline, the nine-block reduction costs 714 additional LUTs. Only two of these nine blocks are attributable to the choice of origins, which makes the buffer organization material to comparisons across implementations.

\subsection{Vector width and memory mapping}\label{sec:physical}

For a fixed transform length, increasing the vector width distributes the root image across more independently addressed banks. The resulting decrease in bank depth shifts the benefit of compression from block RAM to distributed RAM in the 16,384-point negacyclic cores of Table~\ref{tab:vendor-v3}. Each U280 pair uses the same arithmetic, ports, speed grade and Vivado 2023.2 flow, with a positional baseline that shares one image across directions. Latency includes coefficient loading, both short passes, central multiplication, transposition, native writeback and inverse normalization where applicable, measured from start to last output after configuration.

\begin{figure}[!htbp]
\centering\begin{tikzpicture}[x=1pt,y=1pt,>=stealth,line width=.45pt,every node/.style={font=\footnotesize,inner sep=0pt,outer sep=0pt}]
\node[anchor=west] at (0.000,52.000) {$u$};
\draw[->,line width=.55pt] (8.000,52.000)--(21.000,52.000);
\draw[fill=white] (28.000,52.000) circle (7pt);
\node[] at (28.000,52.000) {$\times$};
\draw[] (1.500,79.000) rectangle (54.500,97.000);
\node[align=center] at (28.000,88.000) {Root RAM};
\draw[->,line width=.55pt] (28.000,79.000)--(28.000,59.000);
\draw[] (35.000,52.000)--(47.000,52.000);
\draw[fill=black] (47.000,52.000) circle (1pt);
\draw[->,line width=.55pt] (47.000,52.000)--(47.000,72.000)--(61.000,72.000);
\draw[] (61.000,60.000) rectangle (119.000,84.000);
\node[align=center] at (90.000,72.000) {Page 0};
\node[] at (90.000,92.000) {$\mathrm{wr}_{0}$};
\draw[->,line width=.55pt] (90.000,88.000)--(90.000,84.000);
\draw[->,line width=.55pt] (119.000,72.000)--(128.000,72.000)--(128.000,62.000)--(139.000,62.000);
\draw[->,line width=.55pt] (47.000,52.000)--(47.000,32.000)--(61.000,32.000);
\draw[] (61.000,20.000) rectangle (119.000,44.000);
\node[align=center] at (90.000,32.000) {Page 1};
\node[] at (90.000,52.000) {$\mathrm{wr}_{1}$};
\draw[->,line width=.55pt] (90.000,48.000)--(90.000,44.000);
\draw[->,line width=.55pt] (119.000,32.000)--(128.000,32.000)--(128.000,42.000)--(139.000,42.000);
\draw[] (139.000,33.000)--(153.000,40.000)--(153.000,64.000)--(139.000,71.000)--(139.000,33.000);
\draw[->,line width=.55pt] (153.000,52.000)--(175.000,52.000);
\node[] at (146.000,21.000) {$\mathrm{rdsel}$};
\draw[->,line width=.55pt] (146.000,28.000)--(146.000,36.500);
\node[] at (89.000,-2.000) {(a) One transpose bank};
\node[anchor=east] at (232.000,62.500) {Page 0};
\node[] at (260.000,84.000) {0};
\draw[fill=nttblue!12] (240.000,51.000) rectangle (280.000,74.000);
\node[nttblue] at (260.000,62.500) {$W(T_0)$};
\node[] at (300.000,84.000) {1};
\draw[fill=white] (280.000,51.000) rectangle (320.000,74.000);
\node[] at (300.000,62.500) {$R(T_0)$};
\node[] at (340.000,84.000) {2};
\draw[fill=nttblue!12] (320.000,51.000) rectangle (360.000,74.000);
\node[nttblue] at (340.000,62.500) {$W(T_2)$};
\node[] at (380.000,84.000) {3};
\draw[fill=white] (360.000,51.000) rectangle (400.000,74.000);
\node[] at (380.000,62.500) {$R(T_2)$};
\node[] at (420.000,84.000) {4};
\draw[black!60,densely dotted] (400.000,51.000) rectangle (440.000,74.000);
\node[anchor=east] at (232.000,39.500) {Page 1};
\draw[black!60,densely dotted] (240.000,28.000) rectangle (280.000,51.000);
\draw[fill=nttblue!12] (280.000,28.000) rectangle (320.000,51.000);
\node[nttblue] at (300.000,39.500) {$W(T_1)$};
\draw[fill=white] (320.000,28.000) rectangle (360.000,51.000);
\node[] at (340.000,39.500) {$R(T_1)$};
\draw[fill=nttblue!12] (360.000,28.000) rectangle (400.000,51.000);
\node[nttblue] at (380.000,39.500) {$W(T_3)$};
\draw[fill=white] (400.000,28.000) rectangle (440.000,51.000);
\node[] at (420.000,39.500) {$R(T_3)$};
\node[anchor=east] at (232.000,84.000) {Interval};
\draw[->,line width=.55pt] (240.000,95.000)--(440.000,95.000);
\node[] at (319.000,-2.000) {(b) Overlapped tile accesses};
\end{tikzpicture}
\caption{Double buffering in the eight-lane vector core. (a) Each bank multiplies the incoming coefficient $u$ by its local root and writes the product to a transpose page. (b) During tile interval $j$, the core writes $T_j$ and reads $T_{j-1}$ from the opposite page.}\label{fig:newstream}
\end{figure}
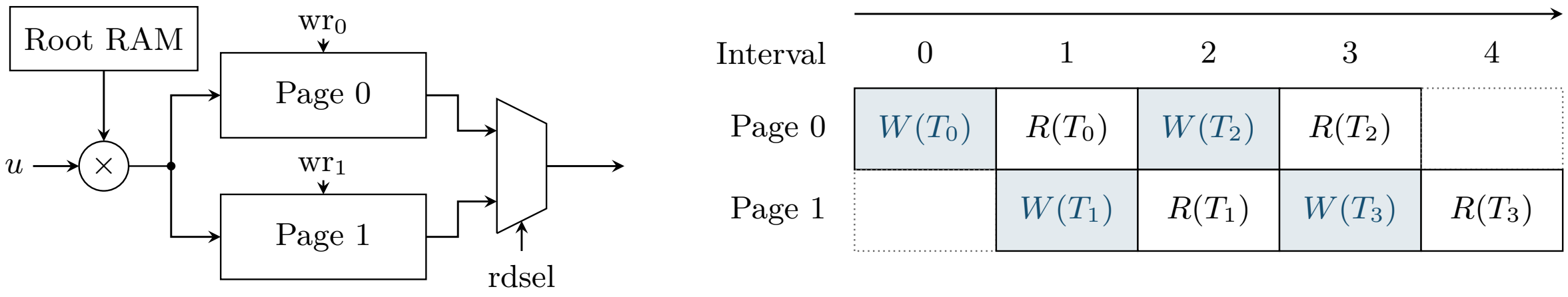

The 128-lane core matches F1's 16K vector width~\cite{f1} and reuses butterfly datapaths across stages. At eight lanes, the streamed variant batches short transforms by stage and overlaps the reads and writes of successive transpose tiles (Figure~\ref{fig:newstream}), whereas a two-path MDC pipelines the butterfly stages themselves.

\begin{table}[!t]\centering\small
\caption{Matched U280 designs after routing at 100\,MHz. LUTRAM is the
subset of total LUTs used as distributed RAM. WNS is worst setup slack.
The 16-slot central datapath includes the transpose. The 64K datapath ends at the coefficient multipliers.}
\label{tab:vendor-v3}
\setlength{\tabcolsep}{2.7pt}\begin{tabular}{llrrrrrr}\toprule
Design & Roots & LUT & LUTRAM & FF & DSP & BRAM36 eq. & WNS (ns)\\\midrule
\multicolumn{8}{l}{\textit{Complete cores}}\\
16K folded 31-bit & positional & 9,678 & 160 & 8,790 & 64 & 49 & 4.353\\
 & minimum & 9,689 & 160 & 8,829 & 64 & 37 & 4.787\\
16K streamed 31-bit & positional & 9,551 & 160 & 8,823 & 64 & 49 & 4.154\\
 & minimum & 9,744 & 160 & 8,865 & 64 & 37 & 4.458\\
16K streamed 62-bit & positional & 25,265 & 288 & 35,836 & 448 & 85.5 & 1.992\\
 & minimum & 25,307 & 288 & 35,951 & 448 & 65.5 & 2.798\\
16K, 128 lanes & positional & 161,306 & 9,216 & 115,059 & 1,024 & 321.5 & 0.244\\
 & minimum & 156,140 & 2,560 & 121,464 & 1,024 & 321.5 & 0.521\\
128 lanes, shared workspace & positional & 148,942 & 9,216 & 114,922 & 1,024 & 193.5 & 0.310\\
 & minimum & 146,793 & 2,560 & 121,712 & 1,024 & 193.5 & 0.348\\[2pt]
\multicolumn{8}{l}{\textit{Central datapaths}}\\
128 lanes, 16 slots & positional & 59,758 & 0 & 49,759 & 512 & 320 & 1.327\\
 & minimum & 71,669 & 9,216 & 58,125 & 512 & 64 & 1.261\\
64K, eight lanes & positional & 7,754 & 0 & 18,141 & 224 & 224 & 3.286\\
 & half-period & 9,005 & 0 & 18,044 & 224 & 112 & 3.243\\
 & segmented & 18,908 & 1,440 & 34,851 & 448 & 0 & 4.204\\
 & minimum & 8,342 & 0 & 18,133 & 224 & 8.5 & 5.853\\
\bottomrule\end{tabular}\end{table}

\paragraph{Shallow banks at full width.}
With one root image, both 128-lane cores process 128 coefficients per active central cycle and finish in 2,847 cycles (28.47\,$\mu$s at 100\,MHz). The minimum dictionary reduces distributed RAM from 9,216 to 2,560 LUTs ($72.2\%$) while leaving block storage and arithmetic unchanged at 321.5 BRAM36 equivalents and 1,024 DSPs. Across the complete core, total LUT use falls by 5,166 at the cost of 6,405 additional FFs. In both designs, routing accounts for about $90\%$ of the critical-path data delay from short-stage root memory to a butterfly DSP.

The last source read precedes the first transpose write, allowing the destination to reuse the addresses in each lane's dual-port work bank. Sharing this workspace halves coefficient storage from 1,015,808 to 507,904 bits and saves 128 BRAM36 equivalents in each core. The dictionary still saves 6,656 distributed-memory LUTs, with a net reduction of 2,149 LUTs and an increase of 6,790 FFs.

\paragraph{Deeper banks at eight lanes.}
The streamed 31-bit cores complete a transform in 41,131 cycles (411.31\,$\mu$s at 100\,MHz), including 2,048 consecutive cycles of central multiplication. With 64 DSPs in each core, the minimum dictionary reduces block storage from 49 to 37 BRAM36 equivalents ($24.5\%$) at a cost of 193 LUTs and 42 FFs. Folding the computation preserves the 12-block saving but increases latency to 54,623 cycles. At 160\,MHz the streamed positional and minimum designs use 48.5 and 36.5 BRAM36 equivalents with setup slacks of $+1.405$ and $+1.490$\,ns, respectively.

For the programmable 62-bit cores, each configuration reloads the modulus $\rho$, short-stage roots, twist and central image. The minimum dictionary reduces configuration time from 16,897 to 1,537 cycles, including 1,024 central writes, while both designs retain a transform latency of 41,260 cycles. The saving of 20 out of 85.5 BRAM36 equivalents ($23.4\%$) costs 42 LUTs and 115 FFs. Both cores use 448 DSPs, with critical paths from short-stage root memory to a butterfly multiplier.

\paragraph{Multiple images at full width.}
Increasing the number of resident images also deepens the banks. In a 128-lane central datapath with 16 reloadable slots, a fixed 31-bit modulus and a transpose, the minimum dictionary reduces block storage from 320 to 64 BRAM36 equivalents at 128 coefficients per enabled cycle. The design uses 9,216 LUTs as RAM and increases total LUT and FF counts by 11,911 and 8,366, respectively. Both variants use 512 DSPs and route within one super logic region, although routing from gather control to a bank output accounts for 8.491 of the 8.720\,ns critical-path data delay in the minimum design. Appendix~\ref{app:fpga} extends the comparison to multiple independent streams.

\subsection{Direct lookup versus online generation}\label{sec:gen}
A segmented generator reduces root storage by decomposing each exponent into two digits and multiplying the corresponding seed roots~\cite{brinich}. For a partition with $b$ low bits, denoted by \emph{split $b$}, a banked table broadcasts the high-digit root to lanes sharing that digit. Direct lookup instead supplies complete factors, eliminating the reconstruction multipliers at the cost of storing more words.

Because both designs share the same coefficient multipliers, comparing their central datapaths isolates the arithmetic and storage costs of root delivery. At 65,536 points, replacing split 10 with eight-lane direct lookup in the U280 central datapath halves DSP use from 448 to 224 and shortens the pipeline from 40 to 22 enabled cycles at a cost of 8.5 additional BRAM36 equivalents.

\paragraph{Eight-lane suppliers on XC7.}
At $N=2^{16}$, both programmable 62-bit suppliers issue eight roots per enabled cycle. Although split 10 requires only 1,152 seed words compared with 2,304 complete words for direct lookup, both suppliers synthesize to eight RAMB36s and the generator also uses 88 RAM32M primitives. Direct lookup reduces logic LUTs from 8,849 to 1,402, FFs from 13,242 to 664 and DSPs from 235 to zero. Root reconstruction alone accounts for 224 DSPs.

\paragraph{Programmable central datapaths on the U280.}
The 64K central datapaths in Table~\ref{tab:vendor-v3} include the common coefficient multipliers. All four designs meet 100\,MHz and issue eight products per enabled cycle. The positional table uses separate forward and inverse images and occupies 224 BRAM36 equivalents. The half-period table derives the second half by field negation~\cite{imhalf} and uses 112. Whereas the minimum dictionary occupies 8.5 BRAM36 equivalents, split 10 stores the seeds in 1,440 distributed-memory LUTs with no block RAM and requires 224 additional DSPs for root reconstruction.

At 160\,MHz the positional, minimum and segmented designs meet timing with $+0.662$, $+2.272$ and $+1.430$\,ns of setup slack. The critical path runs from root memory to a DSP in the positional design and through modulus distribution in the other two. At this frequency direct lookup uses 8.5 more BRAM36 equivalents, 224 fewer DSPs and 10,568 fewer LUTs than segmented generation.

\begin{figure}[!htbp]
\centering\begin{tikzpicture}[x=1pt,y=1pt,>=stealth,line width=.45pt,every node/.style={font=\footnotesize,inner sep=0pt,outer sep=0pt}]
\draw[nttblue,line width=.85pt] (119.000,144.000)--(140.000,144.000);
\draw[nttblue,fill=nttblue] (129.500,144.000) circle (1.85pt);
\node[anchor=west] at (145.000,144.000) {Minimum};
\draw[black,line width=.65pt,dash pattern=on 4pt off 2pt] (231.000,144.000)--(252.000,144.000);
\draw[fill=white,line width=.65pt] (239.500,142.000) rectangle (243.500,146.000);
\node[anchor=west] at (257.000,144.000) {Segmented TFG};
\draw[black!18,line width=.3pt] (19.000,25.500)--(140.000,25.500);
\draw[] (16.500,25.500)--(19.000,25.500);
\node[anchor=east,font=\scriptsize] at (14.000,25.500) {0.5};
\draw[black!18,line width=.3pt] (19.000,43.500)--(140.000,43.500);
\draw[] (16.500,43.500)--(19.000,43.500);
\node[anchor=east,font=\scriptsize] at (14.000,43.500) {2};
\draw[black!18,line width=.3pt] (19.000,61.500)--(140.000,61.500);
\draw[] (16.500,61.500)--(19.000,61.500);
\node[anchor=east,font=\scriptsize] at (14.000,61.500) {8};
\draw[black!18,line width=.3pt] (19.000,79.500)--(140.000,79.500);
\draw[] (16.500,79.500)--(19.000,79.500);
\node[anchor=east,font=\scriptsize] at (14.000,79.500) {32};
\draw[black!18,line width=.3pt] (19.000,97.500)--(140.000,97.500);
\draw[] (16.500,97.500)--(19.000,97.500);
\node[anchor=east,font=\scriptsize] at (14.000,97.500) {128};
\draw[line width=.55pt] (19.000,111.000)--(19.000,21.000)--(140.000,21.000);
\draw[] (24.000,21.000)--(24.000,18.500);
\node[font=\scriptsize] at (24.000,12.000) {4};
\draw[] (51.750,21.000)--(51.750,18.500);
\node[font=\scriptsize] at (51.750,12.000) {8};
\draw[] (79.500,21.000)--(79.500,18.500);
\node[font=\scriptsize] at (79.500,12.000) {16};
\draw[] (107.250,21.000)--(107.250,18.500);
\node[font=\scriptsize] at (107.250,12.000) {32};
\draw[] (135.000,21.000)--(135.000,18.500);
\node[font=\scriptsize] at (135.000,12.000) {64};
\draw[black,line width=.65pt,dash pattern=on 4pt off 2pt] (24.000,54.846)--(51.750,65.676)--(79.500,76.521)--(107.250,89.670)--(135.000,104.867);
\draw[fill=white,line width=.65pt] (22.000,52.846) rectangle (26.000,56.846);
\draw[fill=white,line width=.65pt] (49.750,63.676) rectangle (53.750,67.676);
\draw[fill=white,line width=.65pt] (77.500,74.521) rectangle (81.500,78.521);
\draw[fill=white,line width=.65pt] (105.250,87.670) rectangle (109.250,91.670);
\draw[fill=white,line width=.65pt] (133.000,102.867) rectangle (137.000,106.867);
\draw[nttblue,line width=.85pt] (24.000,26.738)--(51.750,39.026)--(79.500,51.575)--(107.250,63.494)--(135.000,74.993);
\draw[nttblue,fill=nttblue] (24.000,26.738) circle (1.85pt);
\draw[nttblue,fill=nttblue] (51.750,39.026) circle (1.85pt);
\draw[nttblue,fill=nttblue] (79.500,51.575) circle (1.85pt);
\draw[nttblue,fill=nttblue] (107.250,63.494) circle (1.85pt);
\draw[nttblue,fill=nttblue] (135.000,74.993) circle (1.85pt);
\node[] at (79.000,124.000) {Logic LUTs (thousands)};
\node[] at (79.000,-4.000) {(a) Lanes $P$};
\draw[] (171.500,21.000)--(174.000,21.000);
\node[anchor=east,font=\scriptsize] at (169.000,21.000) {0};
\draw[black!18,line width=.3pt] (174.000,42.635)--(295.000,42.635);
\draw[] (171.500,42.635)--(174.000,42.635);
\node[anchor=east,font=\scriptsize] at (169.000,42.635) {500};
\draw[black!18,line width=.3pt] (174.000,64.269)--(295.000,64.269);
\draw[] (171.500,64.269)--(174.000,64.269);
\node[anchor=east,font=\scriptsize] at (169.000,64.269) {1000};
\draw[black!18,line width=.3pt] (174.000,85.904)--(295.000,85.904);
\draw[] (171.500,85.904)--(174.000,85.904);
\node[anchor=east,font=\scriptsize] at (169.000,85.904) {1500};
\draw[black!18,line width=.3pt] (174.000,107.538)--(295.000,107.538);
\draw[] (171.500,107.538)--(174.000,107.538);
\node[anchor=east,font=\scriptsize] at (169.000,107.538) {2000};
\draw[line width=.55pt] (174.000,111.000)--(174.000,21.000)--(295.000,21.000);
\draw[] (179.000,21.000)--(179.000,18.500);
\node[font=\scriptsize] at (179.000,12.000) {4};
\draw[] (206.750,21.000)--(206.750,18.500);
\node[font=\scriptsize] at (206.750,12.000) {8};
\draw[] (234.500,21.000)--(234.500,18.500);
\node[font=\scriptsize] at (234.500,12.000) {16};
\draw[] (262.250,21.000)--(262.250,18.500);
\node[font=\scriptsize] at (262.250,12.000) {32};
\draw[] (290.000,21.000)--(290.000,18.500);
\node[font=\scriptsize] at (290.000,12.000) {64};
\draw[black,line width=.65pt,dash pattern=on 4pt off 2pt] (179.000,26.019)--(206.750,31.168)--(234.500,41.423)--(262.250,61.976)--(290.000,103.125);
\draw[fill=white,line width=.65pt] (177.000,24.019) rectangle (181.000,28.019);
\draw[fill=white,line width=.65pt] (204.750,29.168) rectangle (208.750,33.168);
\draw[fill=white,line width=.65pt] (232.500,39.423) rectangle (236.500,43.423);
\draw[fill=white,line width=.65pt] (260.250,59.976) rectangle (264.250,63.976);
\draw[fill=white,line width=.65pt] (288.000,101.125) rectangle (292.000,105.125);
\draw[nttblue,line width=.85pt] (179.000,21.000)--(206.750,21.000)--(234.500,21.000)--(262.250,21.000)--(290.000,21.000);
\draw[nttblue,fill=nttblue] (179.000,21.000) circle (1.85pt);
\draw[nttblue,fill=nttblue] (206.750,21.000) circle (1.85pt);
\draw[nttblue,fill=nttblue] (234.500,21.000) circle (1.85pt);
\draw[nttblue,fill=nttblue] (262.250,21.000) circle (1.85pt);
\draw[nttblue,fill=nttblue] (290.000,21.000) circle (1.85pt);
\node[] at (234.000,124.000) {DSP48E2};
\node[] at (234.000,-4.000) {(b) Lanes $P$};
\draw[] (326.500,21.000)--(329.000,21.000);
\node[anchor=east,font=\scriptsize] at (324.000,21.000) {0};
\draw[black!18,line width=.3pt] (329.000,42.635)--(450.000,42.635);
\draw[] (326.500,42.635)--(329.000,42.635);
\node[anchor=east,font=\scriptsize] at (324.000,42.635) {8};
\draw[black!18,line width=.3pt] (329.000,64.269)--(450.000,64.269);
\draw[] (326.500,64.269)--(329.000,64.269);
\node[anchor=east,font=\scriptsize] at (324.000,64.269) {16};
\draw[black!18,line width=.3pt] (329.000,85.904)--(450.000,85.904);
\draw[] (326.500,85.904)--(329.000,85.904);
\node[anchor=east,font=\scriptsize] at (324.000,85.904) {24};
\draw[black!18,line width=.3pt] (329.000,107.538)--(450.000,107.538);
\draw[] (326.500,107.538)--(329.000,107.538);
\node[anchor=east,font=\scriptsize] at (324.000,107.538) {32};
\draw[line width=.55pt] (329.000,111.000)--(329.000,21.000)--(450.000,21.000);
\draw[] (334.000,21.000)--(334.000,18.500);
\node[font=\scriptsize] at (334.000,12.000) {4};
\draw[] (361.750,21.000)--(361.750,18.500);
\node[font=\scriptsize] at (361.750,12.000) {8};
\draw[] (389.500,21.000)--(389.500,18.500);
\node[font=\scriptsize] at (389.500,12.000) {16};
\draw[] (417.250,21.000)--(417.250,18.500);
\node[font=\scriptsize] at (417.250,12.000) {32};
\draw[] (445.000,21.000)--(445.000,18.500);
\node[font=\scriptsize] at (445.000,12.000) {64};
\draw[black,line width=.65pt,dash pattern=on 4pt off 2pt] (334.000,31.817)--(361.750,42.635)--(389.500,21.000)--(417.250,21.000)--(445.000,21.000);
\draw[fill=white,line width=.65pt] (332.000,29.817) rectangle (336.000,33.817);
\draw[fill=white,line width=.65pt] (359.750,40.635) rectangle (363.750,44.635);
\draw[fill=white,line width=.65pt] (387.500,19.000) rectangle (391.500,23.000);
\draw[fill=white,line width=.65pt] (415.250,19.000) rectangle (419.250,23.000);
\draw[fill=white,line width=.65pt] (443.000,19.000) rectangle (447.000,23.000);
\draw[nttblue,line width=.85pt] (334.000,42.635)--(361.750,42.635)--(389.500,64.269)--(417.250,107.538)--(445.000,21.000);
\draw[nttblue,fill=nttblue] (334.000,42.635) circle (1.85pt);
\draw[nttblue,fill=nttblue] (361.750,42.635) circle (1.85pt);
\draw[nttblue,fill=nttblue] (389.500,64.269) circle (1.85pt);
\draw[nttblue,fill=nttblue] (417.250,107.538) circle (1.85pt);
\draw[nttblue,fill=nttblue] (445.000,21.000) circle (1.85pt);
\node[] at (389.000,124.000) {BRAM36 equivalents};
\node[] at (389.000,-4.000) {(c) Lanes $P$};
\end{tikzpicture}
\caption{Pre-placement UltraScale+ resource counts for 62-bit suppliers at $N=65{,}536$. Each issues $P$ roots per enabled cycle. The segmented generator uses split 10 throughout. Panel (a) uses a logarithmic scale and excludes LUT RAM and shift registers. At $P=64$, minimum lookup and generation use 576 and 640 distributed-memory primitives, respectively.}\label{fig:lanes-v3}
\end{figure}
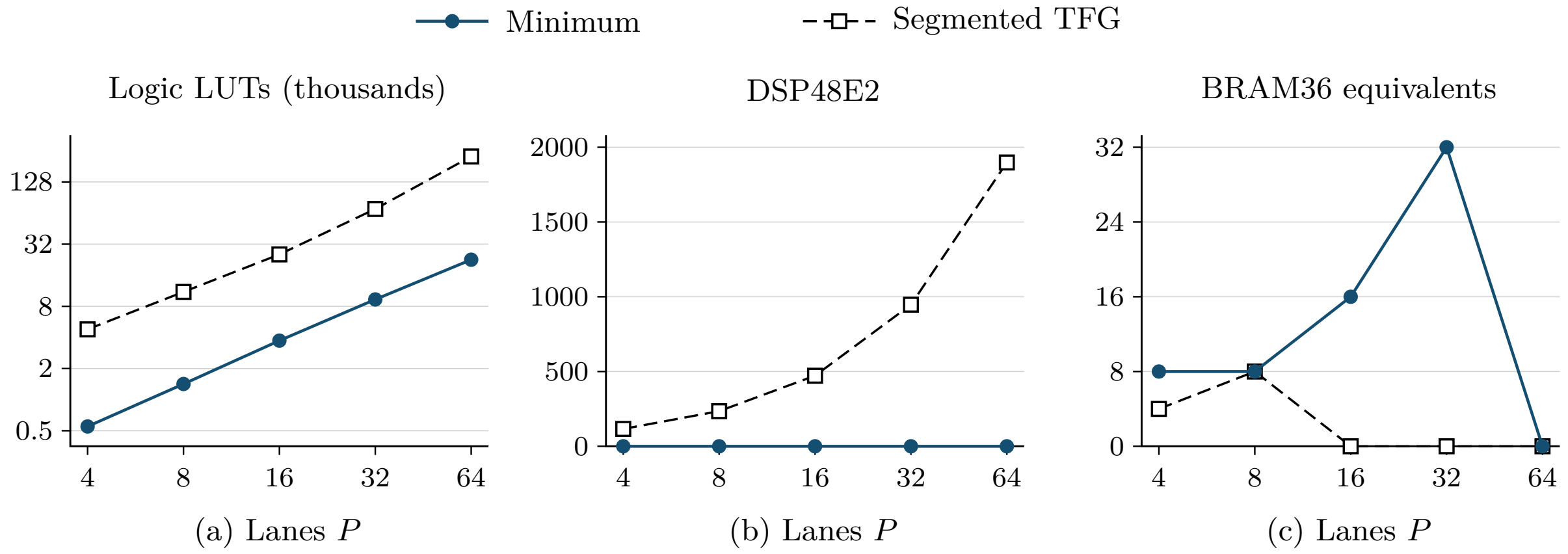

\paragraph{Sensitivity to the digit split.}
The storage mapping depends on both lane count (Figure~\ref{fig:lanes-v3}) and digit width. At eight lanes, switching from split 10 to split 9 trades eight BRAM36s for 72 additional distributed-memory primitives (40 to 112) while reducing DSP use from 459 to 457 (Table~\ref{tab:split-sensitivity}). Appendix~\ref{app:generation} compares additional memory mappings, fixed-prime arithmetic and ASIC component areas.

\subsection{Comparison with published streaming implementations}\label{sec:bsr-stream-comparison}
Published two-path cores for 4,096 coefficients of 64 bits each differ in arithmetic mapping and interface order (Table~\ref{tab:mont64-peer}). The two-path implementation of Zhang et al. accepts and returns coefficients in bit-reversed order for either direction~\cite[Table~II]{bsr}. Proteus uses word-level Montgomery arithmetic on a Virtex-7 485T. Its OP1/2 configuration supports natural-to-reversed and reversed-to-natural transforms. OP7/8 shares a butterfly configuration and its twiddles across directions, using fewer arithmetic resources~\cite[Table~III]{proteus}. We include OP5/6, the smallest of the three Proteus configurations by LUT count.

\begin{table}[!htbp]\centering\small
\caption{Complete 4,096-point, 64-bit, two-path streaming NTTs. The frame interval runs from the start of one transform to the start of the next. For our core the period is the constraint met after out-of-context routing. BRAM is in 36-Kbit equivalents.}\label{tab:mont64-peer}
\setlength{\tabcolsep}{3.2pt}
\begin{tabular}{lrrrrrrrr}\toprule
Design & \shortstack{Period\\(ns)} & \shortstack{Latency\\(cycles)} & \shortstack{Frame interval\\(cycles)} & \shortstack{Rate\\(Gbit/s)} & LUT & FF & DSP & BRAM\\\midrule
BSR MDC & 3.48 & 2,122 & 2,048 & 36.78 & 75,313 & 30,020 & 0 & 11.5\\
Proteus OP1/2 & 6.67 & 4,262 & -- & $19.00^*$ & 28.1k & 22.3k & 240 & 16\\
Proteus OP5/6 & 6.67 & 4,251 & -- & $19.00^*$ & 21.9k & 18.0k & 220 & 16\\
Proteus OP7/8 & 6.67 & 4,286 & -- & $19.00^*$ & 22.5k & 18.0k & 220 & 16\\
This work, one-page MDC & 6.667 & 2,369 & 2,048 & 19.20 & 15,126 & 17,835 & 236 & 10\\
\bottomrule\end{tabular}
\par\smallskip\parbox{.98\linewidth}{\footnotesize $^*$Rate computed at the 150\,MHz target using the reported 2,070 cycles per transform averaged across 100 transforms. Dashes mark unreported frame intervals. Published latencies follow the original sources. For our core, latency is the elapsed time from the first input to the first output. BSR and our core target the XC7V585T-3.}
\end{table}

At a 6.667\,ns period, the optimized core delivers 19.20\,Gbit/s of 64-bit coefficients in a dense stream. It uses 10 BRAM36s and 15.1k LUTs, compared with 16 BRAM36s and 21.9k--28.1k LUTs for the three Proteus configurations. Its 236 DSPs lie between their counts of 220 and 240. BSR delivers the highest reported stream rate in the table, 36.78\,Gbit/s, with zero DSPs and 75.3k LUTs. Because arithmetic mappings differ across published designs, only the paired measurements in Table~\ref{tab:mont-pair} hold the Montgomery datapaths and the middle buffer fixed at each size.

Comparisons at the same transform length also depend on where execution time is measured. AutoNTT-D reports 100,506 transforms/s for a 4,096-point, 64-bit configuration at 250\,MHz on the U50, with 51k LUTs, 52k FFs, 228 DSPs and 38 BRAMs~\cite[Table~IV]{autontt}. Its 9.94\,$\mu$s kernel measurement starts with coefficients and twiddles in off-chip memory and covers the kernel up to completion on the device, whereas the frame intervals in Table~\ref{tab:mont64-peer} refer to successive transforms at a streaming interface.

\paragraph{Scaling to larger transforms.}
At $2^{15}$ to $2^{17}$ points, Zaman et al.\ store the first eleven stages' twiddles and generate later ones from bases~\cite{zaman}. Our two-path schedule stores complete central factors between the short passes. At $2^{16}$ points the complete two-path core in Table~\ref{tab:mont-pair} starts a transform every 32,768 cycles. At 100\,MHz the frame interval is $327.68\,\mu$s and the stream rate is 12.8\,Gbit/s. Allam et al.\ report a $5.12\,\mu$s interval at 400\,MHz on an Alveo V80~\cite{allam}. At 32 coefficients per cycle, the $16\times$ wider interface and $4\times$ higher clock rate account for the $64\times$ difference in frame interval.

\section{Root residency and traffic in homomorphic encryption and proof systems}\label{sec:work}

Bootstrapping in the Cheon--Kim--Kim--Song (CKKS) scheme repeatedly switches among residue primes, each with its own root image, whereas a single large cyclic transform in a proof system can exceed the available root storage. In both settings the traffic saved by compression depends on which images remain resident between uses. We distinguish software execution, modeled image transfers and RTL measurements of the root interface.

\subsection{Native evaluation order for CKKS}\label{sec:native}
In fully homomorphic encryption (FHE), the output memory can absorb the row shifts of a negacyclic NTT by storing evaluations in their order of arrival. An evaluator for CKKS can retain this \emph{native order} across operations by indexing operands, keys, constants and automorphisms consistently. The same permutation applies to all primes in the residue number system (RNS), each of which has its own root image.

For a residue prime $\rho$ and coefficients stored at their natural indices $s+At$, let $\psi_\rho$ be a primitive $2N$th root modulo $\rho$ and $\widehat f_\rho$ the naturally ordered NTT of $f_\rho$. When the second pass writes its output directly to $u=k+B\ell$, the phase cancellation in Section~\ref{sec:origins} gives
\begin{equation}\label{eq:native}
 Y_\rho[k+B\ell]=f_\rho(\psi_\rho^{T_k+2B\ell})=\widehat f_\rho[\pi(k+B\ell)],\quad
 \pi(k+B\ell)=k+B((\ell+\beta_k)\bmod A).
\end{equation}
The offsets $\beta_k$ alone determine $\pi$, and each stored word is exactly the corresponding evaluation. The wrap sign applies to input coefficients, while the factor $N^{-1}$ normalizes the inverse.

Because $\pi$ is common to all primes, pointwise operations preserve alignment across ciphertext components and evaluation keys. Encoded constants require a corresponding change in indexing. In Lattigo's bit-reversed order, the two square roots of $-1$ representing the plaintext constant $i$ occupy opposite halves of the vector. In native order, $T_k+2B\ell\equiv2k+1\bmod4$ for $B\ge2$, so the parity of $k$ selects the appropriate root for complex-scalar operations. Appendix~\ref{app:compat} derives the corresponding automorphism and ring-conversion addresses.

With all four standard-ring transform entry points in Lattigo v6.1.1 replaced and evaluation keys generated in native order, a full-packing software bootstrap restores all 32,768 slots from level 0 to level 10. The maximum and RMS complex errors are $3.48\times10^{-8}$ and $1.04\times10^{-8}$, respectively. Two native runs reproduce the stock sequence of 13,584 residue transforms in stage, direction, degree and modulus, allowing a common dispatch trace to serve as the basis for the capacity comparison.

\subsection{Prime residency across the CKKS modulus chain}\label{sec:fhw}

\paragraph{From logical counts to bank capacity.}
At $N=2^{16}$ the smallest negacyclic central dictionary occurs at $1024\times64$, whereas sharing roots across all stages favors $512\times128$ (Corollary~\ref{cor:union}). A third objective arises when a single copy of the central image must serve either a complete row or a complete column. In the layout of Section~\ref{sec:fullvector} extended to rectangles, the sign selects one half of $K=\max(A,B)$ banks and $(O_a+i+j)\bmod(K/2)$ selects the bank within that half.

If the deepest bank holds $D$ live words, equal depths allocate $KD$ words even when the other banks are only partially occupied. The additional banks required by a longer column axis can therefore outweigh the reduction in distinct roots. Under this single-copy, equal-depth banking scheme, the $256\times256$ split minimizes the allocated word count among the power-of-two rectangles at $N=2^{16}$, requiring 2,304 words before depth rounding (Table~\ref{tab:shape}). Rounding to groups of eight rows increases the allocation to $8K\lceil D/8\rceil=4{,}096$ words, or 32\,KiB per prime at 64 bits per word.

\begin{table}[ht]\centering\small\setlength{\tabcolsep}{4pt}
\caption{Negacyclic rectangles. Central entries include unity. Allocated words
bypass unity and reflect the single-copy, equal-depth banking scheme with bank padding. $B$ indexes the odd-frequency axis.}
\label{tab:shape}
\begin{tabular}{r r r r rr}\toprule
$\log_2N$&Central optimum $A\times B$&Central entries&Equal-depth banks $A\times B$&Words&Padded words\\\midrule
14&$256\times64$&753&$128\times128$&1,024&1,024\\
16&$1024\times64$&1,645&$256\times256$&2,304&4,096\\
17&$1024\times128$&2,285&$512\times256$&4,608&8,192\\\bottomrule
\end{tabular}\end{table}

\paragraph{Whole-image replay.}
The full-packing Lattigo trace~\cite{lattigoboot} comprises 11,703 forward and 1,881 inverse transforms over 26 $Q$ primes and four $P$ primes of 39--62 bits. All 30 padded images occupy 960\,KiB, so a 1\,MiB root store accommodates the entire chain irrespective of dispatch order. Even with free addressing, field negation and perfect packing, centered lookup requires 4.50\,MiB and retains only six images in the same store. The 3.56\,MiB difference in capacity suffices for seven additional 64-bit residue vectors.

\begin{figure}[tbp]\centering
\begin{tikzpicture}[x=1pt,y=1pt,>=stealth,line width=.45pt,every node/.style={font=\footnotesize,inner sep=0pt,outer sep=0pt}]
\draw[nttblue,line width=.85pt] (65.000,158.000)--(86.000,158.000);
\draw[nttblue,fill=nttblue] (75.500,158.000) circle (1.85pt);
\node[anchor=west] at (91.000,158.000) {Minimum};
\draw[black,line width=.65pt,dash pattern=on 4pt off 2pt] (162.000,158.000)--(183.000,158.000);
\draw[fill=white,line width=.65pt] (170.500,156.000) rectangle (174.500,160.000);
\node[anchor=west] at (188.000,158.000) {Centered};
\draw[black!72,line width=.75pt,densely dotted] (265.000,158.000)--(286.000,158.000);
\draw[fill=white,line width=.65pt] (275.500,160.600)--(277.900,156.300)--(273.100,156.300)--cycle;
\node[anchor=west] at (291.000,158.000) {Position (shared)};
\draw[] (18.500,21.000)--(21.000,21.000);
\node[anchor=east,font=\scriptsize] at (16.000,21.000) {0};
\draw[black!18,line width=.3pt] (21.000,37.508)--(209.000,37.508);
\draw[] (18.500,37.508)--(21.000,37.508);
\node[anchor=east,font=\scriptsize] at (16.000,37.508) {5};
\draw[black!18,line width=.3pt] (21.000,54.016)--(209.000,54.016);
\draw[] (18.500,54.016)--(21.000,54.016);
\node[anchor=east,font=\scriptsize] at (16.000,54.016) {10};
\draw[black!18,line width=.3pt] (21.000,70.524)--(209.000,70.524);
\draw[] (18.500,70.524)--(21.000,70.524);
\node[anchor=east,font=\scriptsize] at (16.000,70.524) {15};
\draw[black!18,line width=.3pt] (21.000,87.032)--(209.000,87.032);
\draw[] (18.500,87.032)--(21.000,87.032);
\node[anchor=east,font=\scriptsize] at (16.000,87.032) {20};
\draw[black!18,line width=.3pt] (21.000,103.540)--(209.000,103.540);
\draw[] (18.500,103.540)--(21.000,103.540);
\node[anchor=east,font=\scriptsize] at (16.000,103.540) {25};
\draw[black!18,line width=.3pt] (21.000,120.048)--(209.000,120.048);
\draw[] (18.500,120.048)--(21.000,120.048);
\node[anchor=east,font=\scriptsize] at (16.000,120.048) {30};
\draw[line width=.55pt] (21.000,125.000)--(21.000,21.000)--(209.000,21.000);
\draw[] (26.000,21.000)--(26.000,18.500);
\node[font=\scriptsize] at (26.000,12.000) {1/8};
\draw[] (61.600,21.000)--(61.600,18.500);
\node[font=\scriptsize] at (61.600,12.000) {1/4};
\draw[] (97.200,21.000)--(97.200,18.500);
\node[font=\scriptsize] at (97.200,12.000) {1/2};
\draw[] (132.800,21.000)--(132.800,18.500);
\node[font=\scriptsize] at (132.800,12.000) {1};
\draw[] (168.400,21.000)--(168.400,18.500);
\node[font=\scriptsize] at (168.400,12.000) {2};
\draw[] (204.000,21.000)--(204.000,18.500);
\node[font=\scriptsize] at (204.000,12.000) {4};
\draw[black!72,line width=.75pt,densely dotted] (26.000,21.000)--(61.600,21.000)--(97.200,24.302)--(132.800,27.603)--(168.400,34.206)--(204.000,47.413);
\draw[fill=white,line width=.65pt] (26.000,23.600)--(28.400,19.300)--(23.600,19.300)--cycle;
\draw[fill=white,line width=.65pt] (61.600,23.600)--(64.000,19.300)--(59.200,19.300)--cycle;
\draw[fill=white,line width=.65pt] (97.200,26.902)--(99.600,22.602)--(94.800,22.602)--cycle;
\draw[fill=white,line width=.65pt] (132.800,30.203)--(135.200,25.903)--(130.400,25.903)--cycle;
\draw[fill=white,line width=.65pt] (168.400,36.806)--(170.800,32.506)--(166.000,32.506)--cycle;
\draw[fill=white,line width=.65pt] (204.000,50.013)--(206.400,45.713)--(201.600,45.713)--cycle;
\draw[black,line width=.65pt,dash pattern=on 4pt off 2pt] (26.000,21.000)--(61.600,24.302)--(97.200,30.905)--(132.800,40.810)--(168.400,63.921)--(204.000,106.841);
\draw[fill=white,line width=.65pt] (24.000,19.000) rectangle (28.000,23.000);
\draw[fill=white,line width=.65pt] (59.600,22.302) rectangle (63.600,26.302);
\draw[fill=white,line width=.65pt] (95.200,28.905) rectangle (99.200,32.905);
\draw[fill=white,line width=.65pt] (130.800,38.810) rectangle (134.800,42.810);
\draw[fill=white,line width=.65pt] (166.400,61.921) rectangle (170.400,65.921);
\draw[fill=white,line width=.65pt] (202.000,104.841) rectangle (206.000,108.841);
\draw[nttblue,line width=.85pt] (26.000,34.206)--(61.600,47.413)--(97.200,73.825)--(132.800,120.048)--(168.400,120.048)--(204.000,120.048);
\draw[nttblue,fill=nttblue] (26.000,34.206) circle (1.85pt);
\draw[nttblue,fill=nttblue] (61.600,47.413) circle (1.85pt);
\draw[nttblue,fill=nttblue] (97.200,73.825) circle (1.85pt);
\draw[nttblue,fill=nttblue] (132.800,120.048) circle (1.85pt);
\draw[nttblue,fill=nttblue] (168.400,120.048) circle (1.85pt);
\draw[nttblue,fill=nttblue] (204.000,120.048) circle (1.85pt);
\node[] at (115.000,139.000) {Resident images};
\node[] at (115.000,-4.000) {(a) Root capacity (MiB)};
\draw[black!18,line width=.3pt] (252.000,25.394)--(440.000,25.394);
\draw[] (249.500,25.394)--(252.000,25.394);
\node[anchor=east,font=\scriptsize] at (247.000,25.394) {1};
\draw[black!18,line width=.3pt] (252.000,47.366)--(440.000,47.366);
\draw[] (249.500,47.366)--(252.000,47.366);
\node[anchor=east,font=\scriptsize] at (247.000,47.366) {8};
\draw[black!18,line width=.3pt] (252.000,69.338)--(440.000,69.338);
\draw[] (249.500,69.338)--(252.000,69.338);
\node[anchor=east,font=\scriptsize] at (247.000,69.338) {64};
\draw[black!18,line width=.3pt] (252.000,91.310)--(440.000,91.310);
\draw[] (249.500,91.310)--(252.000,91.310);
\node[anchor=east,font=\scriptsize] at (247.000,91.310) {512};
\draw[black!18,line width=.3pt] (252.000,113.282)--(440.000,113.282);
\draw[] (249.500,113.282)--(252.000,113.282);
\node[anchor=east,font=\scriptsize] at (247.000,113.282) {4096};
\draw[line width=.55pt] (252.000,125.000)--(252.000,21.000)--(440.000,21.000);
\draw[] (257.000,21.000)--(257.000,18.500);
\node[font=\scriptsize] at (257.000,12.000) {1/8};
\draw[] (292.600,21.000)--(292.600,18.500);
\node[font=\scriptsize] at (292.600,12.000) {1/4};
\draw[] (328.200,21.000)--(328.200,18.500);
\node[font=\scriptsize] at (328.200,12.000) {1/2};
\draw[] (363.800,21.000)--(363.800,18.500);
\node[font=\scriptsize] at (363.800,12.000) {1};
\draw[] (399.400,21.000)--(399.400,18.500);
\node[font=\scriptsize] at (399.400,12.000) {2};
\draw[] (435.000,21.000)--(435.000,18.500);
\node[font=\scriptsize] at (435.000,12.000) {4};
\draw[black!72,line width=.75pt,densely dotted] (257.000,118.625)--(292.600,118.625)--(328.200,118.596)--(363.800,117.926)--(399.400,116.611)--(435.000,113.820);
\draw[fill=white,line width=.65pt] (257.000,121.225)--(259.400,116.925)--(254.600,116.925)--cycle;
\draw[fill=white,line width=.65pt] (292.600,121.225)--(295.000,116.925)--(290.200,116.925)--cycle;
\draw[fill=white,line width=.65pt] (328.200,121.196)--(330.600,116.896)--(325.800,116.896)--cycle;
\draw[fill=white,line width=.65pt] (363.800,120.526)--(366.200,116.226)--(361.400,116.226)--cycle;
\draw[fill=white,line width=.65pt] (399.400,119.211)--(401.800,114.911)--(397.000,114.911)--cycle;
\draw[fill=white,line width=.65pt] (435.000,116.420)--(437.400,112.120)--(432.600,112.120)--cycle;
\draw[black,line width=.65pt,dash pattern=on 4pt off 2pt] (257.000,105.899)--(292.600,105.870)--(328.200,104.553)--(363.800,102.539)--(399.400,96.795)--(435.000,70.059);
\draw[fill=white,line width=.65pt] (255.000,103.899) rectangle (259.000,107.899);
\draw[fill=white,line width=.65pt] (290.600,103.870) rectangle (294.600,107.870);
\draw[fill=white,line width=.65pt] (326.200,102.553) rectangle (330.200,106.553);
\draw[fill=white,line width=.65pt] (361.800,100.539) rectangle (365.800,104.539);
\draw[fill=white,line width=.65pt] (397.400,94.795) rectangle (401.400,98.795);
\draw[fill=white,line width=.65pt] (433.000,68.059) rectangle (437.000,72.059);
\draw[nttblue,line width=.85pt] (257.000,87.315)--(292.600,84.524)--(328.200,76.677)--(363.800,24.712)--(399.400,24.712)--(435.000,24.712);
\draw[nttblue,fill=nttblue] (257.000,87.315) circle (1.85pt);
\draw[nttblue,fill=nttblue] (292.600,84.524) circle (1.85pt);
\draw[nttblue,fill=nttblue] (328.200,76.677) circle (1.85pt);
\draw[nttblue,fill=nttblue] (363.800,24.712) circle (1.85pt);
\draw[nttblue,fill=nttblue] (399.400,24.712) circle (1.85pt);
\draw[nttblue,fill=nttblue] (435.000,24.712) circle (1.85pt);
\node[] at (346.000,139.000) {First replay reads (MiB)};
\node[] at (346.000,-4.000) {(b) Root capacity (MiB)};
\end{tikzpicture}
\caption{Whole-image replay of a 30-prime CKKS bootstrap. (a) Number of complete prime images that fit in the root store. (b) Modeled configuration reads with optimal replacement, including cold fills. At 1\,MiB all 30 depth-padded minimum images fit, so the first replay loads only 960\,KiB.}\label{fig:rns-residency}
\end{figure}
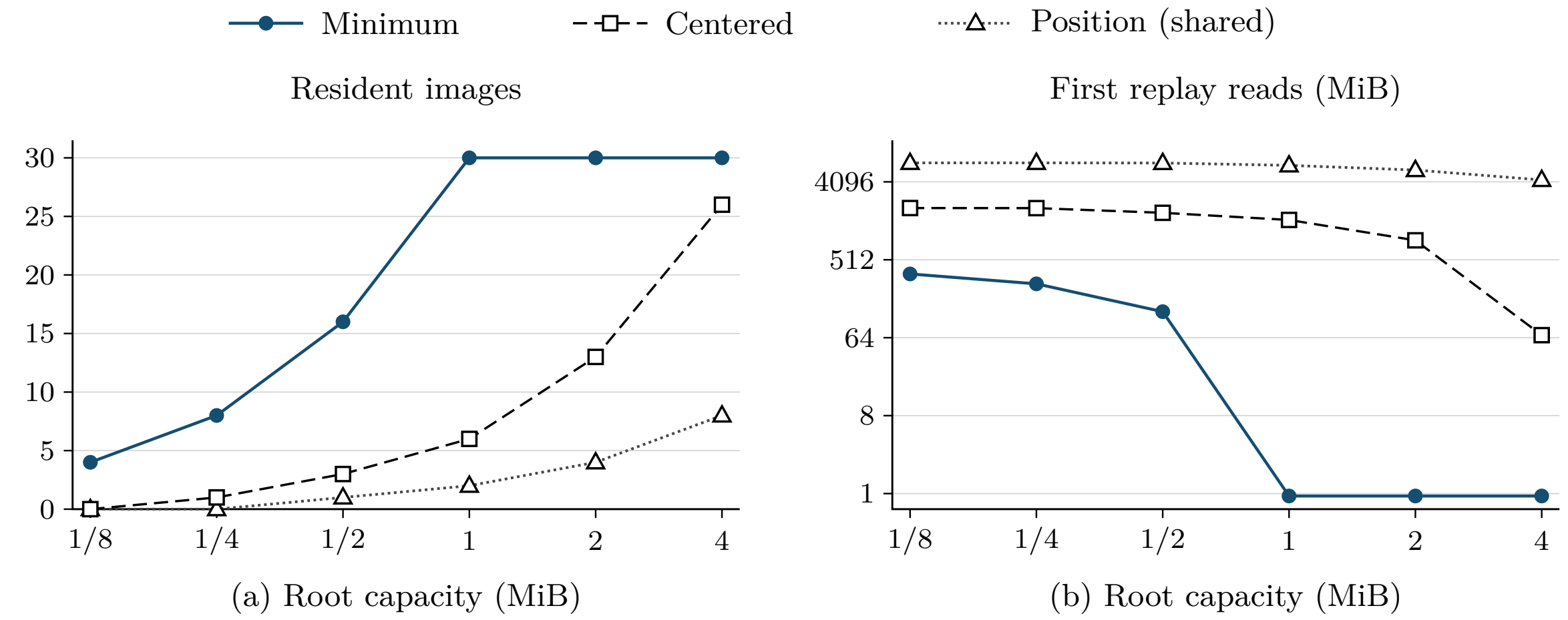

The model loads a complete image on each miss and allows optimal replacement with lookahead across two consecutive replays of the recorded order~\cite{belady}. Under this policy the centered layout incurs 9,854 reloads during the first replay and still transfers 1,553,136,864 bytes on the second. Once the 30 minimum images are resident, prime changes incur no further external root reads (Table~\ref{tab:boot} and Figure~\ref{fig:rns-residency}). These estimates cover central root traffic only, excluding coefficient and key transfers.

\begin{table}[ht]\centering\small\setlength{\tabcolsep}{4pt}
\caption{With 1\,MiB for roots, the full-packing bootstrap replay holds all 30 padded minimum images or six ideal centered images. First-replay bytes include compulsory fills. Reloads count subsequent misses. The second replay starts with the images left by the first.}
\label{tab:boot}
\begin{tabular}{lrrrr}\toprule
Supply&Resident images&First bytes&First reloads&Second bytes\\\midrule
Position, separate directions&2&6,790,053,888&12,891&6,790,053,888\\
Position, shared&2&6,665,797,632&12,684&6,665,797,632\\
Ideal centered, shared&6&1,553,922,944&9,854&1,553,136,864\\
Minimum, padded&$30/30$&983,040&0&0\\\bottomrule
\end{tabular}\end{table}

\paragraph{Resident contexts in an eight-lane supplier.}
The narrower eight-lane interface permits a different physical organization from the full-axis capacity model: each bank holds 288 rows per prime, allocating 2,304 words per image without the eight-row depth rounding imposed on the full-axis layout. A separate RTL experiment exercises this 62-bit supplier on the 27,408-call sparse-bootstrap trace with direct projection described in Appendix~\ref{app:compat}. Sampling one vector per call drives 27,330 modulus changes while all 30 images remain resident. At a fixed modulus the supplier accepts one vector per cycle with a latency of four enabled cycles, although changing contexts requires the pipeline to drain.

At 125\,MHz on the U280, the 30-context design occupies 136 RAMB36s and one RAMB18, only 24.5 BRAM36 equivalents more than a single positional context on the same interface. The additional addressing and selection logic increases LUT use from 169 to 1,548 and FF use from 200 to 768, with zero DSPs in either design. The resident and positional suppliers meet timing with setup slacks of $+2.228$ and $+4.412$\,ns, respectively.

At the actual prime widths, even ideal centered lookup requires at least 817 BRAM36 equivalents for 30 images of 19,652 nonunity words each. A budget of 256 blocks accommodates at most twelve images when the narrowest primes are selected first. With free bypass and offline replacement, the sparse sequence requires at least 12,605 whole-image loads for centered lookup, compared with 30 compulsory loads for the resident supplier. Allowing reordering within each observed bootstrap phase reduces the centered bound to 148, illustrating the dependence of traffic on scheduling when only part of the chain fits.

\subsection{Interframe root traffic for large cyclic NTTs}\label{sec:zk}

HiFA uses four-step decompositions with 256-bit coefficients on the Alveo U280~\cite{hifa}, and PipeZK describes external root storage with a tiled transpose~\cite{pipezk}. For the largest of the five HiFA shapes in Table~\ref{tab:working}, deduplicated natural and centered indexing require $127.1\times$ and $65.5\times$ as many distinct factors as the minimum. Even with free field negation, the centered image occupies 61.34\,MiB at $N=2^{24}$, whereas the 30,695 nonunity factors of the minimum dictionary occupy 982,240 bytes (0.937\,MiB).

\begin{table}[ht]\centering\small
\caption{Distinct forward cyclic factors including unity, counted before identifying field negatives. The final column gives the size in bytes of the minimum dictionary with unity bypassed and 256 bits per stored factor.}\label{tab:working}
\begin{tabular}{rrrrrr}\toprule
$\log_2 N$&$A\times B$&Natural&Centered&Minimum&Bytes\\\midrule
20&$1024\times1024$&259,768&135,530&6,636&212,320\\
21&$2048\times1024$&628,969&327,186&12,268&392,544\\
22&$2048\times2048$&1,004,348&520,190&14,314&458,016\\
23&$4096\times2048$&2,436,736&1,259,196&26,602&851,232\\
24&$4096\times4096$&3,902,357&2,009,954&30,696&982,240\\\bottomrule
\end{tabular}\end{table}

\paragraph{Working set and warm-frame traffic.}
Position-based lookup is used in Algorithm~3 of \"Ozcan and Sava\c{s}~\cite{ozcan} and in a pinned CUDA implementation for BLS12-381~\cite{cudazkp}, where each valid thread reads the root at its coefficient index; in the $2^{24}$-point index replay the kernel issues 512\,MiB of logical reads and allocates 1\,GiB for both directions. The resulting external traffic depends on how much of the working set remains resident between frames. A 2\,MiB root store holds 65,536 words of 256 bits each. For any traversal, a direct dictionary containing $U>65{,}536$ distinct nonunity words must receive at least $(U-65{,}536)\cdot32$ bytes per frame. This gives a centered lower bound of 62,221,344 bytes, or 62,155,840 bytes even with free access to the entire order-4,096 short-kernel subgroup.

\begin{figure}[!htbp]\centering\begin{tikzpicture}[x=1pt,y=1pt,>=stealth,line width=.45pt,every node/.style={font=\footnotesize,inner sep=0pt,outer sep=0pt}]
\draw[nttblue,line width=.85pt] (27.000,156.000)--(48.000,156.000);
\draw[nttblue,fill=nttblue] (37.500,156.000) circle (1.85pt);
\node[anchor=west] at (53.000,156.000) {Minimum};
\draw[black,line width=.65pt,dash pattern=on 4pt off 2pt] (113.000,156.000)--(134.000,156.000);
\draw[fill=white,line width=.65pt] (121.500,154.000) rectangle (125.500,158.000);
\node[anchor=west] at (139.000,156.000) {Centered};
\draw[black!72,line width=.75pt,densely dotted] (193.000,156.000)--(214.000,156.000);
\draw[fill=white,line width=.65pt] (203.500,158.600)--(205.900,154.300)--(201.100,154.300)--cycle;
\node[anchor=west] at (219.000,156.000) {Natural};
\draw[black!18,line width=.3pt] (27.000,29.078)--(204.000,29.078);
\draw[] (24.500,29.078)--(27.000,29.078);
\node[anchor=east,font=\scriptsize] at (22.000,29.078) {$1/4$};
\draw[black!18,line width=.3pt] (27.000,49.275)--(204.000,49.275);
\draw[] (24.500,49.275)--(27.000,49.275);
\node[anchor=east,font=\scriptsize] at (22.000,49.275) {$1$};
\draw[black!18,line width=.3pt] (27.000,69.471)--(204.000,69.471);
\draw[] (24.500,69.471)--(27.000,69.471);
\node[anchor=east,font=\scriptsize] at (22.000,69.471) {$4$};
\draw[black!18,line width=.3pt] (27.000,89.667)--(204.000,89.667);
\draw[] (24.500,89.667)--(27.000,89.667);
\node[anchor=east,font=\scriptsize] at (22.000,89.667) {$16$};
\draw[black!18,line width=.3pt] (27.000,109.863)--(204.000,109.863);
\draw[] (24.500,109.863)--(27.000,109.863);
\node[anchor=east,font=\scriptsize] at (22.000,109.863) {$64$};
\draw[line width=.55pt] (27.000,124.000)--(27.000,21.000)--(204.000,21.000);
\draw[] (32.000,21.000)--(32.000,18.500);
\node[font=\scriptsize] at (32.000,12.000) {20};
\draw[] (73.750,21.000)--(73.750,18.500);
\node[font=\scriptsize] at (73.750,12.000) {21};
\draw[] (115.500,21.000)--(115.500,18.500);
\node[font=\scriptsize] at (115.500,12.000) {22};
\draw[] (157.250,21.000)--(157.250,18.500);
\node[font=\scriptsize] at (157.250,12.000) {23};
\draw[] (199.000,21.000)--(199.000,18.500);
\node[font=\scriptsize] at (199.000,12.000) {24};
\draw[nttblue,line width=.85pt] (32.000,26.007)--(73.750,34.960)--(115.500,37.208)--(157.250,46.237)--(199.000,48.322);
\draw[nttblue,fill=nttblue] (32.000,26.007) circle (1.85pt);
\draw[nttblue,fill=nttblue] (73.750,34.960) circle (1.85pt);
\draw[nttblue,fill=nttblue] (115.500,37.208) circle (1.85pt);
\draw[nttblue,fill=nttblue] (157.250,46.237) circle (1.85pt);
\draw[nttblue,fill=nttblue] (199.000,48.322) circle (1.85pt);
\draw[black,line width=.65pt,dash pattern=on 4pt off 2pt] (32.000,69.958)--(73.750,82.797)--(115.500,89.552)--(157.250,102.431)--(199.000,109.244);
\draw[fill=white,line width=.65pt] (30.000,67.958) rectangle (34.000,71.958);
\draw[fill=white,line width=.65pt] (71.750,80.797) rectangle (75.750,84.797);
\draw[fill=white,line width=.65pt] (113.500,87.552) rectangle (117.500,91.552);
\draw[fill=white,line width=.65pt] (155.250,100.431) rectangle (159.250,104.431);
\draw[fill=white,line width=.65pt] (197.000,107.244) rectangle (201.000,111.244);
\draw[black!72,line width=.75pt,densely dotted] (32.000,79.436)--(73.750,92.319)--(115.500,99.137)--(157.250,112.049)--(199.000,118.910);
\draw[fill=white,line width=.65pt] (32.000,82.036)--(34.400,77.736)--(29.600,77.736)--cycle;
\draw[fill=white,line width=.65pt] (73.750,94.919)--(76.150,90.619)--(71.350,90.619)--cycle;
\draw[fill=white,line width=.65pt] (115.500,101.737)--(117.900,97.437)--(113.100,97.437)--cycle;
\draw[fill=white,line width=.65pt] (157.250,114.649)--(159.650,110.349)--(154.850,110.349)--cycle;
\draw[fill=white,line width=.65pt] (199.000,121.510)--(201.400,117.210)--(196.600,117.210)--cycle;
\draw[black!75,dash pattern=on 5pt off 2pt on 1pt off 2pt] (27.000,59.373)--(204.000,59.373);
\node[] at (114.000,138.000) {Storage excluding unity (MiB)};
\node[] at (114.000,-4.000) {(a) $\log_2 N$};
\draw[] (255.500,21.000)--(258.000,21.000);
\node[anchor=east,font=\scriptsize] at (253.000,21.000) {0};
\draw[black!18,line width=.3pt] (258.000,43.346)--(438.000,43.346);
\draw[] (255.500,43.346)--(258.000,43.346);
\node[anchor=east,font=\scriptsize] at (253.000,43.346) {128};
\draw[black!18,line width=.3pt] (258.000,65.692)--(438.000,65.692);
\draw[] (255.500,65.692)--(258.000,65.692);
\node[anchor=east,font=\scriptsize] at (253.000,65.692) {256};
\draw[black!18,line width=.3pt] (258.000,88.037)--(438.000,88.037);
\draw[] (255.500,88.037)--(258.000,88.037);
\node[anchor=east,font=\scriptsize] at (253.000,88.037) {384};
\draw[black!18,line width=.3pt] (258.000,110.383)--(438.000,110.383);
\draw[] (255.500,110.383)--(258.000,110.383);
\node[anchor=east,font=\scriptsize] at (253.000,110.383) {512};
\draw[line width=.55pt] (258.000,124.000)--(258.000,21.000)--(438.000,21.000);
\draw[] (287.000,21.000)--(287.000,18.500);
\node[font=\scriptsize] at (287.000,12.000) {Minimum};
\draw[] (348.000,21.000)--(348.000,18.500);
\node[font=\scriptsize] at (348.000,12.000) {Centered};
\draw[] (409.000,21.000)--(409.000,18.500);
\node[font=\scriptsize] at (409.000,12.000) {Position};
\node[nttblue] at (287.000,29.000) {0};
\draw[fill=black!14] (335.000,21.000) rectangle (361.000,81.335);
\node[] at (348.000,89.335) {345.61};
\draw[fill=black!14] (396.000,21.000) rectangle (422.000,109.990);
\node[] at (409.000,117.990) {509.75};
\node[] at (348.000,138.000) {Second-frame root reads (MiB)};
\draw[black!75,dash pattern=on 5pt off 2pt on 1pt off 2pt] (299.000,156.000)--(320.000,156.000);
\node[anchor=west] at (325.000,156.000) {2 MiB budget};
\node[] at (348.000,-4.000) {(b) $N=2^{24}$};
\end{tikzpicture}
\caption{Cyclic transforms with 256-bit words. (a) Storage after deduplication and unity bypass for the five shapes in Table~\ref{tab:working}. (b) Modeled second-frame reads at $N=2^{24}$ with a 2\,MiB root store. Centered lookup uses optimal replacement. Positional lookup retains a fixed prefix. All three cases also transfer 2,048\,MiB of coefficients.}\label{fig:costs}\end{figure}
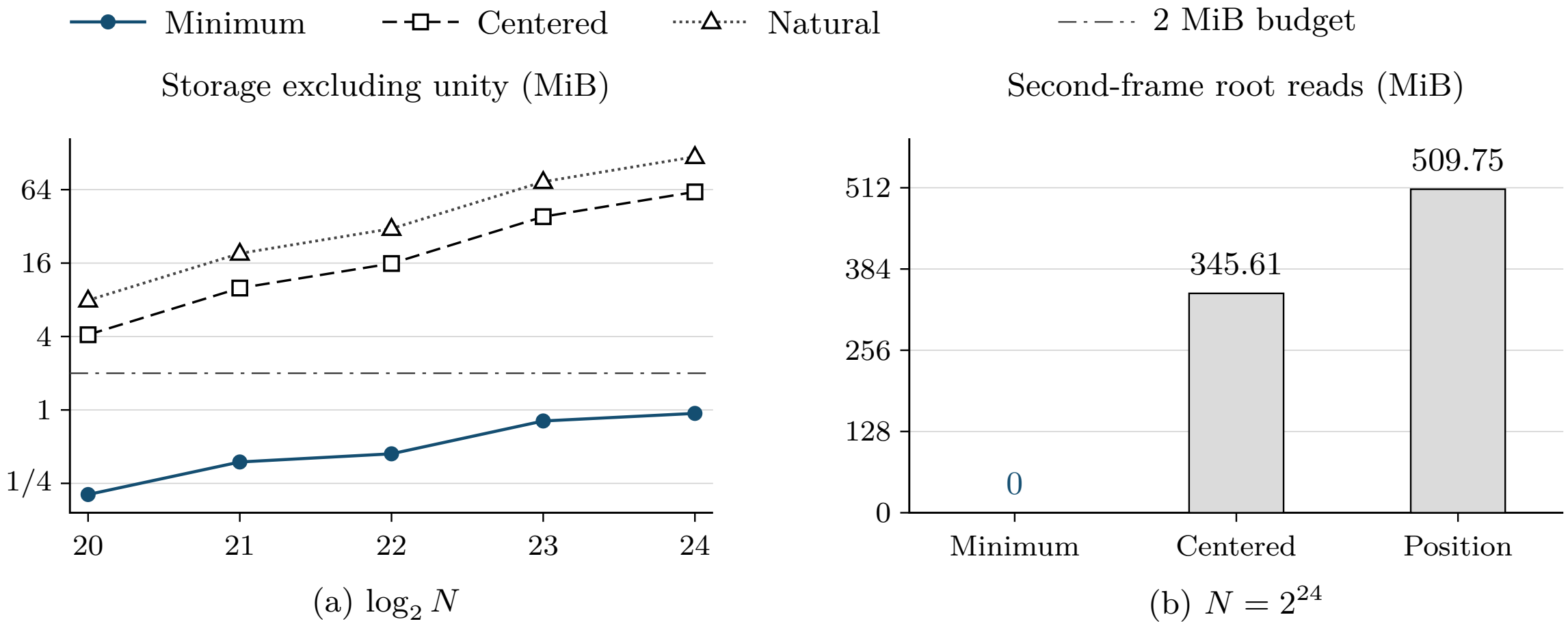

The reuse distance depends on traversal order. For eight adjacent columns at each $k$ (Appendix~\ref{sec:adjacent}), a positional table that bypasses unity and retains a 2\,MiB prefix reads 534,511,648 central bytes on the second frame. Ideal centered lookup with free addressing, full associativity, bypass and optimal replacement~\cite{belady} reads 362,396,608 bytes. The minimum dictionary remains resident, eliminating external root reads on that frame. Since all three layouts still transfer four coefficient arrays totaling 2,048\,MiB, the corresponding reductions in total payload are $19.93\%$ and $14.44\%$ (Figure~\ref{fig:costs}).

\paragraph{Physical allocation of the root supplier.}
The six-bank, eight-lane supplier supports reloading the 256-bit image between fields. On the U280, the inferred write mode maps the root data to block RAM even with an UltraRAM hint, using 253 RAMB36s, 26 RAMB18s, 7,259 LUTs and 4,793 FFs at 100\,MHz. Explicit UltraRAM instantiation meets the same target with 48 URAM288s, six BRAM36 equivalents, 7,723 LUTs and 3,263 FFs, with $+3.464$\,ns of setup slack. Neither implementation uses DSPs. These measurements cover root delivery, while the interframe traffic estimates above follow from the access model.

\subsection{Transform shape and physical memory granularity}\label{sec:pages}

Returning to the asymmetric negacyclic optimum of Section~\ref{sec:shapes} at $N=2^{24}$, physical page granularity introduces a fourth regime alongside the central, all-stage and equal-depth objectives of Section~\ref{sec:fhw}. In a 16-lane negacyclic supplier at $N=2^{24}$, the $16384\times1024$ split reduces a cold load from 53,224 to 30,692 nonunity factors relative to the square, a $42.3\%$ reduction in payload. With the same initial AXI offset the burst count falls from 417 to 241. Both single-image layouts nevertheless map to 128 URAM288s because the bank depths round to the same number of 4,096-word pages.

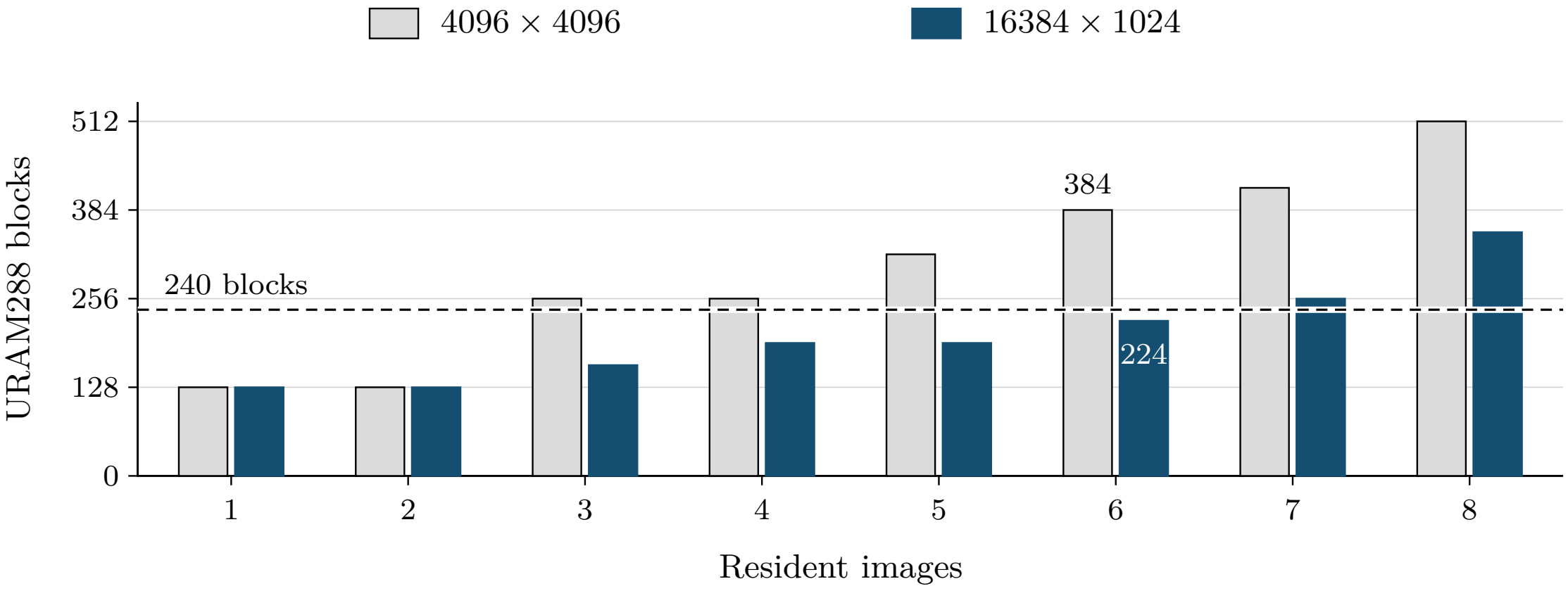
\begin{figure}[!t]
\centering\begin{tikzpicture}[x=1pt,y=1pt,>=stealth,line width=.45pt,every node/.style={font=\footnotesize,inner sep=0pt,outer sep=0pt}]
\draw[fill=black!14] (100.000,138.000) rectangle (113.000,146.000);
\node[anchor=west] at (119.000,142.000) {$4096\times4096$};
\draw[fill=nttblue,draw=nttblue] (245.000,138.000) rectangle (258.000,146.000);
\node[anchor=west] at (264.000,142.000) {$16384\times1024$};
\draw[] (35.500,21.000)--(38.000,21.000);
\node[anchor=east,font=\scriptsize] at (33.000,21.000) {0};
\draw[black!18,line width=.3pt] (38.000,44.704)--(419.000,44.704);
\draw[] (35.500,44.704)--(38.000,44.704);
\node[anchor=east,font=\scriptsize] at (33.000,44.704) {128};
\draw[black!18,line width=.3pt] (38.000,68.407)--(419.000,68.407);
\draw[] (35.500,68.407)--(38.000,68.407);
\node[anchor=east,font=\scriptsize] at (33.000,68.407) {256};
\draw[black!18,line width=.3pt] (38.000,92.111)--(419.000,92.111);
\draw[] (35.500,92.111)--(38.000,92.111);
\node[anchor=east,font=\scriptsize] at (33.000,92.111) {384};
\draw[black!18,line width=.3pt] (38.000,115.815)--(419.000,115.815);
\draw[] (35.500,115.815)--(38.000,115.815);
\node[anchor=east,font=\scriptsize] at (33.000,115.815) {512};
\draw[line width=.55pt] (38.000,121.000)--(38.000,21.000)--(419.000,21.000);
\draw[] (63.000,21.000)--(63.000,18.500);
\node[font=\scriptsize] at (63.000,12.000) {1};
\draw[] (110.286,21.000)--(110.286,18.500);
\node[font=\scriptsize] at (110.286,12.000) {2};
\draw[] (157.571,21.000)--(157.571,18.500);
\node[font=\scriptsize] at (157.571,12.000) {3};
\draw[] (204.857,21.000)--(204.857,18.500);
\node[font=\scriptsize] at (204.857,12.000) {4};
\draw[] (252.143,21.000)--(252.143,18.500);
\node[font=\scriptsize] at (252.143,12.000) {5};
\draw[] (299.429,21.000)--(299.429,18.500);
\node[font=\scriptsize] at (299.429,12.000) {6};
\draw[] (346.714,21.000)--(346.714,18.500);
\node[font=\scriptsize] at (346.714,12.000) {7};
\draw[] (394.000,21.000)--(394.000,18.500);
\node[font=\scriptsize] at (394.000,12.000) {8};
\draw[fill=black!14] (49.000,21.000) rectangle (62.000,44.704);
\draw[fill=black!14] (96.286,21.000) rectangle (109.286,44.704);
\draw[fill=black!14] (143.571,21.000) rectangle (156.571,68.407);
\draw[fill=black!14] (190.857,21.000) rectangle (203.857,68.407);
\draw[fill=black!14] (238.143,21.000) rectangle (251.143,80.259);
\draw[fill=black!14] (285.429,21.000) rectangle (298.429,92.111);
\node[font=\scriptsize] at (291.929,99.111) {384};
\draw[fill=black!14] (332.714,21.000) rectangle (345.714,98.037);
\draw[fill=black!14] (380.000,21.000) rectangle (393.000,115.815);
\draw[fill=nttblue,draw=nttblue] (64.000,21.000) rectangle (77.000,44.704);
\draw[fill=nttblue,draw=nttblue] (111.286,21.000) rectangle (124.286,44.704);
\draw[fill=nttblue,draw=nttblue] (158.571,21.000) rectangle (171.571,50.630);
\draw[fill=nttblue,draw=nttblue] (205.857,21.000) rectangle (218.857,56.556);
\draw[fill=nttblue,draw=nttblue] (253.143,21.000) rectangle (266.143,56.556);
\draw[fill=nttblue,draw=nttblue] (300.429,21.000) rectangle (313.429,62.481);
\node[font=\scriptsize,white] at (306.929,53.481) {224};
\draw[fill=nttblue,draw=nttblue] (347.714,21.000) rectangle (360.714,68.407);
\draw[fill=nttblue,draw=nttblue] (395.000,21.000) rectangle (408.000,86.185);
\draw[white,line width=1.7pt] (38.000,65.444)--(419.000,65.444);
\draw[densely dashed,line width=.6pt] (38.000,65.444)--(419.000,65.444);
\node[anchor=west,font=\scriptsize] at (45.000,72.444) {240 blocks};
\node[] at (226.000,-4.000) {Resident images};
\node[rotate=90] at (6.000,71.000) {URAM288 blocks};
\end{tikzpicture}
\caption{Root memory for a 16-lane negacyclic supplier at $N=2^{24}$. Bars show the per-bank 4,096-word page allocation obtained by stacking resident images before rounding; the one-image counts were checked after technology mapping and the six-image counts after routing. With six images, only the rectangular split fits the 240-block budget.}\label{fig:resident-shapes}
\end{figure}

When six images share each bank, rounding the aggregate depth amortizes the unused space at the end of a page. The two layouts then require 384 and 224 URAM288s, respectively, after routing on the U280 at 125\,MHz (Figure~\ref{fig:resident-shapes}). Even ideal unbanked packing of six complete square dictionaries of 255-bit elements requires at least 277 URAMs. Of the two layouts, only the rectangle fits a 240-URAM root budget, although its longer short transform increases the double-buffered coefficient workspace from 4 to 16\,MiB. The resulting choice depends on how much memory the system can allocate to coefficients as well as roots.

\FloatBarrier

\section{Conclusion}
The NTT matrix fixes the residue classes that each pass must process. The freedom to choose representatives within those classes determines how often central twiddles repeat. For cyclic NTTs, every choice of origins covers the ordinary short-stage roots up to sign. Signed powers of five minimize the resulting dictionary and allow the same origins in both directions. On the fixed cyclic radix-two graph, the same construction minimizes nontrivial multiplications under the original short-stage storage budget. Allowing up to $(A+B)/2-1$ additional multiplications per frame leaves both dictionary minima unchanged.

The best negacyclic split depends on what the memory must serve. At 65,536 points, the central dictionary favors $1024\times64$, the all-stage dictionary favors $512\times128$, and uniform banks serving a complete row or column favor $256\times256$ before depth rounding. With bank padding, all 30 prime images in the full-packing CKKS replay fit in 1\,MiB. In the 65,536-point cyclic pipeline, the complete core saves 55 BRAM36 equivalents and starts a frame every 32,768 cycles at 100\,MHz, even when the direction changes.

\clearpage
\appendix
\section{Proofs of the central dictionary bounds}\label{app:bounds}
\subsection{Product sets within a valuation layer}
The projection argument below bounds the number of products after identifying field negatives, so the same bound applies to a lookup of complete factors.

\begin{lemma}[Lower bound within a layer]\label{lem:stabilizer}
For each admissible pair $(a,b)$, every choice of representatives yields at least $F(u,v)$ sign classes of valuation $d$.
\end{lemma}
\begin{proof}
By symmetry we may assume $u\ge v$. After reduction modulo half the root order and division by $2^d$, the odd parts lie in $G=(\Z/2^w\Z)^\times$ with $w=u+v-1$. Their sets $X,Y$ have sizes $x=2^{u-1}$ and $y=2^{v-1}$. In particular $X$ projects bijectively onto the units modulo $2^u$. Multiplication by any element of $Y$ gives $|XY|\ge x$, proving the claim for $v\le2$.

Suppose $v\ge3$. Let $H=\{g\in G:gXY=XY\}$ and let $K$ be the kernel of reduction modulo $2^u$. If $1\ne h\in H\cap K$, then $X$ and $Xh$ are disjoint by the bijective projection. For any $y_0\in Y$, the set $XHy_0$ lies in $XY$, giving $|XY|\ge2x\ge x+y-2$.

If $H\cap K=\{1\}$, reduction is injective on $H$. Since $w>u\ge3$, reduction decreases the order of every element of order at least four. In the decomposition into a sign and a power of five, the cyclic component loses order and the sign has order at most two. Hence every element of $H$ has order at most two. The four square roots of unity in $G$ include the nonidentity kernel element $1+2^{w-1}$, so $|H|\le2$. Kneser's theorem~\cite{kneser} gives $|XY|\ge |XH|+|YH|-|H|\ge x+y-2=F(u,v)$.
\end{proof}

\subsection{Evaluation of the layer sums}

For the cyclic sum take $p\ge q$ by symmetry. At fixed $d$, $x=2^{p-a-1}$ and $y=2^{q-b-1}$ satisfy $xy=2^{p+q-d-2}$. For $d<q-1$ both are at least two. The maximum of $x+y-2$ occurs at $a=0$, where the larger of $x,y$ is as large as possible. For $d\ge q-1$, the choice $b=q-1$ sets $y=1$ and attains the upper bound $xy$. Including unity, the sum is
\[
 1+\sum_{d=0}^{q-2}(A/2+B/2^{d+1}-2)
   +\sum_{d=q-1}^{p+q-2}2^{p+q-d-2}
 =(q+1)A/2+B-2q .
\]
For a negacyclic NTT, $d=a$ and $v=q+1$. Summing
$F(u,q+1)=B+2^{u-1}-2+\mathbf{1}_{u=1}$ over $1\le u\le p$ and adding unity gives $A+(B-2)p+1$. The square counts follow by setting $p=q=m$ in~\eqref{eq:closed-rectangles}.

\paragraph{Degenerate rectangles.} In a cyclic NTT with a length-one axis, choosing zero on that axis makes every central factor unity. The same holds for a negacyclic NTT with $A=1$. If $B=1$, its sole frequency representative $T_0$ is odd. Multiplication by $T_0$ permutes the $A$ column residues modulo $A$, forcing all $A$ central factors to be distinct, even with free field negation. These cases include the one-point transform.

\paragraph{Centered indexing and field negation.} The centered cyclic coordinates lie in $[-A/2,A/2)$ and $[-B/2,B/2)$. Their integer products lie in $(-N/4,N/4]$, an interval containing only one representative of each residue modulo $N/2$. Under centered indexing for a negacyclic NTT the frequency representatives have absolute value at most $B-1$, so all products have magnitude strictly below $N/2$ and are distinct modulo $N$ whenever their integer values differ.

\subsection{Asymptotic comparison with deduplicated tables}\label{app:dedup}
Let $P(t)$ count distinct positive products $ij$ with $i,j\le t$. Put $\Phi(t)=(\log t)^\delta(\log\log t)^{3/2}$ with $\delta=1-(1+\log\log 2)/\log 2$. Ford's estimate $P(t)=\Theta(t^2/\Phi(t))$ for the multiplication-table problem quantifies the storage already saved by perfect deduplication.

\begin{corollary}[Asymptotic gap after deduplication]
For either square transform, the natural and centered dictionaries each have
\[
  \Theta\!\left(M^2/\Phi(M)\right)
\]
distinct factors. The ratio to the minimum grows without bound, at a rate of order $M/(\Phi(M)\log M)$.
\end{corollary}
\begin{proof}
For cyclic natural coordinates the count is precisely $1+P(M-1)$ because the exponent never wraps. The centered count lies between $P(M/2-1)$ and $1+2P(M/2)$. For a negacyclic NTT let $G(t)$ count positive products with both factors at most $t$ and at least one odd factor. If both factors are even, dividing each by two reduces their product by a factor of four. Iterating this partition for any fixed positive integer $J$ yields
\[
 P(t)\le JG(t)+P(\lfloor t/2^J\rfloor).
\]
Ford's two-sided estimates allow a fixed $J$ such that the last term is at most $P(t)/2$ for sufficiently large $t$, since $\Phi(t)/\Phi(t/2^J)\to1$. Thus $G(t)$ has the same order as $P(t)$. Both negacyclic layouts include at least $G(M/2-1)$ products, placing an odd factor on the frequency axis. Their sizes are bounded above by $1+2P(2M)$. The products in the positive subset lie below $2M^2$. The ratio follows from Theorem~\ref{thm:minimum}.
\end{proof}

\subsection{Optimal lengths under a size constraint}\label{app:shape}
For $N=2^L$, the difference between successive negacyclic increments is
\[
 \Delta(p+1)-\Delta(p)=2^p+(p-2)2^{L-p-2}>0\qquad(p\ge2).
\]
Together with $\Delta(1)=0$, this reduces the discrete optimization to the endpoints and the neighboring splits at a sign change.

For an upper bound on the negacyclic minimum, choose $p=\lfloor(L+\log_2 L)/2\rfloor$ for large
$L$. Both $2^p$ and $p2^{L-p}$ are $O(\sqrt{NL})$.
If $p<L/4$ then $B>N^{3/4}$. Otherwise
$A+pB\ge2\sqrt{pN}\ge\sqrt{NL}$. The correction $2p-1$ is $O(L)$. Hence the minimum is $\Theta(\sqrt{N\log N})$, and a minimizing rectangle has
$A=\Theta(\sqrt{N\log N})$ and $B=\Theta(\sqrt{N/\log N})$.
If each short transform has length at most $H=2^h\ge\sqrt N$, the feasible exponents form the interval $[\max(1,L-h),\min(h,L-1)]$. The sign pattern of $\Delta$ places the constrained minimum at the nearest feasible exponent to an unconstrained minimizer. When the length limit binds on the column axis, the minimum is $H+(N/H-2)\log_2 H+1$.

\section{Phase reassignment and multiplication budgets}\label{app:private}
\subsection{Admissible phase assignments and the proof of Theorem~\ref{thm:private}}
Since negating all exponents gives the inverse bound, it suffices to compare the forward path through each central link $(s,k)$ with the standard phase assignment. Each path from $s+At$ to $k+B\ell$ is unique. Its first-pass phase change depends only on $t$ and its second-pass change only on $\ell$. Their sum with the central change vanishes for every $t,\ell$, so each pass contributes a constant on these paths. In the first pass the last butterfly has unit output weights, so the phase change is identical on its two outputs. Taking the earlier output bits as a low-bit prefix, denote the left change by $g_s(k\bmod B/2)$. Following only unweighted outputs after a prefix shows that the change accumulated at that prefix already equals $g_s$ of the prefix extended by zeros, regardless of the remaining input bits. In particular $g_s(0)=0$. The same argument backwards gives $h_k(s\bmod A/2)$ with $h_k(0)=0$. Suppressing the reductions of the arguments, the central exponent is
\[
 C(s,k)=sk-g_s(k)-h_k(s)\pmod Q .
\]
Origin shifts add $A\alpha_s k+B\beta_k s$ to the initial product and can be absorbed into the two arrays with the opposite sign. Their increments belong to the respective original stage subgroups, leaving the counts below unchanged.

At first-pass stage $j=0,\ldots,q-2$, a lower output extends $i<2^j$ to $i+2^j$. For fixed $s,i$ its remaining input bits traverse all $B/2^{j+1}$ local roots once, so the modified group requests the coset
\[
 g_s(i+2^j)-g_s(i)+\langle A2^j\rangle\quad\text{in }\Z/Q\Z.
\]
There are $A2^j$ such groups. The second pass has the transposed description with $A,B$ and $g,h$ exchanged. In the original schedule each group requests unity exactly once and the central stage has $A+B-1$ unity requests on its axes. Summation gives the stated budgets.

\paragraph{Subgroup constraints under the two budgets.}
Each weighted stage contains at least one full coset. These minimum sizes sum to $(B-2)+(A-2)$, so the storage budget permits exactly one coset per stage. Write the first-pass offset as $c_j$, choosing zero for the original subgroup. Then, writing $k_j$ for bit $j$,
\[
 g_s(k)=\sum_j c_j k_j+G_s(k),\qquad
 G_s(k)-G_s(k')\equiv0\pmod{A2^b}\quad\text{if } k\equiv k'\pmod{2^b},\quad 0\le b<q .
\]
The lower $b$ prefix increments cancel and all remaining corrected increments are multiples of $A2^b$. Similarly $h_k(s)=\sum_j e_j s_j+H_k(s)$ with modulus $B2^a$ for agreement on $a$ bits. Both residual functions vanish at zero.

Let $R=2^{1+\max\{j:c_j\ne0\}}$ and $U=2^{1+\max\{j:e_j\ne0\}}$, taking the empty maximum as $-1$. For fixed nonzero $s$, put $a=\nu_2(s)$. If distinct $k,k'$ agree modulo $R$, set $b=\nu_2(k-k')$. The original difference $s(k-k')$ has valuation $a+b$. The change from $g_s$ is divisible by $A2^b$, that from $h_k,h_{k'}$ by $B2^a$. Both valuations are higher, and $a+b\le p+q-2$. Thus each nonzero $s$ has at most $R$ central unity requests. By symmetry the gain in central unity requests over the original axes is at most
\[
 \min\{(A-1)(R-1),(B-1)(U-1)\}.
\]
If $R=1$ or $U=1$, the upper bound is zero. If both exceed one, consider the highest shifted stage in each pass. Together these two stages lose at least $(AR+BU)/2$ local unity requests. This exceeds the average of the two displayed bounds. The multiplication budget forces $R=U=1$. The same divisibilities follow if the short passes have their own multiplication budget fixed at the original count.

\begin{lemma}[A product with congruence-preserving perturbations]\label{lem:lift}
Let $u\ge v\ge1$, and let $x,y$ range over the odd residues modulo $2^u,2^v$ respectively. Suppose
\[
 E(x,y)=xy+2^u P_x(y)+2^v R_y(x)\pmod {2^{u+v-1}},
\]
where for each fixed subscript the function preserves congruence modulo every power of two in its argument. Then at least $F(u,v)$ distinct values occur.
\end{lemma}
\begin{proof}
For fixed odd $y$, a difference $x-x^{\prime}$ of valuation $b<u$ contributes $y(x-x^{\prime})$ of valuation $b$. The $P$ term vanishes modulo $2^u$ and the difference of the $R$ terms is divisible by $2^{v+b}$. Hence $x\mapsto E(x,y)\bmod 2^u$ permutes the odd residues. This suffices for $v\le2$. Let $v\ge3$ and project the outputs further to modulus $2^{u+1}$. Set $L=2^{u-v}$. Each odd residue $z\bmod2^v$ has at least $L$ distinct outputs above it. Call a fiber tight if it has exactly $L$. For each fixed $y$, the $L$ inputs with $x\equiv z/y\bmod2^v$ give distinct outputs modulo $2^u$. In a tight fiber these exhaust the same $L$ outputs modulo $2^{u+1}$ for every $y$. Their sum $S_z$ satisfies
\[
 S_z\equiv Lz+2^v L(L-1)/2\pmod{2^u}.
\]

Suppose two different tight residues $z,z'$ agree modulo four. Put $c=z'/z\bmod2^v$, $t=\nu_2(c-1)\ge2$ and $d=2^{v-t}$. By successive squaring $c$ has order $d$, so $r_i=c^i\bmod2^v$, $0\le i<d$, run through all residues equal to one modulo $2^t$. With subscripts interpreted cyclically, let $y_i=z/r_i\bmod2^v$. At fixed $y_i$, subtract the sum over $x\equiv r_i\bmod2^v$ from that over $x\equiv r_{i+1}\bmod2^v$, then sum over $i$. The two input classes map to $z$ and $cz=z'$ modulo $2^v$. Tightness gives $d(S_{z'}-S_z)$, whose valuation is $(v-t)+(u-v)+t=u$.

Expanding $E$ gives zero modulo $2^{u+1}$, as follows. The $2^u P_x(y_i)$ terms cancel around the orbit since all $y_i$ are odd. For any congruence-preserving $f$,
\[
 \sum_{\substack{0\le x<2^u\\x\equiv r\bmod2^v}} f(x)
 \equiv L f(r)\pmod{2L}.
\]
The bits of $f(x)$ below $v$ are constant on this class. Each higher bit $j<u$ depends only on $x\bmod2^{j+1}$, so its weighted sum is divisible by $2^j2^{u-j-1}=2^{u-1}$, a multiple of $2L$. This proves cancellation of the $2^v R_{y_i}$ terms since $r_i,r_{i+1}$ are odd. Finally the ordinary product contributes $L\sum_i y_i(r_{i+1}-r_i)$. Telescoping allows subtraction of $y_0$ from each $y_i$. Modulo $2^{v+1}$ the inner sum is
\[
 \sum_i(y_i-y_0)(r_{i+1}-r_i)
 \equiv(c-1)\left(dz-y_0\sum_i r_i\right)\equiv0.
\]
For the first congruence, $y_i-y_0$ is even and $r_{i+1}-r_i\equiv(c-1)r_i\bmod2^v$. For the second, $\sum_i r_i=d+2^t d(d-1)/2\equiv d\bmod2^{v-1}$ and $y_0=z$. This contradicts the valuation $u$ obtained from tightness. At most two fibers are tight, one for each odd residue modulo four. The count is at least $2^{v-1}L+2^{v-1}-2=F(u,v)$.
\end{proof}

\begin{proof}[Conclusion of Theorem~\ref{thm:private}]
With the original subgroups fixed, take $s=2^a x$, $k=2^b y$ for odd $x,y$, and put $u=p-a$, $v=q-b$. After division of $C$ by $2^{a+b}$, the functions in Lemma~\ref{lem:lift} are
$P_x(y)=-G_{2^a x}(2^b y)/(A2^b)$ and $R_y(x)=-H_{2^b y}(2^a x)/(B2^a)$.
The divisibilities above give the required congruences after division, to the precision needed modulo $2^{v-1}$ and $2^{u-1}$ respectively. One may take least nonnegative representatives to extend the congruences to all argument bits. Exchange axes if necessary. The resulting odd outputs keep the original valuation $a+b$, so the layer maxima of Theorem~\ref{thm:minimum} still apply, and $(0,0)$ adds unity. Unchanged local stages with signed-power origins attain all bounds, with the same union in both directions by Corollary~\ref{cor:union}.
\end{proof}

\subsection{Multiplication count and dictionary stability}\label{app:threshold}
\paragraph{Minimum multiplication overhead of a coset shift.}
Write $W_0=N((p+q)/2-1)+1$. For $S_{\rm loc}\le A+B-4$, shifting any stage outside its local subgroup costs at least $(A+B)/2$ extra multiplications. This cost is attainable whenever a weighted stage exists. We first establish the cost of such a shift, then prove Corollary~\ref{cor:stable}.

If both sides shift, the gain in central unity requests is at most the average of the two preceding bounds, giving a net loss of at least $(A+B+R+U-2)/2$. By symmetry it remains to consider a shift confined to the first pass, with highest shifted stage $j$ and $R=2^{j+1}$. Pair the classes of $k$ modulo $R$ as $i,i+2^j$ for $0\le i<2^j$. Within each class $C(0,k)$ is constant modulo $A2^j$, and the two constants differ by $-c_j\not\equiv0\bmod A2^j$. Each pair therefore admits a choice of one class whose constant is nonzero. Since $C(0,0)=0$, every $k$ in a selected class is nonzero and has the same $b=\nu_2(k)\le j$ within that class. Any unity there requires
\[
 sk\equiv\sum_{\ell=0}^j c_\ell k_\ell\pmod{2^{b+1}},
\]
since $G_s(k)$ is divisible by $A2^b$ and $H_k(s)$ by $B$. Dividing by $2^b$ fixes the parity of $s$, while the choice of class rules out $s=0$. Each nonzero $s$ gives at most one unity request in that class, so each selected class contributes at most $A/2$. In the unselected classes each nonzero $k$ permits at most one unity request because $U=1$. Counting $k=0$ separately, the central stage supplies at most $2^j A/2+B/2+A-1$ unity requests. The shifted stage loses $A2^j$, so the net loss is at least $(A2^j+B)/2$.

For attainment, symmetry allows $A\le B$ and $B\ge4$ whenever a weighted stage exists. With natural origins and direction $\eta=\pm1$, each odd $s$ determines a unique odd $k_s<A$ satisfying $\eta s k_s\equiv1\bmod A$. Defining $t_s=\eta s k_s$ for odd $s$ and $t_s=1$ for even $s$, the assignment $h_k=0$, $g_s(k)=t_s(k\bmod2)$ shifts only the first stage to $1+\langle A\rangle$ in both directions. The central stage retains $A+B/2-1$ unity requests on even rows and gains $A/2$ on odd rows, one at each $(s,k_s)$ for odd $s$. The net increase is exactly $(A+B)/2$ multiplications.

\begin{proof}[Proof of Corollary~\ref{cor:stable}]
A shifted coset costs at least $(A+B)/2$ extra multiplications by the preceding argument. With no shifts, every short-stage group still contains unity exactly once. The valuation argument in the proof of Theorem~\ref{thm:private} excludes central unity requests off the axes. Hence there are at most $A+B-1$ central unity requests and $W\ge W_0$. The original schedule attains equality.

Under $W<W_0+(A+B)/2$, all stages retain their original subgroups, so $g_s=G_s$ and $h_k=H_k$. For $s=A/2$ and $k=2t$ with $0\le t<B/2$, periodicity gives $h_{2t}(A/2)=h_{2t}(0)=0$, whence
\[
 C(A/2,2t)=At-g_{A/2}(2t)\pmod Q .
\]
These are multiples of $A$. For distinct $t,t'$ put $b=\vval(t-t')$. The prefix congruence for $G_s$ makes the difference of the two perturbations divisible by $A2^{b+1}$. The leading difference $A(t-t')$ has valuation $p+b<p+q-1$, so the two outputs remain distinct modulo $Q$. This covers all $B/2$ multiples of $A$, including the singleton for $B=2$. Interchanging axes covers all multiples of $B$. Together these sets contain every short-stage root class. Negating exponents preserves inclusion, so the statement holds separately in either direction and for their union.

The original subgroups also suffice for the layer bound of Lemma~\ref{lem:lift}. The central entry at $(0,0)$ is unity. Thus the lower bound $D_{\rm cyc}(A,B)$ still applies, and the signed-power assignment attains it in both directions with $W=W_0$.
\end{proof}

\paragraph{Size of the feasible family.}
With $S_{\rm loc}\le A+B-4$ and $W\le W_0$ the original subgroups are fixed and all off-axis products retain their valuation. Hence every axis entry must be unity, forcing $g_0(k)=h_0(s)=0$ and $W=W_0$. Conversely the other prefix increments can be chosen independently in their subgroups. Each choice gives a valid assignment by telescoping along the path. At fixed natural ports the number of distinct exponent assignments per direction, modulo field signs, is therefore
\[
 2^{(A-1)(B-q-1)+(B-1)(A-p-1)} .
\]
The first pass contributes $(A-1)\sum_{j=0}^{q-2}2^j(q-1-j)$ free bits and the second contributes the transposed expression. This counts assignments to labeled multiplier slots, before identifying equivalent physical schedules.
 At $A=B=256$ the exponent is 125,970.

\subsection{Phase reassignment with an explicit input twist}\label{app:oddprivate}
For a negacyclic NTT, place an explicit twist $\psi^{At}$ at each input $s+At$ before the same cyclic butterfly graph, using $\omega=\psi^2$. The central stage initially uses $\psi^{s(2k+1)}$. Allow changes at \emph{all} twist slots, at the weighted butterfly legs and at the central stage. The unmodified inverse transposes the graph and negates its exponents, with normalization separate. Phase assignments may be chosen independently in each direction subject to the shared table budget. With natural ports and exponents taken modulo $N$ to identify field negatives, the twist counts as a separate stage before hardware fusion.

\begin{corollary}[Negacyclic bounds with an explicit twist]\label{cor:oddprivate}
For $A\le B$ with $p,q\ge1$, impose $S_{\rm loc}\le A+2B-4$ including the twist table and $W\le N(p+q)/2$ including the central stage. Then the exact central and all-stage minima are $D_{\rm odd}(A,B)$ and $D_{\rm odd}(A,B)+B-1$, respectively, also for shared forward and inverse tables.
\end{corollary}
\begin{proof}
The twist adds $B$ classes and $N-A$ nontrivial multiplications to the short stages. The central stage initially has $B$ unity requests at $s=0$ and none elsewhere. This gives the stated budgets.

The path to $k=0$ in the proof of Theorem~\ref{thm:private} takes unweighted outputs throughout the first pass, so the twist change must be a constant $f_s$ independent of $t$. The remaining phase changes give
\[
 C(s,k)=s(2k+1)-f_s-g_s(k)-h_k(s)\pmod N .
\]
The storage budget forces one coset per stage, so $f_s$ is constant modulo $A$ across all $s$. The butterfly subgroups now have steps $2A2^j$ and $2B2^j$. Reuse $R,U$ for the periods set by their highest shifted stages in the preceding proof. For nonzero $s$, two distinct $k,k'$ in the same class modulo $R$ give an unperturbed difference of valuation $1+\nu_2(s)+\nu_2(k-k')$. Both perturbation differences have higher valuation. For fixed $k$ the corresponding comparison of $s,s'$ equal modulo $U$ has valuation $\nu_2(s-s')$, also below all perturbations, including $f_s-f_{s'}$. Central unity requests can therefore increase by at most
\[
 \min\{(A-1)R,B(U-1)\}.
\]
For $U=1$ the bound is zero. If $U>1$ and $R=1$, the gain is at most $A-1<B\le BU/2$. If $U,R>1$, the average of the two bounds is below $(AR+BU)/2$. Every shifted butterfly coset therefore exceeds the multiplication budget. Shifting the twist coset alone loses $A$ unity requests while the central count stays bounded by $B$. Hence $f_s$ is a multiple of $A$.

For $s=2^a x$ with $x$ odd and $y=2k+1$, divide by $2^a$. The resulting exponent has the form in Lemma~\ref{lem:lift} with $u=p-a$, $v=q+1$ and the axes interchanged for the lemma since $v>u$. In the original axis order,
\[
 P_x(y)=-(f_s+g_s(k))/A,\qquad R_y(x)=-h_k(2^a x)/(2B2^a).
\]
The left congruences hold because agreement of $y$ on $b+1$ bits gives agreement of $k$ on $b$ bits. Agreement of $x$ on $b$ bits gives agreement of $s$ on $a+b$ bits and hence of $R_y(x)$ on $b$ bits. All these layers lie outside the twist subgroup of multiples of $A$, which contains both butterfly subgroups. The multiplication budget requires all $B$ original central unity requests to remain. This proves both lower bounds. Signed-power origins reach them by taking $f_s=-A\alpha_s$, $g_s(k)=-2A\alpha_s k$ and $h_k(s)=-2B\beta_k s$. Opposite pairs of odd representatives supply both directions.
\end{proof}

\paragraph{Counterexample for $A=2B$.}
For $A=16$ and $B=8$, the original schedule has $S_{\rm loc}=28,W=448$. With signed-power origins the construction adds, in both directions,
\[
 \delta_k=S_{T_k^{-1}\bmod A}T_k
\]
to the first weighted group of the second pass, subtracting $\delta_k(s\bmod2)$ at the central stage. Every $\delta_k\equiv1\bmod A$, so the stage moves from $\langle16\rangle$ to $1+\langle16\rangle$ and retains eight entries. Its eight lost unity requests reappear at the central stage, one per $k$ at $s=\eta T_k^{-1}\bmod A$ for direction $\eta=\pm1$. Enumerating $\eta S_s T_k-\delta_k(s\bmod2)\bmod128$ gives the same 31 central classes in either direction. Together with $\langle16\rangle$ and $1+\langle16\rangle$ they use 46 classes. The reassignment reduces the central count from 41 to 31 and the all-stage count from 48 to 46 at the original budgets.

\section{Extensions of the lookup interface}\label{sec:boundary}
Subgroup corrections allow several requested factors to share a stored word, whereas phase reassignment changes the set of requests itself. We analyze these freedoms separately before considering fusion with an adjacent butterfly.

\subsection{Correction by a small subgroup}
Suppose the hardware can multiply a retrieved value by any member of the subgroup of order $2^r$ in the root group, where $1\le r\le p+q+\epsilon$. The storage objective counts one representative per correction coset. Write $L=p+q+\epsilon-r$ and let $M_d$ denote the layer maximum in Theorem~\ref{thm:minimum}. The exact minimum under the reference-port conditions of Lemma~\ref{lem:forced} is
\[
 1+\sum_{\substack{d\ {\rm attainable}\\d<L}}\min\{M_d,2^{L-d-1}\}.
\]
The lookup now uses the exponent modulo $2^L$. On a surviving layer put $w=L-d$ and take $u\ge v$ after exchanging the odd parts if needed. For $w\le u$ the larger projection already supplies every odd class modulo $2^w$ after multiplication by any fixed odd partner. For $w>u$ both projections remain injective on their chosen lifts. The proof of Lemma~\ref{lem:stabilizer} applies with ambient width $w$, since reduction to width $u$ still kills the top involution and decreases the order of elements of order at least four when $u\ge v\ge3$. For $v\le2$ the larger projection suffices. Hence each pair contributes at least the smaller of its old bound and the layer capacity. The nested signed-power sets reach the bound after projection. All deeper layers collapse to zero. In the absence of a collapsed layer, the zero-coordinate argument of Theorem~\ref{thm:minimum} supplies the additional class.
At $256\times256$ the cyclic counts for a sign, a fourth-root correction and an eighth-root correction are 1,392, 1,264 and 1,134. The routed cores use field negation.

For the cyclic graph of Theorem~\ref{thm:private} the same projected central minimum holds even with phase reassignment, provided both budgets are assessed before the extra correction, with only signs free. If $w\le u$, the larger projection in Lemma~\ref{lem:lift} is surjective after truncation. If $w>u$, the proof uses the projection modulo $2^{u+1}$.

\paragraph{Correction group size.}
Write $D_r$ for the central count with corrections of order $2^r$. In the cyclic case exchange axes to take $p\ge q$. Then
\[
 D_{r,\rm cyc}=\begin{cases}
 A+(q-r)(A/2-2)+B-2^r,&1\le r\le q,\\
 N/2^r,&r>q .
 \end{cases}
\]
The first $q-r$ layers, when present, retain $A/2+2^{q-d-1}-2$ classes each. In every remaining layer the largest projection covers the surviving odd residues, giving a geometric tail. Replacing $(A,B)$ by $(2A,B/2)$ costs $(q-r)A/2-B/2+2>0$ when $q>r$ and zero once $q\le r$. A balanced split therefore minimizes the cyclic count.

For the negacyclic NTT keep the original orientation. The untruncated prefix has length $p-r$ when $r\le\min(p,q)$ and zero otherwise. Each prefix layer contributes $2^{p-d-1}+B-2$. Summing the remaining capacities down to depth $\min(p,L)-1$ gives
\[
 D_{r,\rm odd}=\begin{cases}
 1+(p-r)(B-2)+A-2^r+2B-2^{q+1-r}, & r\le\min(p,q),\\
 1+(A-1)2^{q+1-r}, &p<r\le q,\\
 2N/2^r, &r>q .
 \end{cases}
\]
For either transform on a square $A=B=M=2^m$, any fixed $r$ saves an $O(1/m)$ fraction relative to field signs alone. Within this correction model, the number of stored representatives is $O(M)$ if and only if $2^r=\Omega(M)$.

\subsection{Phase reassignment under relaxed budgets}\label{app:reassign}
The phase arrays derived in Appendix~\ref{app:private} specialize to a square $A=B=m=2^p\ge8$. Put $b=m/2$ and $Q=m^2/2$. For direction $\eta=\pm1$ the central exponent is
\[
 C_{sk}=\eta sk-g_s(k\bmod b)-h_k(s\bmod b)\pmod Q.
\]
Adding the corresponding prefix differences on the weighted legs restores the two subtracted terms by telescoping. Choosing integer representatives and field signs recovers the full exponent modulo $N$. We can also start from shifted origins by replacing $sk$ with $S_sK_k$.

\paragraph{A 64-point assignment at fixed multiplication count.}
For the 64-point transform in Figure~\ref{fig:example}, the second assignment in Table~\ref{tab:two-costs} uses 16 sign classes across all stages and both directions. The exponent classes are
\[
 \{0,1,2,4,8,9,10,12,16,17,20,22,24,25,28,30\}\pmod{32}.
\]
A butterfly replay over $\mathbb F_{2013265921}$ with root $31^{2013265920/64}$ verifies all 8,192 entries of the forward and unnormalized inverse matrices. Nontrivial multiplications by stage change from $(24,16,49,0,16,24)$ to $(24,16,45,0,16,28)$ in each direction. Both totals are 129.

\paragraph{Fixed short-stage table sizes.}
The alternative with fixed local storage retains the signed-power origins and adds 5 to the first weighted group of each short transform in both passes and both directions. The two tables on either side now contain $\{5,13,21,29\}$ and $\{0,16\}$ modulo 32, still giving $S_{\rm loc}=12$. The central stage requests
\[
 \eta S_sK_k-5\big((s\bmod2)+(k\bmod2)\big)\pmod{32},\qquad \eta=\pm1.
\]
With fixed multiplier locations, both directions request the same 16 central classes and seven central unity products per frame, giving 17 classes across all stages and $W=2(32+16)+(64-7)=153$.

\paragraph{A 256-point assignment at fixed multiplication count.}
For $m=16$ with signed-power representatives, the assignment adds 3 for each odd column index $s$ to the first weighted branch for odd $k$, subtracting 3 from the corresponding central exponent in both directions. The odd representatives are $\pm5^i$, $0\le i<4$, and $3=-5^3\bmod128$. Each odd column therefore gains one central unity and loses one local unity. The unchanged local set is $H=\langle16\rangle$ in $\Z/128\Z$, and the changed groups add $3+H$. Enumerating the 256 products $\eta S_sK_k-3(s\bmod2)(k\bmod2)$ gives 36 central classes in either direction. Their union with $H$ and $3+H$ has 44 classes, down from 48, with 769 nontrivial multiplications per direction in either design. The extra coset $3+H$ increases short-stage storage.

\paragraph{Shared and stage-local storage.}
For each weighted stage the prefix group traverses the coset $\Delta g+\langle m2^j\rangle$ or $\Delta h+\langle m2^j\rangle$. Taking unions within each stage and then summing their sizes charges repeated values once per stage, counting unity whenever requested. For unchanged kernels each side contributes $m-2$. Table~\ref{tab:phase} compares unchanged short kernels against two finite assignments with signed-power origins that keep nontrivial multiplications within budget. Each reassigned schedule specifies a sparse set of nonzero phase entries for the forward passes, and negating these entries gives the inverse.

\begin{table}[htbp]\centering\small
\caption{Shared and stage-local dictionary sizes for cyclic two-path NTTs with free field negation. $D$ counts distinct classes across all stages and both directions, whereas $S$ sums the sizes of the bidirectional stage-local tables, including the central table. $W$ counts nontrivial multiplications per direction, excluding inverse normalization. The reassigned rows give feasible assignments under the original multiplication budget.}\label{tab:phase}
\begin{tabular}{rlrrrr}\toprule
$N$ & Short-stage assignment & Central & $D$ & $S$ & $W$\\\midrule
4,096 & Unchanged & 276 & 276 & 400 & 20,481\\
& Within multiplication budget & 268 & 268 & 690 & 20,481\\\midrule
65,536 & Unchanged & 1,392 & 1,392 & 1,900 & 458,753\\
& Within multiplication budget & 1,360 & 1,360 & 3,784 & 458,750\\\bottomrule
\end{tabular}
\end{table}
At 65,536 points, the reassigned schedule reduces the shared dictionary by 32 classes while increasing the short-stage storage requirement from 508 to 2,424 entries. The sum of the individual table sizes consequently rises from 1,900 to 3,784, despite a reduction of three nontrivial multiplications per direction. The lower multiplication count is consistent with Corollary~\ref{cor:stable}, since the reassignment exceeds the original short-stage storage budget. The same distinction appears at 4,096 points, where the shared dictionary decreases from 276 to 268 classes while the stage-local allocation increases from 400 to 690 entries. The benefit of phase reassignment therefore depends on whether the implementation can share storage across stages. These counts precede address storage, port replication and physical memory allocation, and the implemented cores retain the original short transforms.

\subsection{Fusing the first radix-two stage}\label{app:fusion}
A four-step implementation may fold an adjacent short-kernel factor into the central multiplication. AutoNest uses offline fusion to reduce the number of Hadamard multiplications~\cite{autonest}. We minimize the number of distinct fused factors for two negacyclic short transforms~\cite{kocer} with even $A,B$ and a radix-two first stage in the second pass. We allow an independent signed cyclic input shift for each column, a cyclic output shift for each row, and an exchange of the sum and difference outputs in each first-stage butterfly.

The butterfly input leg is indexed by $h=\lfloor 2s/A\rfloor\in\{0,1\}$. The second negacyclic pass supplies the phase $\psi^{Bs}$, so the central row representative becomes $T_k=2k+1-B+2B\beta_k$. The first-stage twist on leg $h$ contributes $\psi^{hN/2}$. Direct fusion therefore requests the exponent $S_sT_k+hN/2$ modulo $2N$. The first short kernel uses the signed wrap of Section~\ref{sec:origins} and the additional column sign $(-1)^{\alpha_s}$ associated with the second negacyclic kernel.

An additional shift of $-B/2$ samples on the lower leg changes the representative from $S_s$ to $S_s-hN/2$ and determines the updated wrap and column signs. The fused exponent becomes
\[
 (S_s-hN/2)T_k+hN/2=S_sT_k+hN(1-T_k)/2 .
\]
Since $T_k$ is odd, the extra term either vanishes modulo $2N$ or negates the lower butterfly input. That negation interchanges the sum and difference. Writing the two outputs in exchanged order when $(1-T_k)/2$ is odd therefore lets the table supply $\psi^{S_sT_k}$ on both legs.

For a lower bound, reducing exponents modulo $N$ removes every correction produced by an exchange, even when chosen independently for each butterfly. As $T_k$ is odd, $S_sT_k+hN/2\equiv (S_s+hN/2)T_k\bmod N$. The adjusted column representative is still congruent to $s$ modulo $A$, and the shifted odd frequency labels cover the same residue classes modulo $2B$. Theorem~\ref{thm:minimum} gives the negacyclic dictionary minimum in this quotient. The construction above attains it with complete roots.

At $A=B=4096$, fixing the signed-power representatives on both sides gives 102,353 distinct factors under direct offline fusion and 53,225 with the address change, a $48.0\%$ reduction for the same set of fused Hadamard multiplications. At $256\times256$, an ECP5 implementation of the root supplier and address control uses nine embedded RAM blocks for two direct-fusion tables and six for the shared table. Both supply one pair per cycle at 100\,MHz. The measurement covers the supplier up to its two root outputs.

\section{Bank placement and access schedules}

\subsection{Read-port constraints on projected roots}\label{app:banks}
Consider a square negacyclic NTT with $M=2^p$, $H=M/2$. In layer $a$, the signed powers have indices $0\le i<L_a=\max(1,H/2^{a+1})$ and $0\le j<H$. The final column layer has one sign and every earlier layer has two. For an order-$2^r$ correction, reduce exponents modulo $2^{2p+1-r}$. For each sign of the product, $i+j$ then has period $P_a=H2^{p-r-a}$, by the order of five. The two exponent signs remain distinct under the conditions below.

\begin{theorem}[Minimum live words for full-vector reads]\label{thm:banks}
For the representatives above, let $r\ge2$ and $p\ge\max(r+1,2r-2)$. Suppose $M$ single-read banks with fixed placement serve each complete vector in either orientation within the cycle in which its requests are issued. A word may serve all requests for its base in that cycle by broadcast. If each base for $a<r-1$ has a single copy and replication is allowed elsewhere, the minimum number of live words with unity bypassed is
\[
 D_{\rm odd}(M,M)-1-2(2^{r-1}-r).
\]
\end{theorem}
\begin{proof}
Set $K=2^{r-1}$ and $J=H/K$. In an early layer $a<r-1$, $P_a\ge H$. Fixing a column of index $i$ and varying the frequency requests both signs over $[i,i+H)$. The $M$ distinct bases therefore occupy every bank once. This holds for every $i<L_a$.

Now fix the frequency sign and consider the $K$ opposite-orientation vectors with $j=j_0+nJ$, $0\le n<K$, for a fixed $0\le j_0<J$. Each early layer requests both signs over $[j,j+L_a)$ in each vector. Partitioning each such interval into $L_a/J$ pieces of length $J$ exposes a constraint across vectors. The pieces at a common relative offset $tJ$ across the $K$ vectors concatenate to one interval of length $H$ starting at $j_0+tJ<L_a$. By the single-copy property each bank must serve exactly $L_a/J$ of these requests. Summing the early layers gives $K-1$ requests per bank on distinct cycles. Each bank has one free read across the $K$ cycles.

For each later layer with $P_a<H$, take $i=0$ and a fixed product sign. The $H$ frequency indices request repeated bases only within the same group of $K$ cycles, since $P_a$ is a multiple of $J$. Since each bank has one free read per group, repeated requests on distinct cycles require separate copies. This forces $H$ words per sign, using the two frequency signs separately for the last layer. Different layers and product signs have disjoint bases. Layers with $P_a\ge H$ require at least the number of distinct bases, $\min(P_a,H+L_a-1)$ per sign.

For attainment use the sign half and low bank index $(H-H/2^a+i+j)\bmod H$ of Section~\ref{sec:fullvector}. Store a word per sign and sum when $P_a>H$, and per sign and sum modulo $H$ otherwise. In the latter case repeated sums in one bank always have the same base. Both vectors remain conflict-free. The savings are $2\sum_{a=p-r}^{p-1}(L_a-1)=2(2^{r-1}-r)$.
\end{proof}

\paragraph{Eight reads and one shared correction.}
At $M=256$ and $r=3$, full vectors require 2,286 words for 1,966 nonunity bases. An eight-lane schedule stores each base once. In both directions the schedule issues eight columns at a fixed frequency, placing the multiplication on the corresponding side of the transpose. The column labels are
\[
 \ell=(O_a+i)\bmod8,\qquad (O_0,\ldots,O_7)=(1,2,3,4,0,4,6,7).
\]
Assigning column zero to label seven gives 32 columns per label. Each beat includes one column of each label and places its base in bank $(\ell+j)\bmod8$. Equal bases always reach the same bank since all periods are multiples of eight. A permutation of the 32 positions within each label places the seven columns with $a\ge5$ in seven different beats. All correction requests come from these seven columns. Store the most frequent full root of each base, breaking ties by the least exponent.

Of the 16,384 cycles across both directions, 15,480 use the stored roots directly and 904 require one correction. Seven banks need 246 words and one needs 244, attaining the smallest possible maximum depth $\lceil1966/8\rceil$. For a table of complete factors, changing $O_3$ to five gives 286 words per bank. A circuit implementing the 1,966-word schedule must permute the columns, route the selected lane to the correction unit and align the bypass with its pipeline.

\subsection{Eight-lane access to adjacent columns}\label{sec:adjacent}
For a square cyclic NTT with $M=4096$, each request covers columns $s=8g,\ldots,8g+7$ at one row $k$. Groups may arrive in any order, with the first request identifying $g$ and subsequent rows following $k=0,\ldots,4095$. The descriptor $(d,\sigma,h)$ from~\eqref{eq:address} places each word in bank $(d+3h)\bmod 6$ at its segment offset plus $\lfloor h/2\rfloor$. Segment boundaries are precomputed for each layer and sign. This places all 30,695 nonunity words once with 20 padding positions. Each bank has two synchronous read ports.

For a nonzero row, the four odd columns occupy a pair of banks, two per bank, because the four column indices $i$ split evenly by parity. The two columns of valuation one use the next pair, one per bank, while the column of valuation two takes one read from the third pair. The row valuation rotates all three pairs together. Lane zero, which carries column $8g$, conflicts with the saturated pair exactly when $g\ne0$ and $\vval(8g)$ is a multiple of three.

For these groups, the unity requests at row zero leave the ports free to prefetch lane zero for row one. At $k>0$, the prefetch schedule targets the rows
\[
\begin{cases}
 k+1,\ k+5 & k\bmod8\in\{2,4\},\\
 k+2 & k\bmod8=6,\quad \vval(k+2)\equiv0\pmod3,\\
 k+1 & k\text{ odd},\quad \vval(k+1)\not\equiv0\pmod3 .
\end{cases}
\]
Among targets up to row 4095, the two odd targets in the first case differ by four and have indices $j$ of opposite parity, so they use different banks in a pair left free by the current odd columns. Three registers hold targets congruent to 7 modulo 8, to 1 modulo 8 and to any other residue, respectively. Other groups read lane zero directly or bypass unity.

Using the reflection in~\eqref{eq:reflect}, the cyclic inverse shares both the contents and the schedule. For the signed-power representatives the only column whose load offset changes is $s=M/2$. The forward-only and bidirectional XC7 suppliers used 3,250 and 3,255 LUTs respectively, with 1,061 FFs, zero DSPs and 64 equivalent BRAM36 in both.

\subsection{Data movement at the endpoints}
With independent lane memories, the first pass writes column sample $t$ to row $(t-\alpha_s)\bmod B$ of its lane and the output interface reads the second short transform at $(\ell-\beta_k)\bmod A$. A radix-two DIT core can apply the first offset before bit reversal. A packed page with a single address may require a shuffle network or separate banks to support eight independent offsets. In an XC7 test with eight independent $4096\times64$ coefficient banks, the minimum dictionary required 180 more LUTs, 42 more CARRY4s, three more BRAM36s and two fewer FFs for addressing than centered indexing. This comparison isolates endpoint addressing from central arithmetic.

\section{Additional FPGA comparisons and generation costs}\label{app:fpga}
\subsection{Core and datapath comparisons on ECP5 and XC7}
\paragraph{Folded eight-lane core on ECP5.}
For $N=16{,}384$ and $\rho=2013265921$, eight folded radix-two lanes compute 114,688 butterflies. Each short stage pipelines independent butterflies by alternating reads and writes on the two SRAM ports, while a separate eight-lane datapath handles the central products. The core includes signed loading, both short passes, transpose, frame storage, native writeback and inverse normalization.

After root configuration both cores take 54,623 cycles from start to last output, including loading and drain. The minimum dictionary reduces embedded RAM blocks (EBRs) from 97 to 73 ($24.7\%$) and LUT4s from 9,229 to 9,125. FFs increase from 14,523 to 14,549 and packed combinational elements from 15,915 to 15,917. Both use 64 multiplier primitives. With the same placement seed and a 100\,MHz target, the positional and minimum cores reach 92.01 and 89.38\,MHz after routing. At a common 89\,MHz each transform takes 0.614\,ms.

\paragraph{Central datapaths on ECP5.}
Table~\ref{tab:parallel} covers the signed coefficient interface, native addresses, double-buffered transpose tile and $P$ pipelined 31-bit Montgomery multipliers for $\rho=2013265921$. The positional table uses centered indexing and shares one image across directions, as does the minimum dictionary. At eight lanes the minimum dictionary saves 24 EBRs at a cost of 159 LUT4s and 39 FFs. Both designs sustain 800 million coefficients/s at 100\,MHz. At eight and 16 lanes all four critical paths cross an 18-bit multiplier in the common Montgomery pipeline.

\paragraph{Full-width central datapath on XC7.}
The 128-lane datapath has a double-buffered full-frame transpose, 128 modular multipliers and a bank rotation that selects the exponent sign. With one image, the positional and minimum designs synthesize to 256 and 128 BRAM18s, 77,551 and 77,345 logic LUTs and 512 DSPs each. The minimum design also uses 768 RAM32M primitives for shallow root banks.

At 16 slots, the positional table uses 256 BRAM36s and 128 BRAM18s. The minimum dictionary fits in 256 BRAM18s. The saving is 192 BRAM36 equivalents (320 to 128), with 77,720 and 77,349 logic LUTs and 65,992 and 66,120 FFs, respectively. Both designs use a fixed modulus and reloadable images.

\paragraph{Five root suppliers on ECP5.}
Table~\ref{tab:direct} compares eight-lane, 60-bit suppliers for $N=2^{14}$. The positional table uses two direction-specific images. The natural and centered designs store each distinct bidirectional factor once and map positions to ranks through address tables. The half-period table applies the sign identity of Im et al.~\cite[Sec.~3.1, Eqs.~4--6]{imhalf} to the central exponent. All five suppliers use reloadable roots and meet a common 50\,MHz target on ECP5-85K. The two-direction dictionaries contain 17,955 factors under natural indexing, 5,235 under centered indexing and 1,011 at the minimum, including unity. Relative to centered lookup, the minimum dictionary saves 40 EBRs and uses 651 more LUT4s. It computes addresses directly from the two axis descriptors.
\begin{table}[ht]\centering\small
\caption{Eight-lane root suppliers at $N=2^{14}$ delivering eight 60-bit factors per cycle in either direction. The half-period table uses DSPs for address arithmetic. Frequencies are post-route, seed 1.}\label{tab:direct}
\begin{tabular}{lrrrrr}\toprule
Supply&EBR&LUT4&FF&DSP&MHz\\\midrule
Positional&112&984&1,483&0&105.63\\
Deduplicated natural&98&3,612&1,504&0&76.17\\
Deduplicated centered&56&1,417&1,479&0&102.87\\
Half-period&56&2,055&1,508&14&60.86\\
Minimum&16&2,068&1,536&0&109.52\\\bottomrule\end{tabular}\end{table}

\paragraph{Resource scaling with lane count.}
Both 16-lane variants in Table~\ref{tab:parallel} meet 100\,MHz and sustain 1.6 billion coefficients/s. At 32 and 64 lanes, the minimum image has 32 and 16 words per bank, respectively. Forcing root storage into block RAM gives identical totals for both designs, 96 EBRs at 32 lanes and 192 at 64. Automatic mapping moves the minimum dictionary into 512 distributed $16\times4$ primitives at each width. The positional table remains in block RAM. Both designs use the same explicit LUT mapping for their rotation networks.

\begin{table}[ht]\centering\small\setlength{\tabcolsep}{4pt}
\caption{Central datapaths on ECP5-85K, positional / minimum. LUT4 counts omit carry and distributed-memory primitives. The 32- and 64-lane rows use automatic memory mapping. Dashes mark designs that failed to route.}\label{tab:parallel}
\begin{tabular}{rrrrrr}\toprule
Lanes&LUT4&FF&EBR&DSP&Routed MHz\\\midrule
8&3,854 / 4,013&8,498 / 8,537&40 / 16&32&141.72 / 137.87\\
16&12,078 / 10,461&16,812 / 16,969&48 / 32&64&125.36 / 111.12\\
32&20,145 / 20,329&34,976 / 36,276&96 / 64&128&---\\
64&44,564 / 42,267&70,640 / 73,127&192 / 128&256&---\\\bottomrule
\end{tabular}\end{table}

The 64-lane datapath requires 256 DSPs on a device with 156. A placement test with placeholder arithmetic still failed routing because of congestion. The 32-lane datapath fits the resource budget, but routing failed for both block-RAM designs and for the automatically mapped minimum dictionary.

An independently synthesized frame store for the folded design occupies 32 EBRs through $P=32$ and 64 EBRs at $P=64$. For the $2^{24}$-point cyclic NTT, single-copy schedules with 16, 32 and 64 lanes use 16, 40 and 96 dual-read banks. Packing 64-bit words at legal XC7 aspect ratios gives estimated capacities of 72, 96 and 192 BRAM36 equivalents.

\paragraph{Routed root suppliers at 32 and 64 lanes.}
We routed the address generators, writable root memories and registered bank outputs independently. Both suppliers use the same bank order and share one image across directions. Whereas the positional table uses 32 and 64 EBRs at the two widths, the minimum dictionary maps to 512 distributed $16\times4$ primitives and zero EBRs at either width. Each supplier sustains one vector per cycle with three cycles of latency.

The positional and minimum suppliers route at 181.52 and 145.90\,MHz at 32 lanes, respectively, and at 175.59 and 129.30\,MHz at 64 lanes. A common 100\,MHz clock gives 3.2 and 6.4 billion roots/s at the two widths. Distributed storage raises the packed combinational count from 1,379 to 5,471 at 32 lanes and from 2,826 to 5,097 at 64 lanes.

\subsection{Sharing among concurrent streams}
\paragraph{Lockstep streams.}
Two eight-lane streams at one modulus can share a root whenever their addresses advance together. Each stream retains its own multipliers and transpose storage. Sharing the minimum dictionary halves the EBR count from 16 to eight and reduces LUT4s from 6,194 to 5,939 at 64 DSPs. Sharing the positional table halves its EBR count from 64 to 32. The shared positional and minimum designs reach 126.31 and 117.47\,MHz. Both sustain 1.6 billion products/s at 100\,MHz.

Two such pairs on one ECP5 process four independent coefficient streams, each eight lanes wide. Each pair has its own writable image. The positional and minimum clusters use 64 and 16 EBRs, 11,463 and 11,631 LUT4s, 27,874 and 27,916 FFs and 128 DSPs each. With one pair in each half of the device, both missed the 100\,MHz target. Their routed clocks of 77.07 and 87.35\,MHz give 2.47 and 2.80 billion products/s, a $13.3\%$ increase with $75\%$ fewer EBRs. Both critical signals cross the two regions, the shared write enable in the positional design and a shared read selector in the minimum design.

\paragraph{Independent addresses.}
For two independently scheduled consumers, sharing a dual-port memory halves positional storage from 64 to 32 EBRs. Both minimum designs, however, require 16 EBRs because the narrower true-dual-port primitive needs two blocks in parallel for a 31-bit result. Simultaneous requests for different residue primes require distinct images.

\paragraph{Multiple streams on the U280.}
Eight independent eight-lane central datapaths routed as one cluster at 100\,MHz. The positional and minimum designs use 64 and 16 BRAM36 equivalents, 27,760 and 27,849 LUTs, 36,366 and 36,493 FFs and 256 DSPs each. Setup slacks are $+2.549$ and $+3.383$\,ns. For comparison, multiplying the single-instance block counts of the 128-lane, 16-slot datapath by eight gives projected requirements of 2,560 and 512 BRAM36 equivalents. The U280 has 2,016.

\subsection{Additional memory mappings}

\paragraph{Packing within a bank.}
Offsets for occupied runs within each valuation layer remove holes from
a fixed-stride image. For the $1024\times128$ eight-lane design this
reduces allocation from 11,264 to 2,284 words, one per nonunity root, and
changes the local mapping from 24 to eight RAMB36E2 primitives.
The bidirectional interface has four enabled cycles of latency and accepts one vector per cycle. For a separate $512\times256$ experiment at
32 lanes, both allocations map to 32 blocks because the number of ports
sets the block count.

\paragraph{Reloadable cyclic suppliers.}
On XC7, the six-bank supplier for $N=2^{24}$ uses 256 BRAM36s for root data and three BRAM36s plus six BRAM18s for descriptors, totaling 1,207,296 allocated bytes. A separate $2^{20}$-point supplier routes on ECP5-85K at 58.76\,MHz with 157 EBRs, delivering eight roots per cycle after four enabled cycles.

\paragraph{Six-context negacyclic suppliers.}
In the 16-lane comparison of Section~\ref{sec:pages}, the square uses 37,623 LUTs, 5,946 FFs and 7.5 BRAM36 equivalents with $+0.414$\,ns setup slack, whereas the rectangle uses 27,547 LUTs, 5,778 FFs and ten BRAM36s with $+1.059$\,ns slack. Both designs use zero DSPs.

\subsection{Root-generation sensitivity and component estimates}\label{app:generation}
\begin{table}[tbp]\centering\small
\caption{Split sensitivity for the programmable 62-bit, eight-lane 64K
central datapath after UltraScale+ technology mapping, including the common coefficient multipliers. The LUT column counts logic LUTs before placement.}
\label{tab:split-sensitivity}
\setlength{\tabcolsep}{4pt}\begin{tabular}{lrrrrr}\toprule
Supply & Words & LUT & DSP & RAMB36 & LUTRAM cells\\\midrule
Minimum & 2,304 & 9,937 & 224 & 8 & 0\\
Split 8 & 768 & 21,214 & 453 & 0 & 120\\
Split 9 & 768 & 19,581 & 457 & 0 & 112\\
Split 10 & 1,152 & 19,555 & 459 & 8 & 40\\
Split 11 & 2,112 & 18,369 & 459 & 8 & 20\\
Split 12 & 4,128 & 18,313 & 459 & 8 & 10\\
\bottomrule\end{tabular}\end{table}

In Figure~\ref{fig:lanes-v3}, the split-10 suppliers at 4, 8, 16, 32 and
64 lanes use 20, 40, 224, 320 and 640 distributed-memory primitives,
respectively. The minimum dictionary uses zero distributed-memory primitives through 32 lanes and 576 at 64 lanes.
The segmented maps also use 1,228, 2,456, 4,912, 9,824 and 19,648
shift-register primitives, respectively. Direct lookup uses zero shift-register primitives. All counts refer to individual Yosys primitives.

\paragraph{Additional FPGA implementations.}
On ECP5-85K, the four-lane programmable minimum and split-9 shared-high
suppliers both meet a 50\,MHz target for $N=2^{16}$. Both use 16 EBR, with 982
versus 2,114 LUT4, 894 versus 13,486 FF, zero versus 116 DSP, and
routed clocks of 123.30 versus 74.93\,MHz, respectively. The
minimum allocates 2,304 root words and the generator 768 seed words.
For the fixed prime $\rho=2^{60}-2^{18}+1$, both eight-lane XC7 suppliers use eight RAMB36s. The sparse modulus permits shift-based reduction, with split 10 using 139 DSPs and direct lookup using none.

A standalone 62-bit Montgomery array on XC7 uses 288 DSPs at eight
products per cycle. Restricting the runtime modulus to $\rho\equiv1\bmod 2^{16}$
lets the array fix the correction digit and use 224 DSPs,
6,480 LUTs and 11,704 FFs. An eight-lane dedicated BLS12-381 recurrence
supports a full $2^{24}$-point frame with 1,024 seed bytes and eight
generation plus eight coefficient-multiplication slots per cycle.

\paragraph{ASIC component estimates.}
We map non-memory cells against SKY130-HD at the typical corner with an
ABC 20\,ns target, then add the outline areas of the bank-rounded
$512\times32$ OpenRAM macros (one read/write and one read port).
For $N=2^{14}$, each supplier delivers eight 60-bit roots per cycle. The minimum dictionary, centered lookup and split 9 require 16, 32 and 32 macros and 0.033, 0.147 and 1.836\,mm$^2$ of mapped logic, respectively. Combined
component areas are 4.585, 9.252 and 10.942\,mm$^2$. For the 62-bit
programmable suppliers, the corresponding minimum and segmented estimates
are 4.592 and 11.851\,mm$^2$. These areas sum the logic cells and memory macros before routing. With dense fixed ROM, the smaller seed set can favor generation.

We estimate energy from macro clock energies and cell pin capacitances, assuming ideal gating of inactive tiles and a $5\%$ data-rise probability. The estimates are 55.9, 58.6, 56.0 and 152.1\,pJ per root for the positional table, centered lookup, minimum dictionary and segmented generator, respectively. The positional table and minimum dictionary activate the same number of macros per cycle and differ by 0.1\,pJ per root in this model. Interconnect and internal data switching would require additional energy terms.

\section{Native-order compatibility and ring conversion}\label{app:compat}
\subsection{Arithmetic in native order}

A common permutation preserves pointwise addition, subtraction and multiplication. In particular, all three components of a ciphertext tensor product align with their operands and the evaluation key. Inversion combines an inverse length-$A$ transform on each native row with multiplication by $\psi_\rho^{-S_sT_k}$ and an inverse length-$B$ negacyclic transform, followed by reversal of the signed column shift and normalization. The resulting natural coefficient order supports the usual basis extension and rounding operations in ModUp, ModDown and rescaling.

\paragraph{Galois operations.} For $g$ odd, $f(X)\mapsto f(X^g)$ pulls its output at $(k,\ell)$ from $(k',\ell')$, where
\begin{equation}\label{eq:galois}
 k'=\frac{(gT_k\bmod 2B)-1}{2},\qquad
 \ell'=g\ell+\frac{gT_k-T_{k'}}{2B}\pmod A .
\end{equation}
The definition of $k'$ makes $gT_k-T_{k'}$ divisible by $2B$. Reducing $gT_k$ modulo $2N$ gives the same $\ell'$ modulo $A$. Each automorphism needs one integer offset per $k$, shared by all primes and all $\ell$. For conjugation ($g=-1$), opposite frequency representatives give zero offset modulo $A$. For the CKKS generator $g=5$, the offset vanishes whenever the power-of-five index advances within its range. The automorphism gather uses the addresses in~\eqref{eq:galois} and performs the usual data transfers.

\subsection{Ring-degree conversion and key compatibility}
A sparse ciphertext with 4,096 active slots moves from degree $2^{15}$ to the degree-$2^{16}$ bootstrap ring and back in each of two successive bootstraps.
The stock path and a native path with conventional down-projection both
restore level 10 twice and have identical 27,452-call traces. At message-ratio
exponent 11 their second-round RMS errors are $4.02\times10^{-8}$ and
$4.06\times10^{-8}$, respectively. Both runs retain Lattigo's full internal bootstrap DFT.

\paragraph{Direct projection in the evaluation domain.}
Let $N=dn$ with $\psi_n=\psi_N^d$. A fiber consists of all odd exponents congruent to a given $e$ modulo $2n$. The coefficient embedding
$g(Y)\mapsto g(X^d)$ broadcasts the small native evaluation at exponent
$e\bmod 2n$ to all large-ring evaluations in that fiber. If the smaller ring has frequency width $B'$, that evaluation is at
\[
 k'=\big((e-1)/2\big)\bmod B',\qquad
 \ell'=\big((e-T'_{k'})/(2B')\big)\bmod (n/B').
\]
The reverse projection extracts every $d$th coefficient of $f$.
If $f(X)=\sum_m f_m X^m$ and $g(Y)=\sum_t f_{dt}Y^t$, then
\[
 g(\psi_n^e)=d^{-1}\sum_{j=0}^{d-1}f(\psi_N^{e+2nj}).
\]
By orthogonality of the $d$th roots of unity, the average retains precisely the terms whose degrees are multiples of $d$. For the tested $2^{16}$ to $2^{15}$
conversion, the native order places paired words at addresses
separated by $2^{15}$. An eight-lane 62-bit datapath therefore reads
16 aligned source words and uses one modular average per lane.
The averaging datapath alone synthesizes in Vivado to 1,848 LUTs, 1,815 FFs and zero DSP, BRAM or URAM blocks.

The fiber average replaces 22 inverse/forward transform pairs per bootstrap. Since only the large inverse transforms pass through the recorded dispatch point, removing 44 pairs across two bootstraps shortens the trace by 44 calls, from 27,452 to 27,408. Direct projection gives a second-round RMS error of $4.05\times10^{-8}$ and supplies the trace for the resident RTL experiment in Section~\ref{sec:fhw}, which samples one vector per call. 

\paragraph{Key import.} Importing existing Lattigo keys and ciphertexts requires expansion of seeded evaluation keys in stock order followed by a single permutation of the $Q$ and $P$ polynomials. At 8,192 complex slots we tested four nontrivial
rotations, conjugation, multiplication with relinearization and rescaling,
and encryption with an imported public key. Export matches the stock
arithmetic coefficient by coefficient modulo each prime. The maximum
observed complex error is $2.87\times10^{-8}$.

\subsection{Capacity under published RNS profiles}\label{app:fheextra}

Table~\ref{tab:profiles} applies the banked capacity model to published
ring degrees, prime counts and hardware word widths~\cite{f1,ark,basalisc,craterlake,bts}. The BTS INS-2
auxiliary count follows from its 40 $Q$ primes and two digits.
The CraterLake 128-bit example has up to 51 ciphertext primes and three
digits, giving 17 extension primes in this calculation. Each row applies the same storage model to one parameter set. Sharing a positional image across directions halves the capacity in the positional column.
\begin{table}[ht]\centering\small\setlength{\tabcolsep}{3.3pt}
\caption{Modeled MiB across the chain at the stated hardware word width.
Centered is perfectly packed with free addressing. Minimum uses uniform
bank depths, with additional depth rounding in the last column.}
\label{tab:profiles}
\begin{tabular}{lrrrrrrr}\toprule
Profile&$\log_2 N$&$Q{+}P$&Bits&Position F+I&Centered&Minimum&Depth 8\\\midrule
F1 example&14&$16{+}0$&32&2.00&0.319&0.063&0.063\\
ARK&16&$24{+}6$&64&30.00&4.498&0.527&0.938\\
BASALISC&16&$42{+}14$&32&28.00&4.198&0.492&0.875\\
CraterLake, 128-bit&16&$51{+}17$&28&29.75&4.461&0.523&0.930\\
BTS INS-2&17&$40{+}20$&64&120.00&14.888&2.109&3.750\\\bottomrule
\end{tabular}\end{table}
With 4\,MiB at the BTS INS-2 geometry, all 60 depth-padded minimum
images fit versus 16 ideally packed centered images. Relative to ideal
centering, provisioning all 60 saves 11.14\,MiB. An earlier recorded
$2^{14}$-point polynomial workload used 1,087 requests over nine
30--31-bit primes~\cite{lattigo}. Its nine images fit in 36\,KiB, and at
a 64\,KiB budget ideal centered lookup incurs 511 fills versus nine
for minimum.

\section{Verification and implementation details}\label{app:verification}
\subsection{Finite checks of the mathematical results}

For the $8\times8$ cyclic example in Figure~\ref{fig:example}, the representatives $0,1,2,-5,4,5,-2,-1$ give the odd products $\pm1,\pm5,\pm25$ modulo 64. The remaining layers contribute $4,4,2,1$ classes, bringing the total to 18 with unity. Enumeration at a maximizing pair $(a,b)$ in each of the five layers recovered the respective minima over 17,072,704 pairs of representative sets.

Across both transform types, exhaustive enumeration of 5,412,432 complete origin choices on the six shapes below included every representative of column zero. The minima agreed with Theorem~\ref{thm:minimum} for both complete factors and sign classes.

For cyclic transforms we checked containment and the direction-dependent reflection in~\eqref{eq:reflect} for 98,832 complete choices of representatives on the six small rectangles below. Across the five cases with a weighted short stage, 8,208 single-direction phase assignments met the short-stage storage bound. We checked the multiplication minimum and, below the shift threshold, containment and the dictionary lower bound.

A separate checker tests 12,810,312 pairs of row and column subsets over $\mathbb F_{193}$ for both transform types on $2\times2$, $2\times4$, $4\times2$, $2\times8$, $8\times2$ and $4\times4$ rectangles. The rank-one pairs are exactly the residue-class pairs in Lemma~\ref{lem:forced}. It enumerates 197,664 pairs of full reference-port selections after identifying field negatives, checking every subgroup width and the short-root union. It also checks the construction on all $1\le p,q\le9$ and reconstructs the phase and stage counts for the finite assignments in Appendix~\ref{app:reassign}.

The separate phase checker exhausts 1,048,832 projected perturbation arrays for $(u,v)=(3,3),(4,3)$ in Lemma~\ref{lem:lift}. On the $4\times4$ graph, 64 of the 4,096 assignments meeting the short-stage storage bound also meet the product bound. Their smallest central count is six.

\subsection{Two-path pipelines}

\paragraph{Arithmetic and latency matching.}

Each twiddle $w$ is stored as $wR\bmod\rho$, with $R=2^{64}$. For ordinary input $x$, an eleven-cycle Montgomery pipeline returns $xw\bmod\rho$. Four radix-$2^{16}$ reduction steps exploit $\rho\equiv1\pmod{2^{16}}$. For inverse normalization, the decompositions $x=Nh+r$ and $\rho=NH+1$ give $N^{-1}x\equiv h-rH\pmod\rho$, with one modular correction for canonical input. A four-cycle delay matches the normalizer on forward frames.

Each supplier has two register stages. To match the endpoint shifts, the half-table design inserts equal delays of 33 clock edges per endpoint at 4,096 points and 129 at 65,536.

The isolated two-read suppliers at 65,536 points use 64 and four RAMB36E1s for the half-table and minimum dictionary, respectively, with 430 and 323 LUTs, 419 and 320 FFs and zero DSPs at 100\,MHz. In the complete minimum pipeline, decoding initialization words in the routed netlist identifies two additional RAMB18E1s for the axis descriptors. All four matched routes have zero routing and DRC errors.

\paragraph{Reference comparisons and continuous frames.}

At each size in Table~\ref{tab:mdc-root-words}, both schedules agreed with a flat DIF NTT over the 64-bit prime of Section~\ref{sec:montpair} for forward, independent inverse and round-trip outputs. A separate replay of the two 65,536-point suppliers checked all 131,072 roots per design, their addresses and direction tags over two contiguous frames.

For each size and variant in Table~\ref{tab:mont-pair}, four contiguous RTL frames alternate directions, the first two using independent time-domain and spectral inputs and the last two forming a normalized round trip. Each design matched a flat reference on every output (16,384 or 262,144 words). With the first input at edge zero, the first output appeared at edge 2,369 or 33,625, respectively. The frame intervals remained 2,048 and 32,768 cycles through direction changes. We repeated the two-frame test on the final 4,096-point RTL after a syntax correction.

At 65,536 points a cycle-accurate CXXRTL replay checked the valid signal every cycle and the direction and pair index on every valid output. Output frames began at edges 33,625, 66,393, 99,161 and 131,929, ending at edge 164,696. Flat decimation-in-time and decimation-in-frequency references agreed, with eleven direct summation checks per frame. In each routed design all 128 middle RAMs share a clock across ports, with the write port in READ\_FIRST mode and the opposite write enables tied low. We verified these connections in the mapped netlists.

\paragraph{A smaller 4,096-point implementation.}
To reduce block memory at 4,096 points, we move the two shallow endpoints to distributed RAM and exploit the exceptional sign in Corollary~\ref{cor:union}. The sole inverse request requiring negation occurs at $(s,k)=(32,32)$. At address 275 on lane one of cycle 32, the corresponding Montgomery word $z$ differs from $\rho-z$ in 42 bits. A conditional XOR with the fixed mask $z\mathbin{\mathrm{xor}}(\rho-z)$ therefore replaces the subtraction on that lane while preserving all 276 words.

In the one-page middle reversal also used at 65,536 points, alternating the write order lets each incoming pair overwrite the location being read for the previous frame, halving logical storage to 262,144 bits. Across four dense frames, RTL simulation covered all 6,144 overlapping transfers and reproduced all 16,384 outputs on the same cycles as the matched pair.

The resulting XC7V585T-3 core meets 6.667\,ns after routing (setup $+0.942$\,ns, hold $+0.060$\,ns) with 15,126 LUTs, 17,835 FFs, 236 DSPs and 10 BRAM36s. The eight middle RAMB36E1s share a clock across ports, with READ\_FIRST on the write port, opposite write enables tied low and DELAYED\_WRITE collision handling in the mapped netlist. Compared with the half-table core in Table~\ref{tab:mont-pair}, this implementation uses 714 more LUTs and nine fewer BRAM36s. Seven of those blocks come from reusing the middle page and two from changing origins.

\subsection{Vector interfaces and implementation coverage}

\paragraph{Address generation.}
With compatible primitive roots, every $A\times128$ image for $A\in\{8,16,32,64\}$ embeds into the $128\times128$ image at column $s(128/A)$ with the same frequency representative. The scaled exponents select the appropriate primitive $2AB$th root. Flat transforms after twisting and independent inversion of the factorization verified these subsets, with short-stage schedules and output orders specific to each mode.

The eight-lane adjacent-column replay covered 2,097,152 vectors, with exactly one read per required lane-zero word, at most two reads per bank and a maximum lookahead of five rows. Three complete fixed-modulus RTL frames covered forward, inverse and stalled inverse operation, while the independent endpoint comparison covered 720,896 coefficient outputs per version including stalls.

\paragraph{U280 implementations.}
RTL simulations compare every coefficient in both directions. Where integrated simulation stopped early, coverage comes from standalone simulation of matching RTL paired with the completed route. In the 62-bit cores the Montgomery correction digit is fixed for $\rho\equiv1\bmod 2^{16}$, and separate buses load the modulus and Montgomery unity in one cycle. Both directions were exercised with two Lattigo primes. For the 128-lane shared workspace, four alternating frames matched the original cores cycle by cycle from the first result at 2,593 to the last at 2,847.

\paragraph{Independent datapaths and suppliers.}
The folded ECP5 core agreed with a flat NTT on independent forward and inverse inputs. The four widths in Table~\ref{tab:parallel} completed forward and inverse frames in simulation, including checks of products, signs and addresses across stalls and consecutive tiles. The full-width XC7 datapath with 16 slots processed four alternating frames with global stalls at 128 words per enabled cycle. For the separately routed 32- and 64-lane suppliers, each design covered 32,768 forward and inverse root checks. Tests of two lockstep pairs used distinct roots and checked 262,144 products per design, while independent addresses accounted for 30,304 randomized reads per design.

For the programmable XC7 comparison, both suppliers reproduced every forward and inverse root for two bootstrap primes of 56 and 60 bits loaded in succession. The four-lane ECP5 designs also exercised both directions after a second prime load. The standalone Montgomery array covered 35,360 products under stalls over 17 bootstrap primes of 56--62 bits, and the dedicated BLS12-381 recurrence covered a full $2^{24}$-point frame.

\subsection{Workload validation and transfer interfaces}

\paragraph{Software references.}

With a 31-bit and a 60-bit prime at each of $N=2^{14},2^{16},2^{17}$, every output matches the stock flat NTT after applying~\eqref{eq:native}. Independent coefficient-domain checks cover in-place inversion, four Galois actions, centered ModUp and rounded ModDown.

An independent native build with fresh keys and ciphertext restored level 10 with maximum and RMS errors of $3.71\times10^{-8}$ and $1.02\times10^{-8}$. The stock full-packing run used main and ephemeral secret Hamming weights of 192 and 32 and decrypted with maximum error $3.17\times10^{-8}$. Independent projection tests used unrestricted finite-field inputs and fiber sizes 2, 4 and 8.

\paragraph{Auxiliary encrypted checks.}
In a separate $N=2^{14}$ four-$Q$, two-$P$ test, addition, subtraction,
multiplication, relinearization, rescaling, rotation by five and
conjugation passed across all 8,192 slots with maximum error below
$10^{-9}$. At $N=2^{17}$ a four-$Q$, two-$P$ workload with 8,192
active slots passed the same operations with maximum error below
$1.44\times10^{-9}$. Across four complex-scalar checks in native order, selection by row parity agreed with the reference in every case, whereas the original half-vector rule disagreed in all four.

With the main sparse-bootstrap chain, message-ratio exponent 8 gives
second-round RMS error $1.08\times10^{-7}$ for both stock and conventional
native projection. The exponent-11 control uses the same primes, and its
two native runs hit prebuilt transform plans 13,696 and 13,756 times.
These hits count software plan reuse.
On a second chain with seven residual $Q$ limbs and scale $2^{42}$,
stock and direct native projection restore level 6 twice. Direct
projection removes 14 large inverse and 14 small forward transforms
per round. Second-round RMS errors are $4.034\times10^{-8}$ for stock
and $4.038\times10^{-8}$ for direct native.

\paragraph{Resident contexts.}
The eight-lane supplier loads 69,120 root words and 30 field configurations. The sparse-trace comparison checks all eight roots, modulus and direction at each sampled event. Three complete prime images were tested with the routed source, and the two routed supplier sources matched their respective standalone simulation sources byte for byte. A separate implementation of the slot offset as $288r=256r+32r$ covered all 491,520 eight-root vectors across 30 primes and both directions. The two address expressions agreed over all 262,144 slot and row input codes, with identical images and unchanged remaining RTL. Conflict checks for Table~\ref{tab:shape} covered both orientations of the power-of-two rectangles at all three ring degrees.

\paragraph{Large transforms and AXI transfers.}
For each cyclic lookup layout, software comparisons against the geometric-sum identity for $x_i=7^i$ covered every output at $2^{20}$ and $2^{24}$ points. In RTL, loading the BLS12-381 scalar-field image required 240 AXI bursts (30,695 beats and 35,252 cycles with injected stalls). Two resident frames followed by a third after reloading the Pallas image covered 50,331,648 factors and their offsets. Separate AXI-Lite and eight-lane coefficient tests checked 98,304 products per field, while a striped 64-lane supplier covered 786,432 roots per field including backpressure. For each six-context negacyclic layout, the 12,336-root test exercised per-vector selection, individual slot reloads and recovery from a malformed burst.


\begingroup\small
\begin{thebibliography}{99}
\raggedright\setlength{\itemsep}{1.5pt}\setlength{\parsep}{0pt}
\bibitem{bsr} B.~Zhang, M.~Zhang, and S.~Yan, \href{https://doi.org/10.1109/TCAD.2025.3648669}{\emph{Binary subscript representation and efficient pipelined number theoretic transform}}. IEEE Transactions on Computer-Aided Design of Integrated Circuits and Systems, vol.~45, no.~9, pp.~4316--4329, 2026.
\bibitem{bailey} D.~H.~Bailey, \href{https://www.davidhbailey.com/dhbpapers/fftq.pdf}{\emph{FFTs in external or hierarchical memory}}. Journal of Supercomputing, vol.~4, pp.~23--35, 1990.
\bibitem{f1} A.~Feldmann et al., \href{https://people.csail.mit.edu/sanchez/papers/2021.f1.micro.pdf}{\emph{F1: A fast and programmable accelerator for fully homomorphic encryption}}. MICRO, 2021.
\bibitem{ozcan} A.~\c{S}.~\"Ozcan and E.~Sava\c{s}, \href{https://eprint.iacr.org/2023/1410}{\emph{Two algorithms for fast GPU implementation of NTT}}. Cryptology ePrint Archive, report 2023/1410.
\bibitem{cudazkp} Artemarius, \href{https://github.com/Artemarius/cuda-zkp-ntt/blob/1779bf88e3be272bbcc05bae2cff353a130d2dcb/src/ntt_4step.cu}{\emph{cuda-zkp-ntt: four-step CUDA kernel and size-dependent twiddle setup}}, commit \texttt{1779bf88}. \href{https://github.com/Artemarius/cuda-zkp-ntt/blob/1779bf88e3be272bbcc05bae2cff353a130d2dcb/src/ntt_naive.cu}{Root setup}.
\bibitem{imhalf} N.~Im, H.~Yang, Y.~Eom, S.-C.~Park, and H.~Yoo, \href{https://doi.org/10.3390/electronics13163128}{\emph{Efficient twiddle factor generators for NTT}}. Electronics, vol.~13, art.~3128, 2024.
\bibitem{liang} X.~Liang, Y.~Qin, S.~Pan, and L.~Tan, \href{https://doi.org/10.32604/cmc.2026.082928}{\emph{Constant-time symmetry exploitation for NTT twiddle factors in ML-KEM: A unified cost model for embedded deployments}}. Computers, Materials \& Continua, vol.~88, no.~3, 2026.
\bibitem{kocer} E.~Ko\c{c}er, S.~Kirbiyik, T.~Tosun, E.~Alaybeyo\u{g}lu, and E.~Sava\c{s}, \href{https://doi.org/10.1145/3716368.3735514}{\emph{IO-optimized design-time configurable negacyclic seven-step NTT architecture for FHE applications}}. GLSVLSI, pp.~14--21, 2025.
\bibitem{allam} M.~Allam, T.~Spendlhofer, H.~Sanz-Gonz\'alez, and A.~J.~Pe\~na, \href{https://arxiv.org/abs/2611.03325}{\emph{End-to-end NTT on FPGA for FHE acceleration}}. arXiv:2611.03325, 2026.
\bibitem{brinich} P.~Brinich, N.~Zhang, A.~Ebel, F.~Franchetti, and J.~Johnson, \href{https://www.spiral.net/doc/pdf/hpec_2023_TwdGen_final.pdf}{\emph{Twiddle factor generation for a vectorized number theoretic transform}}. HPEC, 2023.
\bibitem{haynal} S.~Haynal and H.~Haynal, \href{https://arxiv.org/abs/1103.5740}{\emph{Generating and searching families of FFT algorithms}}. Journal on Satisfiability, Boolean Modeling and Computation, vol.~7, pp.~145--187, 2011.
\bibitem{johnson} S.~G.~Johnson and M.~Frigo, \href{https://fftw.org/newsplit.pdf}{\emph{A modified split-radix FFT with fewer arithmetic operations}}. IEEE Transactions on Signal Processing, vol.~55, pp.~111--119, 2007.
\bibitem{basalisc} R.~Geelen et al., \href{https://doi.org/10.46586/tches.v2023.i4.32-57}{\emph{BASALISC: Programmable hardware accelerator for BGV fully homomorphic encryption}}. IACR Transactions on Cryptographic Hardware and Embedded Systems, no.~4, pp.~32--57, 2023.
\bibitem{delvaux} S.~Delvaux and M.~Van Barel, \href{https://www.sciencedirect.com/science/article/pii/S0024379507002182}{\emph{Rank-deficient submatrices of Kronecker products of Fourier matrices}}. Linear Algebra and its Applications, vol.~426, nos.~2--3, pp.~349--367, 2007.
\bibitem{kneser} M.~DeVos, \href{https://arxiv.org/abs/1303.3539}{\emph{A short proof of Kneser's addition theorem for abelian groups}}. arXiv:1303.3539, 2013.
\bibitem{ford} K.~Ford, \href{https://www.ford126.web.illinois.edu/wwwpapers/hxy2y_2012.pdf}{\emph{Integers with a divisor in $(y,2y]$}}. CRM Proceedings and Lecture Notes, vol.~46, pp.~65--80, 2008 (revised 2013).
\bibitem{autonest} Y.~Zhu et al., \href{https://doi.org/10.1109/HPCA68181.2026.11408615}{\emph{An efficient and scalable hardware architecture for number theoretic transform on FPGA with design automation}}. HPCA, 2026.
\bibitem{proteus} F.~Hirner, A.~C.~Mert, and S.~Sinha Roy, \href{https://doi.org/10.1109/TVLSI.2024.3377366}{\emph{Proteus: A pipelined NTT architecture generator}}. IEEE Transactions on Very Large Scale Integration (VLSI) Systems, vol.~32, no.~7, pp.~1228--1238, 2024.
\bibitem{zaman} M.~A.~Zaman, M.~B.~Khan, W.~Ahmad, A.~Khalid, and M.~O'Neill, \href{https://doi.org/10.1109/TCSII.2025.3633181}{\emph{A lightweight and hardware-efficient NTT FPGA accelerator for FHE applications}}. IEEE Transactions on Circuits and Systems II: Express Briefs, vol.~73, no.~1, pp.~78--82, 2026.
\bibitem{autontt} D.~Kumarathunga, Q.~Hu, and Z.~Fang, \href{https://doi.org/10.1109/FCCM62733.2025.00024}{\emph{AutoNTT: Automatic architecture design and exploration for number theoretic transform acceleration on FPGAs}}. FCCM, 2025.
\bibitem{lattigoboot} Tune Insight, \href{https://github.com/tuneinsight/lattigo/blob/v6.1.1/examples/singleparty/ckks_bootstrapping/basics/main.go}{\emph{Lattigo v6.1.1: CKKS bootstrapping, full-packing example}}.
\bibitem{belady} L.~A.~Belady, \href{https://doi.org/10.1147/sj.52.0078}{\emph{A study of replacement algorithms for a virtual-storage computer}}. IBM Systems Journal, vol.~5, pp.~78--101, 1966.
\bibitem{hifa} Q.~Hu, H.~Wang, C.~Liu, K.~Li, and K.~Li, \href{https://doi.org/10.1145/3771769}{\emph{HiFA: A high-performance and flexible acceleration framework for large-size number theoretic transform}}. ACM Transactions on Reconfigurable Technology and Systems, vol.~18, art.~54, 2025.
\bibitem{pipezk} Y.~Zhang et al., \href{https://www.microsoft.com/en-us/research/uploads/prod/2021/05/pipezk.isca21.pdf}{\emph{PipeZK: Accelerating zero-knowledge proof with a pipelined architecture}}. ISCA, 2021.
\bibitem{ark} J.~Kim et al., \href{https://arxiv.org/abs/2205.00922}{\emph{ARK: Fully homomorphic encryption accelerator with runtime data generation and inter-operation key reuse}}. MICRO, 2022.
\bibitem{craterlake} N.~Samardzic et al., \href{https://people.csail.mit.edu/sanchez/papers/2022.craterlake.isca.pdf}{\emph{CraterLake: A hardware accelerator for efficient unbounded computation on encrypted data}}. ISCA, 2022.
\bibitem{bts} S.~Kim et al., \href{https://arxiv.org/abs/2112.15479}{\emph{BTS: An accelerator for bootstrappable fully homomorphic encryption}}. ISCA, 2022.
\bibitem{lattigo} Tune Insight, \href{https://github.com/tuneinsight/lattigo/blob/v6.1.1/examples/singleparty/ckks_vectorized_polynomial_evaluation/main.go}{\emph{Lattigo v6.1.1: Vectorized CKKS polynomial evaluation}}.
\end{thebibliography}

\endgroup
\end{document}